\documentclass{article}
\usepackage[utf8]{inputenc}
\usepackage{jheppub}
\makeatletter
\renewcommand{\@fpheader}{\phantom{\itshape Prepared for submission to JHEP}}
\makeatother

\usepackage{amsmath,amssymb,amsthm,mathtools,enumitem,mathrsfs,bm}

\usepackage{upgreek}

\usepackage{xcolor}
\usepackage{url}
\usepackage{listings}
\usepackage{tabularx}
\usepackage{diagbox}
\usepackage{tikz-cd}
\usepackage{nicematrix}
\usepackage{pifont}
\usepackage{subfig}
\usepackage{booktabs}
\usepackage{float}

\usepackage{tikz,textcomp}
\usetikzlibrary{decorations.pathreplacing,calc,fadings,fit,shapes,arrows,positioning,chains,matrix}

\newcommand{\Sp}{\mathrm{Sp}}
\newcommand{\Sym}{\mathrm{Sym}}

\newcommand{\cP}{\mathcal{P}}
\newtheorem{theorem}{Theorem}[section]
\newtheorem{lemma}[theorem]{Lemma}

\newtheorem{corollary}[theorem]{Corollary}

\theoremstyle{definition}
\newtheorem{definition}[theorem]{Definition}

\newtheorem{remark}[theorem]{Remark}

\newcommand{\mfrz}{\cZ}
\newcommand{\mfrf}{\cF}

\newcommand{\mfrF}{F}
\newcommand{\Zholdata}{Z}

\newcommand{\cplxM}{\cM_{\mathrm{cplx}}}
\newcommand{\phiG}{\varphi^{\Gamma}}

\newcommand{\mfra}{w}

\newcommand{\mfrA}{W}
\newcommand{\hmfrA}{\hat{\mfrA}}
\newcommand{\hmfrAc}{\hmfrA^\circ}

\newcommand{\partialEtaI}{\partial_{\eta^I}}
\newcommand{\partialEtaJ}{\partial_{\eta^J}}
\newcommand{\partialEtaK}{\partial_{\eta^K}}
\newcommand{\partialEtaL}{\partial_{\eta^L}}

\newcommand{\asymPar}{z}

\newcommand{\bareDelta}{\Delta^{\tau}}
\newcommand{\bareDeltaGamma}{\Delta^{\tau^{\Gamma}}}
\newcommand{\covariantDelta}{\hat{\Delta}}
\newcommand{\covariantDeltaG}{\hat{\Delta}^\Gamma}
\newcommand{\holomorphicDelta}{\Delta^h}
\newcommand{\holomorphicDeltaG}{\Delta^{h,\Gamma}}

\newcommand{\coeffOp}{{\cal G}}
\newcommand{\coeffOpOmegaM}{{\cal G}^\omega_m}
\newcommand{\coeffOpSOmegaM}{{\cal G}^{s\omega}_m}
\newcommand{\fz}{\mfrf_0}

\newcommand{\Fbcov}{F_1^{\scriptscriptstyle{\mathrm{BCOV}}}}

\newcommand{\ZfZero}{\mfrz^{\mfrf}}
\newcommand{\ZfOne}{\ZfZero_{g \ge 1}}
\newcommand{\intker}{k}
\newcommand{\fullIntKer}{K}
\newcommand{\Phif}{\Phi^{\mfrf}}
\newcommand{\PhiG}{\Phi^{\Gamma}}

\newcommand{\convPartner}{K}
\newcommand{\cFG}{\cF^{\Gamma}}

\newcommand{\genSymp}{\begin{pmatrix} A & B \\ C & D \end{pmatrix}}

\newcommand{\eos}{\e^{\cO_S}}
\newcommand{\partialS}[1]{\partial^{\scriptscriptstyle{S}}_{#1}}

\newcommand{\ZholdataFHOne}{\Zholdata^{\cF,H}}
\newcommand{\ZholdataFOne}{\Zholdata^{\cF}_{g \ge 1}}
\newcommand{\masterPg}{P^{\cF}_g}
\newcommand{\covariantPg}{\hat{P}_g}
\newcommand{\covariantPgG}{\hat{P}^{\Gamma}_g}

\newcommand{\covS}{\hat{S}}

\newcommand{\dotDelta}{\dot{\Delta}}

\newcommand{\sing}{\mathrm{sing}}

\newcommand{\hatphi}{\hat{\varphi}}

\newcommand{\hphi}{\hatphi}
\newcommand{\hpsi}{\hatpsi}

\newcommand{\hatpsi}{\hat{\psi}}

\newcommand{\tildephi}{\tilde{\varphi}}

\newcommand{\tildepsi}{\tilde{\psi}}

\newcommand{\twistedD}{D_{\omega}}

\newcommand{\alienDiffOp}{\cD}

\newcommand{\twistedDeta}{D_{\omega,\eta}}
\newcommand{\twistedDetaS}{D_{\omega,\eta,S}}
\newcommand{\twistedDetamH}{D_{\omega,\eta,-H}}

\newcommand{\sRhat}{\widehat{\sR}}

\newcommand{\bV}{\bar{V}}
\newcommand{\bW}{\bar{W}}
\newcommand{\bC}{\bar{C}}

\newcommand{\bP}{\bar{P}}
\newcommand{\bD}{\bar{D}}
\newcommand{\bX}{\bar{X}}

\newcommand{\So}{S_{\omega}}

\newcommand{\tDstar}{\widetilde{D^*}}

\newcommand{\dist}{\mathrm{dist}}
\newcommand{\longtwoheadrightarrow}{\relbar\joinrel\twoheadrightarrow}

\newcommand{\iG}{\Gamma}
\newcommand{\PG}{P^{\iG}}
\newcommand{\XG}{X^{\iG}}

\newcommand{\cG}{c^{\iG}}
\newcommand{\dG}{d^{\iG}}

\newcommand{\tauG}{\tau^{\iG}}

\newcommand{\DeltaTau}{{\Delta^{\tau}}}

\newcommand{\cont}{\mathrm{cont}}

\newcommand{\tcZ}{\tilde{\cZ}}

\newcommand{\IZ}{\mathbb{Z}}
\newcommand{\IC}{\mathbb{C}}

\newcommand{\IN}{\mathbb{N}}
\newcommand{\IR}{\mathbb{R}}

\newcommand{\id}{\mathrm{id}}

\newcommand{\cA}{{\cal A}}
\newcommand{\cO}{{\cal O}}
\newcommand{\cD}{{\cal D}}
\newcommand{\cT}{{\cal T}}

\newcommand{\cM}{{\cal M}}

\newcommand{\cF}{{\cal F}}
\newcommand{\cZ}{{\cal Z}}
\newcommand{\cB}{{\cal B}}
\newcommand{\cL}{{\cal L}}

\newcommand{\cW}{{\cal W}}

\newcommand{\sB}{\mathscr{B}}

\newcommand{\sR}{\mathscr{R}}

\newcommand{\bI}{\bar{I}}

\newcommand{\e}{\mathrm e}

\newcommand{\ii}{\mathrm{i}}

\DeclareMathOperator{\im}{Im}

\newcommand{\taubar}{\bar{\tau}}

\newcommand{\llangle}{\langle \!\langle}
\newcommand{\rrangle}{\rangle \! \rangle}

\newcommand{\Ztop}{\mathrm{Z}_{\mathrm{top}}}

\newcommand{\Tr}{\mathrm{Tr}}

\title{\centering Frame dependence of $\Ztop$: the perturbative and the non-perturbative story}

\abstract{We revisit the wave function transformation relating the holomorphic limits of the topological string partition function in different frames. Working in the big moduli space, we formulate it rigorously as an operation on formal power series, and recast the perturbative solution of the holomorphic anomaly equations in this framework. In the non-perturbative sector, we show that the differential operator conjectured in previous works to realize the action of the pointed alien derivative is covariant with regard to the wave function transformation. Introducing a class of resurgent series depending on parameters in a locally uniform manner, we furthermore show that for this class, the pointed alien derivative commutes with the wave function transformation. These results together, assuming the topological string partition function lies in this class, imply that if the pointed alien derivative of the  partition function is given by this differential operator in one frame, then this is the case in every frame. This reduces the conjectured resurgent structure to its form in a frame adapted to the singularity, in which the operator acts by multiplication. A corollary of our result, under the same assumptions, is that the location of the singularities in the Borel plane, and the associated Stokes constants, coincide for the non-holomorphic partition function, for each of its holomorphic limits, and even for the generating function of the holomorphic ambiguities.}

\author[a]{Simon Douaud}
\author[a]{Amir-Kian Kashani-Poor}

\affiliation[a]{Laboratoire de Physique de l’\'Ecole normale sup\'erieure,\\
CNRS, PSL Research University and Sorbonne Universit\'es,\\
24 rue Lhomond, 75005 Paris, France}

\emailAdd{simon.douaud@ens.phys.fr}
\emailAdd{amir-kian.kashani-poor@ens.fr}

\DeclareFontFamily{U}{wncy}{}
\DeclareFontShape{U}{wncy}{m}{n}{<->wncyr10}{}
\DeclareSymbolFont{mcy}{U}{wncy}{m}{n}
\DeclareMathSymbol{\Sh}{\mathord}{mcy}{"58}

\newcounter{paranum}[subsection]

\begin{document}

\maketitle

\section{Introduction}
Our understanding of the non-perturbative content of the topological string partition function $\Ztop$ has recently advanced considerably, thanks to the application of resurgence techniques to the factorially divergent perturbative series. Following up on the proposal to apply resurgence (see e.g. \cite{MR670417,MR670418} for a foundational reference, and \cite{Sauzin} for a more recent excellent textbook treatment) to this question in \cite{Mari_o_2008,Marino:2007te,Marino:2008ya}, the authors of \cite{Couso-Santamaria:2013kmu,Couso-Santamaria:2014iia} conjectured that the instanton sector of the topological string should be governed by the holomorphic anomaly equations -- equations derived in \cite{Bershadsky:1993cx} in the perturbative framework and since put to good use to compute the topological string amplitudes to high genus, see e.g. \cite{Huang:2006hq} for early seminal results in this direction, and e.g. \cite{Alexandrov:2023ltz} for the current (soon to be updated \cite{Alexandrov:2026ubk}) state of the art. Following this strategy, closed form solutions for the transseries ansatz to the topological string partition function were found in \cite{Gu_2023} in the case of local Calabi-Yau threefolds, and in \cite{Gu:2023mgf} in the compact case. These results made high accuracy numerical explorations of the Borel plane of the topological string partition function possible \cite{Gu_2023,Gu:2023mgf,Douaud:2024khu,Douaud:2026qfo}. Based on these analytical and numerical results, the following conjectural picture (see \cite{Marino:2024tbx} for a review) has crystallized: 
\begin{enumerate} [label=(\roman*), ref=(\roman*)]
    \item \label{intro:Borel}The singularities of the Borel transform of the topological string amplitude consist of poles and logarithms, i.e. they are of the simply ramified type \cite{sauzin2007}.
    \item The singularities in the Borel plane arise at integral periods of the Calabi-Yau threefold on which the topological string is evaluated.
    \item The Stokes constants at a singularity are related to the enumerative invariants of the Calabi-Yau threefold associated to that period (see \cite{Gu:2026yvx} for a recent review).
    \item \label{intro:boundaryCondition}The structure of the transseries associated to a singularity simplifies dramatically when we consider the holomorphic limit of $\Ztop$ in a frame with regard to which the location of the singularity is an $A$-period.
\end{enumerate}
In fact, item \ref{intro:boundaryCondition} in the above list is imposed as a boundary condition on the transseries solution to the holomorphic anomaly equations to obtain the closed solutions of \cite{Gu_2023,Gu:2023mgf}. A different strategy to arrive at the results of \cite{Gu_2023,Gu:2023mgf} was put forth in \cite{Marino:2024yme,Marino:2024tbx}: rather than solving the holomorphic anomaly equations via a transseries ansatz, one maps the simple result \ref{intro:boundaryCondition} in the distinguished frame to any other frame by means of the wave function transformation of \cite{Witten:1993ed, Aganagic:2006wq}, see also \cite{Schwarz:2006br, Gunaydin:2006bz}. This was carried out in \cite{Marino:2024tbx} for non-compact Calabi-Yau threefolds, in the language of formal Gaussian integrals, and under the assumption that the action of the Stokes automorphism commutes with the wave function transformation.

In this paper, we put this strategy on a rigorous footing, and extend it to compact Calabi-Yau threefolds. We formulate the wave function transformation from a reference frame to the frame obtained by the action of $\Gamma \in \Sp(2n+2,\IZ)$ as an operator $\cZ_\Gamma$ acting on formal series, built from an infinite order differential operator $\eos$, and establish two results. The first is algebraic: the differential operator $\alienDiffOp_\omega$, introduced in \cite{Douaud:2026qfo} as a slight repackaging of the results of \cite{Gu_2023,Gu:2023mgf}, is conjectured to realize the pointed alien derivative $\dotDelta_\omega$ of $\Ztop$ at a singularity $\omega$ of its Borel transform; we show that it is covariant,
\begin{align} \label{eq:introCovariance}
    \cZ_{\Gamma}\!\left[\alienDiffOp_{\omega}\,\cZ\right] = \alienDiffOp^{\Gamma}_\omega \,\cZ_{\Gamma}[\cZ]\,,
\end{align}
where $\cZ$ denotes the partition function in the reference frame and $\alienDiffOp^{\Gamma}_\omega$ the instanton operator of the frame $\Gamma$. The second is analytic: we introduce a class of resurgent series which depend on parameters in a locally uniform manner, and whose Borel transforms have singularities of the type \ref{intro:Borel}, and show that the wave function transformation preserves this class and commutes with the pointed alien derivative,
\begin{align} \label{eq:introCommutation}
    \dotDelta_\omega \,\cZ_{\Gamma}[\cZ] = \cZ_{\Gamma}\!\left[\dotDelta_\omega \cZ\right]\,,
\end{align}
in a neighborhood of every point of an open dense subset of parameter space. Taken together, \eqref{eq:introCovariance} and \eqref{eq:introCommutation} imply that if $\Ztop$ belongs to this class, and if its pointed alien derivative at $\omega$ is given by the action of $\alienDiffOp_\omega$ in one frame, then this is the case in every frame. As the instanton operator acts by multiplication in a frame in which $\omega$ is an $A$-period, the results of \cite{Gu_2023,Gu:2023mgf} are reduced to the boundary condition \ref{intro:boundaryCondition}. What remains to be justified rigorously is this boundary condition, as well as the fact that $\Ztop$ belongs to the class of resurgent series that we introduce.

A corollary of our result, which addresses some questions raised in \cite{Gu:2023mgf}, is that the position of the singularities in the Borel plane as well as the associated Stokes constants coincide regardless of whether we are considering the non-holomorphic topological string partition function, any of its holomorphic limits, or even the partition function with all amplitudes replaced by the corresponding holomorphic ambiguities -- see Remark \ref{rem:lastrem}.

The starting point for this project was a question regarding genus 1. In the formulation of \cite{Gu:2023mgf}, the transseries is obtained by the action of a differential operator on a slight modification of the perturbative partition function at genus 0 and 1. In \cite{Douaud:2026qfo}, we shifted the modification at genus 0 from the argument into the differential operator, which both simplified the presentation and allowed for the repeated application of this operator. The modification at genus 1, which is specific to compact Calabi-Yau threefolds, remained. The wave function transformation explains it: the transformation is naturally formulated not for the genus 1 amplitude $\Fbcov$ of \cite{Bershadsky:1993ta}, but for the solution $F_1$ of the genus 1 holomorphic anomaly equation \eqref{eq:HAEoneTilde}, in which the term proportional to the Euler characteristic of the threefold is absent. The two differ by a multiple of the K\"ahler potential, see \eqref{eq:defFwiddle}. The holomorphic limit of $F_1$ is the modified amplitude of \cite{Gu:2023mgf}, and its behavior under a change of frame, Definition \ref{def:twoFrames}\ref{def:FoneG}, is governed by the determinant that accompanies a Gaussian integral.

The paper is organized as follows. In Section \ref{section:review}, we review the holomorphic anomaly equations in the big moduli space formalism of \cite{Grimm:2007tm} and discuss the homogeneity properties of their solutions. In Section \ref{sec:perturbative}, we revisit the perturbative theory from scratch. Working at the level of formal power series, we express the formal Gaussian integration of \cite{Aganagic:2006wq} in terms of the action of the operator $\eos$, construct the solutions $F_g$ to the holomorphic anomaly equations as polynomials in a propagator, and derive the wave function transformation relating their holomorphic limits in different frames. Along the way, we succinctly rederive many of the results of \cite{Grimm:2007tm}. In Section~\ref{sec:intertwining}, we prove the covariance \eqref{eq:introCovariance} of the operator $\alienDiffOp_\omega$; this is the calculation of \cite{Marino:2024tbx}, lifted to the compact case and relating arbitrary frames. In Section \ref{sec:resurgence}, we prove the commutation relation \eqref{eq:introCommutation}. The arguments in this section rely on facts about parametric resurgence which we collect and prove in Appendix \ref{app:parametricResurgence}; results of this type are scattered throughout the literature, see e.g. \cite{zbMATH00802658,AIF_1995__45_2_453_0, AIHPA_1999__71_1_1_0}, and we reprove what we need for our purposes. We conclude in Section \ref{section:Conclusion}. Appendix \ref{app:specialGeometry} contains the special geometry relations used throughout the text.

\section{Review: The holomorphic anomaly equations in the big moduli space} \label{section:review}
\subsection{The equations}
The complex structure moduli space of a Calabi-Yau threefold $Y$ is smooth of dimension $n= h^{2,1}(Y)$ \cite{MR915841,MR1027500}, and can locally be parametrized by homogeneous coordinates given by $n+1$ appropriately chosen periods of the holomorphic 3-form $\Omega$ of $Y$ \cite{MR717607}. More precisely, given a sufficiently small open set $U$ of the complex structure moduli space $\cplxM(Y)$, a Lagrangian splitting of $H_{3}(Y,\IZ)$ into $A$- and $B$-cycles exists such that the periods with regard to the $A$-cycles provide a set of homogeneous coordinates on this open set. In the following, we will call this splitting {\it a choice of frame}. For concreteness, we will mostly fix a basis of cycles and speak of $A$- and $B$-periods $X^I$ and $P_I$, $I= 0, \ldots,n$, respectively. The $B$-periods on the open set $U$ can be written as functions of the $A$-periods.

Before projectivizing, the variables $X^I$ parametrize the complex structure on the patch $U$ of moduli space together with the normalization of the 3-form $\Omega$. Following \cite{Grimm:2007tm}, we call this space the big moduli space. The holomorphic anomaly equations of \cite{Bershadsky:1993ta,Bershadsky:1993cx} were recast in terms of such coordinates in \cite{Dijkgraaf:2002ac,Verlinde:2004ck,Grimm:2007tm}. At genus 1, the equations read
\begin{align} \label{eq:HAEone}
    \partial_{\bX^I} \partial_{X^J} \Fbcov = -\frac{1}{2} C_{JKL}\bC_I{}^{KL} - \left(\frac{\chi}{24}-1\right) \partial_{\bX^I} \partial_{X^J}K \,,
\end{align}
and at $g \ge 2$,
\begin{align} \label{eq:HAEg}
    \partial_{\bX^I} F_g = - \frac{1}{2} \bC_{I}{}^{JK} \left( D_J \partial_K F_{g-1} + \sum_{h=1}^{g-1} \partial_J F_h \partial_K F_{g-h} \right) \,,
\end{align}
with the understanding that $F_1$ on the right-hand side should be read as $\Fbcov$. The point of this curious (temporary) convention will be addressed in detail in the following subsection, see in particular Remark \ref{rem:FoneVStwiddle}. Note that $\Fbcov$ is only determined up to the choice of a purely holomorphic and a purely anti-holomorphic function, and $F_g$ for $g \ge 2$ up to the choice of a holomorphic functions. These terms which are left undetermined by the holomorphic anomaly equations are called {\it holomorphic ambiguities}.

Let us review the quantities that enter into these equations. We define the holomorphic prepotential $F_0$ on the patch $U$ to satisfy $P_I = \partial_I F_0$. Such a function exists by \cite{MR717607}. We have
\begin{align} \label{eq:specialGdata}
    P_I = \partial_I F_0 \,, \quad \tau_{IJ} = \partial_I \partial_J F_0 \,, \quad C_{IJK}= \partial_I \partial_J \partial_K F_0 \,.
\end{align}
We shall also find it convenient to introduce the matrix $(C_I)_{JK}= (C_{IJK})$. The complex conjugate quantities $\taubar$ and $\bC$ will play an important role in the following. They are functions of the variables $\bX^I$. Note that we do not bar the indices of these conjugated quantities. To distinguish holomorphic from anti-holomorphic derivatives, we write $\partial_I = \partial_{X^I}$ interchangeably for holomorphic derivatives, but only $\partial_{\bX^I}$ for anti-holomorphic derivatives.

The K\"ahler potential $K$ is defined via
\begin{align}
    \e^{-K} = \ii\int \Omega \wedge \bar{\Omega} = \ii \left(P_I \bX^I - X^I \bP_I \right)\,.
\end{align}

We will use 
\begin{align}
    \Delta_{\tau,IJ} = (\taubar -\tau)_{IJ} \,, \quad \Delta^{\tau,IJ} = (\taubar - \tau)^{-1,IJ}
\end{align}
to lower and raise indices,\footnote{This differs from the conventions of \cite{Grimm:2007tm}, who use $(\im \tau)^{-1}$. This leads to discrepancies of factors of $2 \ii$ in our formulae. In addition, \cite{Grimm:2007tm} introduce a factor of $\ii$ in their definition of $\bC_{IJK}$, see equation (D.5), which gives rise to the factor of $\ii$ on the right-hand side of their holomorphic anomaly equation (D.6).} such that e.g.
\begin{align}
    C_{IJ}{}^K = C_{IJL} \Delta^{\tau,LK} \,, \quad C_I{}^{JK} = C_{ILM} \Delta^{\tau,LJ}\Delta^{\tau,MK} \,,
\end{align}
and likewise
\begin{align}
    \bC_{I}{}^{JK} = \bC_{ILM} \Delta^{\tau,LJ}\Delta^{\tau,MK} \,.
\end{align}
$D_J$ will denote the covariant derivative with regard to the connection $\Gamma_{IK}^J = -C_{IK}{}^J$, such that e.g. for a covector $V_K$,
\begin{align}
    D_I V_J = \partial_I V_J + C_{IJ}{}^K V_K \,.
\end{align}

\subsection{Big vs. small moduli space, homogeneity and $F_1$} \label{subsection:bigVsmall}
As a function on the big moduli space, $P_I$ must be homogeneous of degree 1, i.e. for $\lambda \in \IC$,
\begin{align}
    P_I(\lambda X) = \lambda P_I(X) \quad \Leftrightarrow \quad X^I\partial_I P_J = P_J \,.
\end{align}
Up to a constant which we set to 0, the homogeneity of $F_0$ of degree 2 follows directly from its definition in \eqref{eq:specialGdata}. The homogeneity properties of the solutions to the holomorphic anomaly equations \eqref{eq:HAEg} are governed by the following lemma.

\begin{lemma} \label{lemma:homogeneityFg}
    Let $\Fbcov$, $(F_g)_{g\ge 2}$ be a solution to the holomorphic anomaly equations \eqref{eq:HAEone}, \eqref{eq:HAEg} respectively.
    \begin{enumerate}[label=(\alph*), ref=(\alph*)]
        \item At genus 1, we have
        \begin{align} \label{eq:homFone}
            \partial_{\bX^J} \left(X^I \partial_I \Fbcov \right) =0 \,, \quad \partial_J \left( \bX^I \partial_{\bX^I} \Fbcov \right) = 0 \,.
        \end{align}
        $\partial_I \Fbcov$ is homogeneous of degree $-1$ in $X$ if and only if $X^I \partial_I \Fbcov$ is constant, and $\partial_{\bX^I} \Fbcov$ is homogeneous of degree $-1$ in $\bX$ if and only if $\bX^I \partial_{\bX^I} \Fbcov$ is constant.
    
        \item For all $g\ge 2$,
        \begin{equation}
            \bX^I \partial_{\bX^I} F_g = 0 \,,
        \end{equation}
        i.e. $F_g$ is homogeneous of degree $0$ in $\bX$.
        
        \item \label{lem:homogeneityGtwo}Let $g \ge 2$. Assume that $\partial_I \Fbcov$ is homogeneous of degree $-1$ in $X$, and that $F_h$ is homogeneous of degree $2-2h$ in $X$ for $2 \le h < g$. Then
        \begin{equation} \label{eq:defectHolomorphic}
            \partial_{\bX^J}\left(X^I \partial_I F_g - (2-2g)F_g\right) = 0 \,.
        \end{equation}
    \end{enumerate}
\end{lemma}

\begin{proof}
    \leavevmode
    \begin{enumerate}[label=(\alph*), ref=(\alph*)]
        \item Contracting equation \eqref{eq:HAEone} with $X^J$ yields
        \begin{align} 
            \partial_{\bX^I} \left(X^J \partial_J \Fbcov\right) = - \left(\frac{\chi}{24}-1\right) X^J \partial_{\bX^I} \partial_{X^J}K \,,
        \end{align}
        as $\tau_{IJ}$ is homogeneous of weight 0, so its derivative $C_{IJK}$ vanishes upon contraction with $X^K$. Under rescaling of $\Omega$, $\Omega \mapsto \lambda \Omega$, we have $\e^{-K} \mapsto |\lambda|^2 \e^{-K}$, i.e. $\e^{-K}$ is homogeneous of degree $(1,1)$ as a function of $X$ and $\bX$. We thus have $K(\lambda X,\bar{\lambda} \bX) = K(X,\bX) - \log |\lambda|^2$. Differentiating with regard to $\lambda$, $\bar{\lambda}$ and setting $\lambda = 1$ yields $X^I K_I = \bX^I \partial_{\bX^I}K = -1$. Hence,
        \begin{align}
            X^I\partial_{X^I} \partial_{\bX^J}K = \partial_{\bX^J} X^I \partial_{X^I} K = 0\,,
        \end{align}
        and the first equality in \eqref{eq:homFone} follows. The second equality follows analogously by contracting the genus one holomorphic anomaly equation \eqref{eq:HAEone} with $\bX^I$. The final statement follows from $\partial_J (X^I \partial_I \Fbcov) = \partial_J \Fbcov + X^I \partial_I \partial_J \Fbcov$ and the complex conjugate relation. 

        \item The vanishing of the anti-holomorphic degree of $F_g$, $g\ge2$, follows from contracting \eqref{eq:HAEg} with $\bX^I$ and noting again that $\bX^I \bC_I{}^{JK} = 0$.

        \item Apply $X^L \partial_L$ to \eqref{eq:HAEg}. On the left-hand side, this commutes with $\partial_{\bX^I}$. On the right-hand side, $\bC_I{}^JK$ is annihilated, as
        \begin{align}
            X^L \partial_L \DeltaTau = \DeltaTau(X^L C_L)\DeltaTau = 0 \,,
        \end{align}
        and the bracket is multiplied by $2g-2$ under the hypotheses of the lemma, where for the covariant derivative, we use that $C_{JK}{}^{M}$ is homogeneous of degree $-1$ in $X$.
    \end{enumerate}
    
\end{proof}

\begin{remark}
    For $\Fbcov$ and $(F_g)_{g\ge 2}$, defined as above as functions on the big moduli space, to descend to sections of the power $\cL^{2-2g}$ of the K\"ahler line bundle $\cL$ on the complex structure moduli space $\cplxM(Y)$, i.e. the line bundle of which the periods $X^I$ are sections, we must impose homogeneity in $X$ of $\Fbcov$, $(F_g)_{g \ge 2}$ and in $\bX$ of $\Fbcov$ (the latter for $F_g$, $g \ge 2$ is automatic). For the partition function
    \begin{align}
        \Ztop = \exp \sum_{g\ge 0} F_g g_s^{2g-2}
    \end{align}
    to descend to a function on $\cplxM$, $g_s$ must be chosen as a section of $\cL$.
    
    Most of what we shall do in the following does not rely on this descent.
\end{remark}

\begin{remark} \label{rem:FoneVStwiddle}
    $\Fbcov$ is defined in \cite{Bershadsky:1993ta} from worldsheet considerations, and it is also a natural quantity associated to the complex structure moduli space from a mathematical perspective \cite{MR2454893}. For our purposes, as will become clear in the next section, it is more natural to work with the quantity
    \begin{align} \label{eq:defFwiddle}
        F_1 = \Fbcov+\left(\frac{\chi}{24}-1 \right)K \,,
    \end{align}
    which satisfies the holomorphic anomaly equation
    \begin{align} \label{eq:HAEoneTilde}
        \partial_{\bX^I} \partial_{X^J} F_1 = -\frac{1}{2} C_{JKL}\bC_I{}^{KL}  \,.
    \end{align}
    Note that if boundary conditions are imposed such that $\Fbcov$ is homogeneous of degree $(0,0)$, then the associated $F_1$ has the scaling behavior $F_1(\lambda X, \bar{\lambda}\bX) = F_1(X,\bX) - \left(\frac{\chi}{24}-1\right)\log |\lambda|^2$. As $\partial_I K$ is homogeneous of degree $(-1,0)$, the derivative $\partial_I F_1$ has the same degree of homogeneity as $\partial_I \Fbcov$. By the following lemma \cite{Grimm:2007tm}, the holomorphic anomaly equations at $g \ge 2$ are agnostic as to whether $F_1$ or $\Fbcov$ appears on the right-hand side.
\end{remark}

\begin{lemma}
    Let $K_J = \partial_J K$. Then
    \begin{align} \label{eq:idsForTFvsF}
        (\partial_{\bX^K} \Delta^{\tau,IJ}) K_J = 0 \quad \text{and} \quad D_I K_J = K_I K_J \,. 
    \end{align}
    Hence, for $g\ge 2$, the right-hand side of the holomorphic anomaly equation \eqref{eq:HAEg} is unchanged if $\Fbcov$ is replaced by $F_1$ as defined in \eqref{eq:defFwiddle}.
\end{lemma}
\begin{proof}
    By $\e^{-K} = \ii \left( P_I\bX^I  - X^I \bP_I\right)$ and using the homogeneity of $\bP_I$, we have $\partial_J \e^{-K} = -\ii \bX^I \Delta_{\tau,IJ}$. This allows us to express $K_J$ as
    \begin{align} \label{eq:exprForKJ}
        K_J =  \ii\, \e^{K} \Delta_{\tau,JI} \bX^I \,.
    \end{align}
    By $\partial_{\bX^K} \Delta^{\tau,IJ} = - \Delta^{\tau,IL} \bC_{KLM} \Delta^{\tau,MJ}$, we conclude that
    \begin{align}
        (\partial_{\bX^K} \Delta^{\tau,IJ}) K_J =- \ii\, \e^{K}\Delta^{\tau,IL} \bC_{KLM} \bX^M =0 \,,
    \end{align}
    by the homogeneity of $\bC_{IJK}$. The second identity in \eqref{eq:idsForTFvsF} follows by $D_I K_J = \partial_I K_J + C_{IJK}\Delta^{\tau,KL}K_L $ and 
    \begin{align}
        \partial_I K_J = K_I K_J - \ii \, e^K C_{IJK} \bX^{K} \,, \quad C_{IJK}\Delta^{\tau,KL} K_L = \ii\,\e^K\, C_{IJK}  \bX^{K}  \,,
    \end{align}
    where we have used \eqref{eq:exprForKJ} for the second equality.

    Turning now to the holomorphic anomaly equations \eqref{eq:HAEg}, at all genera above 2, $\Fbcov$ only enters on the right-hand side of the equation in the sum over genera. The difference between the expression evaluated on $F_1$ rather than $\Fbcov$ is thus proportional to $K_I$, and cancels by the first identity in \eqref{eq:idsForTFvsF} upon contraction with $\bC_{I}{}^{JK}$. At genus 2, the difference also involves a term proportional to $D_I K_J$, which cancels upon contraction with $\bC_{I}{}^{JK} = \bC_{ILM} \Delta^{\tau,LJ}\Delta^{\tau,MK}$ by the second identity in \eqref{eq:idsForTFvsF}, followed by the first.
\end{proof}

\section{Topological string amplitudes: solutions to the holomorphic anomaly equations and their limits} \label{sec:perturbative}

In this section, we rederive and extend the results from \cite{Grimm:2007tm} regarding the general form of solutions to the holomorphic anomaly equations from the vantage point of wave function transformations introduced in \cite{Aganagic:2006wq}. An important insight from \cite{Grimm:2007tm}, following similar ideas in \cite{Yamaguchi:2004bt}, was that the topological string amplitudes $(F_g)_{g \ge 2}$ are polynomials in a matrix valued function of $X$ and $\bX$ called the propagator. Moreover, in the big moduli space formalism, the propagator captures the entire anti-holomorphic dependence of these amplitudes. Different holomorphic limits of the amplitudes can then be taken by evaluating these polynomials on special values of the propagator.

In our approach to constructing solutions to the holomorphic anomaly equations, we postpone the introduction of a propagator satisfying specific properties to the extent possible. We work on the ring $\cA$ of polynomials in a matrix $S$ with coefficients that are holomorphic functions of $X$ on some open subset $V \subset \IC^{n+1}$, i.e. elements of $\cO(V)$. This will be the home of the topological string amplitudes $(F_g)_{g \ge 2}$ of the previous section, once $S$ is appropriately specialized.

The starting point of our construction of solutions to the holomorphic anomaly equations will be a family of holomorphic functions $(\cF_g)_{g \ge 0}$ in $X$ on $V$ which we call a family of holomorphic data, or a holomorphic family for short. These will eventually correspond to the holomorphic limit of the topological string amplitudes in some frame. We then define an operator $\e^{\cO_S}$ which allows us to map the holomorphic data to polynomials $\masterPg(S;X)$, $g \ge 2$, which satisfy $\masterPg(0;X)=\cF_g$ and solve the holomorphic anomaly equations \eqref{eq:HAEg} when evaluated at $S = \bareDelta$, with $\tau$ given by $\tau = \partial_I \partial_J \cF_0$ in terms of the holomorphic data. This result is Corollary \ref{corollary:bcPg}, with which Section \ref{subsection:formalGaussians} closes.

The following two comments will hopefully help ease the reader into Section \ref{subsection:formalGaussians}. 
\begin{enumerate}[label=(\roman*), ref=(\roman*)]
    \item The operator $\eos$ implements the wave function transformation of \cite{Aganagic:2006wq}. It is the exponential of a second order differential operator in an auxiliary variable $\eta$, and we define it rigorously as acting on formal series in $g_s$ whose coefficients are polynomials in $\eta$ with coefficients in $\cO(V)$. To obtain such a series from the holomorphic partition function $\cZ = \exp \sum_{g \ge 0} \cF_g\, g_s^{2g-2}$, we evaluate $\cZ$ at $X + g_s \eta$ and remove the terms up to second order in $\eta$ in the Taylor expansion of $\frac{1}{g_s^2}\cF_0(X+g_s \eta)$ around $X$. The $g_s$-dependence of the shift ensures that each power of $\eta$ is accompanied by a power of $g_s$, and the subtraction removes all negative powers of $g_s$. The result is the series $\Phif$, a function of $\eta$ and $X$.

    \item To set the stage for the non-perturbative applications of the next sections, we need to extend the domain of the operator $\eos$ to act also on objects with $g_s$-dependence of the form $\e^{-\frac{\omega}{g_s}}\cZ$, with $\omega \in \cO(V)$, eventually a period of the Calabi-Yau threefold. Upon shifting the argument of $\omega(X)$ to $X + g_s \eta$ and Taylor expanding, we can identify the extension required by the non-perturbative context: rather than $\eos$ acting, order by order in $g_s$, on polynomials $p(\eta)$ in $\eta$, it must now act on functions of the form $\e^{-\mu \cdot \eta}p(\eta)$. We introduce the terminology {\it admissible insertion} for the former type of formal power series, and {\it weakly admissible insertion} for the latter (in fact, we will need to work with formal Laurent series, i.e. we permit a finite number of negative orders in $g_s$, see footnote \ref{footnote:LaurentSeries}).
\end{enumerate}

In Subsection \ref{subsection:holomorphicLimit}, we establish the wave function transformation property of the topological string partition function under frame change. The logic of the subsection is the following: we introduce three types of propagators -- bare, holomorphic, and covariant -- in Definition \ref{def:propagators} and rewrite the topological string amplitudes $F^\cF_g(X,\bX)$ --  constructed in Subsection \ref{subsection:formalGaussians} relative to some family $\cF$ of holomorphic data which we temporarily include in the notation via a superscript -- as polynomials in the covariant propagator. This is Remark \ref{rem:FgOfCovariantDelta}. We define the holomorphic limit of $F^\cF_g(X,\bX)$ to  different frames via frame-dependent specializations of $\masterPg$, see Definition \ref{def:twoFrames}. This enforces the wave function transformation property, see Remark \ref{rem:enforcingWFPdontPanic}. Theorem \ref{theorem:structureTheoremFg} then serves as an important tool in establishing that the $F^\cF_g(X,\bX)$ we have defined indeed can be identified with the non-holomorphic topological string partition function of \cite{Bershadsky:1993cx}. In particular, it establishes that we arrive at the same $F_g(X,\bX)$ no matter which of the families $\cFG$ we take as a starting point, see Remark \ref{rem:consequencesOfmasterTrans}\ref{rem:Fwelldefined}, and that the holomorphic limits we define are the conventional ones, see Remark \ref{rem:conventionalStory}. Subsection \ref{subsection:modular} completes the argument by showing under which assumptions the amplitudes descend from functions on $\IC^{n+1}$ to sections of line bundles $\cL^{2-2g}$ on the $n$-dimensional complex structure moduli space $\cplxM(Y)$. Under the same assumptions, we also establish that the coefficients of $\masterPg$, written as polynomials in the covariant propagator, define invariant tensors under the monodromy subgroup of $\Sp(2n+2,\IZ)$ associated to the Calabi-Yau threefold $Y$.

\subsection{Solutions to the holomorphic anomaly equations and formal Gaussians} \label{subsection:formalGaussians}
Throughout this section, $n \in \IN$ will be fixed, $V \subset \IC^{n+1}$ is an open set whose coordinates we call $X^I$, $S=(S^{IJ}) \in \Sym_{n+1}(\IC)$ is a complex symmetric $(n+1) \times (n+1)$ matrix, and $g_s$ a formal variable. When we need a norm on $\Sym_{n+1}(\IC)$, we will use $\| S\| = \max_{I,J}|S^{IJ}|$. $\cO(V)$ denotes the set of holomorphic functions on $V$. Throughout the paper, whenever the bare propagator $\bareDelta = (\taubar - \tau)^{-1}$ appears, we assume that the holomorphic data and $V$ are such that $\taubar - \tau$ is invertible on $V$. For $\cF_0$ the pre-potential of a compact Calabi-Yau threefold, this is always the case; see e.g. \cite[appendix B.3]{Bonisch:2022slo} for a discussion of such matters.

\begin{definition}
    Let $\cA = \cO(V)[S]$ be the ring of polynomials in the variables $S^{IJ}$ with coefficients holomorphic in $X$, and $\partialS{IJ}$ the symmetrized derivative satisfying 
    \begin{align}
        \partialS{IJ} S^{KL} = \frac{1}{2} \left( \delta^K_I \delta^L_J + \delta^L_I \delta^K_J \right) \,.
    \end{align}
    On $\cA$, we define the derivative
    \begin{align}
        \nabla_K = \partial_K + (S C_K S)^{MN} \partialS{MN} \,, \quad (S C_K S)^{MN}= S^{MI} C_{KIJ} S^{JN} \,.
    \end{align}
    For a covector $V_K$ which takes values in $\cA$, we define the covariant derivative
    \begin{align}
        D_L V_K = \nabla_L V_K + C_{KLM}S^{MN}V_N \,. 
    \end{align}
\end{definition}

\begin{remark} \label{rem:Sremarks}
    \leavevmode
    \begin{enumerate}[label=(\alph*), ref=(\alph*)]
        \item The definition of $\partialS{IJ}$ allows us to take derivatives $c^{IJ}\partialS{IJ}$ for symmetric matrices $(c^{IJ})$ without overcounting.
        \item \label{rem:nablaTopartial}By 
    \begin{align}
        \partial_I (\taubar - \tau)^{-1} = -(\taubar - \tau)^{-1}\partial_I (\taubar - \tau) (\taubar - \tau)^{-1} = (\taubar - \tau)^{-1}C_I(\taubar - \tau)^{-1} \,,
    \end{align}
    $\nabla_K$ reduces to the holomorphic derivative once $\bareDelta$ is substituted for $S$ in an element of $\cA$, and $D_L$ yields the covariant derivative on holomorphic sections (which we have denoted by the same symbol).
    \end{enumerate}
\end{remark}

\begin{definition} \label{def:admissInt}
     Let $\eta \in \IC^{n+1}$. We will call an element ${G\in \cO(V)[\eta]((g_s))}$ an admissible insertion.\footnote{\label{footnote:LaurentSeries}$R((g_s))$ denotes the space of formal Laurent series with coefficients in $R$, i.e. formal series in $g_s$ with bounded negative degree.} For $G$ an admissible insertion and $\mu \in \cO(V)^{n+1}$, we will call an expression of the form $\e^{\mu\cdot \eta}G$ a weakly admissible insertion.
\end{definition}

\begin{definition}
    We define the $S$-bracket of an admissible or weakly admissible insertion $G$ to be
    \begin{align} \label{eq:Sbracket}
        \langle G \rangle_S = \e^{\frac{1}{2}S^{IJ} \partialEtaI \partialEtaJ}\big|_{\eta =0} G  \,,
    \end{align}
    with the $\eta$-derivatives acting order by order in $g_s$. We also introduce the notation
    \begin{align}
        \cO_S=\frac{1}{2}S^{IJ} \partialEtaI \partialEtaJ \,, \quad \text{such that}\quad \e^{\frac{1}{2}S^{IJ} \partialEtaI \partialEtaJ}=\e^{\cO_S}  \,.
    \end{align}
\end{definition}

\begin{remark} \label{rem:diffeos}
    When acting on admissible insertions, we note that
        \begin{equation} \label{eq:derSofBracket}
            \partial^S_{IJ}\, \eos = \frac{1}{2} \partialEtaI \partialEtaJ \, \eos \,,
        \end{equation}
    as $\eos$ acts as a finite sum at each order in $g_s$.
\end{remark}

\begin{lemma} \label{lemma:SbracketAnalytic}
    Let $\mu \in \cO(V)^{n+1}$, and let $G$ be an admissible insertion. Then
    \begin{align} \label{eq:completingSquare}
        \e^{\frac{1}{2}S^{IJ} \partialEtaI \partialEtaJ} \e^{\mu \cdot \eta} G = \e^{\frac{1}{2}\mu S \mu} \e^{\mu \cdot \eta} \e^{\mu S\partial_\eta}\e^{\frac{1}{2}S^{IJ} \partialEtaI \partialEtaJ}G \,.
    \end{align}
\end{lemma}
\begin{proof}
    We have
    \begin{align} 
        \partialEtaI \circ\e^{\mu \cdot \eta} = \e^{\mu \cdot \eta} \circ \left(\mu_I + \partialEtaI \right) \,.
    \end{align}
    Hence,
    \begin{align}
        \e^{\frac{1}{2}S^{IJ} \partialEtaI \partialEtaJ} \e^{\mu \cdot \eta} G &= \sum_{k=0}^\infty \frac{1}{k!}\left( \frac{1}{2}S^{IJ} \partialEtaI \partialEtaJ \right)^k  \e^{\mu \cdot \eta} G \\
        &= \e^{\mu \cdot \eta}\sum_{k=0}^\infty \frac{1}{k!}\left( \frac{1}{2}S^{IJ}(\mu_I +\partialEtaI)(\mu_J + \partialEtaJ) \right)^k   G \label{eq:sweaklypenu}\\
        &= \e^{\frac{1}{2}\mu S \mu}\e^{\mu \cdot \eta}\e^{\mu S\partial_\eta}\e^{\frac{1}{2}S^{IJ} \partialEtaI \partialEtaJ}G \,, \label{eq:sweaklyu}
    \end{align}
     where the last step follows as the three summands in the exponent commute. Regarding convergence, note that order by order in $g_s$, $G$ is a polynomial in $\eta$, on which the operators $\mu S \partial_\eta$ and $\cO_S$ act nilpotently. The sum over $k$ is therefore the product of the exponential series of the $\eta$-independent function $\frac{1}{2}\mu S \mu$ and a finite sum; it converges absolutely, and the reordering leading from \eqref{eq:sweaklypenu} to \eqref{eq:sweaklyu} is justified.
\end{proof}

\begin{remark} \label{rem:formBracketAdmissible}
    The $S$-bracket of an admissible insertion lies in $\cA((g_s))$, while, by
    Lemma \ref{lemma:SbracketAnalytic}, the $S$-bracket of a weakly admissible insertion $\e^{\mu \cdot \eta}G$ lies in $\e^{\frac{1}{2} \mu S\mu} \cA((g_s))$. 
\end{remark}

\begin{definition} \label{def:holomorphicData}
    For $g \in \IN_0$, let $\mfrf_g \in \cO(V)$. We call the family $\mfrf=(\mfrf_g)_{g \in \IN_0 }$ a family of holomorphic data (relative to $V$) or a holomorphic family for short. For each such family, we define $\tau_{IJ} = \partial_I \partial_J \mfrf_0$ and $C_{IJK} = \partial_I \partial_J \partial_K \mfrf_0$, and we assign to $\mfrf$ 
    \begin{enumerate}[label=(\roman*), ref=(\roman*)]
        \item the two generating series
        \begin{align} \label{eq:twoGeneratingSeries}
            \ZfOne(X) = \exp \left(\sum_{g=1}^\infty g_s^{2g-2}\mfrf_g(X) \right) \,, \quad \ZfZero(X) = \e^{\frac{1}{g_s^2} \mfrf_0(X)} \ZfOne(X) \,,
        \end{align}
        where we call $\ZfZero$ the partition function associated to the holomorphic data,
        \item the admissible insertion $\Phif$ defined via
        \begin{align} \label{eq:defPhif}
            \Phif(\eta, X;g_s) = \e^{-\frac{1}{g_s^2}\intker(g_s\eta,X)}\ZfZero(X+g_s \eta) \,,
        \end{align}
        where
        \begin{align} \label{eq:defIntKer}
            \intker(g_s\eta,X) =   \mfrf_0(X) + g_s\,\eta^I \partial_I \mfrf_0(X) + \frac{1}{2}g_s^2\, \eta^I \eta^J \tau_{IJ}(X) \,,
        \end{align}
        \item and the $S$-bracket of $\Phif$,\footnote{Below, we will also introduce $\ZholdataFOne(\eta)$. In that notation, $\ZholdataFOne = \ZholdataFOne(0).$}
        \begin{align}
            \ZholdataFOne= \langle \Phif \rangle_{S} \,.
        \end{align}
    \end{enumerate}
    We finally define the double $S$-bracket by
    \begin{align} \label{eq:defDoubleS}
        \llangle \, \ZfZero \, \rrangle_S = \langle \Phif \rangle_S \,.
    \end{align}
\end{definition}

\begin{remark} \label{rem:PhifIsAdmissible}
    $\Phif$ is an admissible insertion, because, defining
    \begin{align} \label{def:fullIntKer}
        \fullIntKer(\xi,X) = \fz(X+\xi) - \intker(\xi,X) = \sum_{k\ge 3} \frac{1}{k!}(\xi\cdot \partial)^k \fz(X) \,,
    \end{align}
    we have
    \begin{align}
        K(g_s \eta,X) = \cO(g_s^3) \,.
    \end{align}
\end{remark}

\begin{remark} \label{rem:comparisonToGaussian}
    The operator $\eos$ implements a formal Gaussian integration, up to the square root of a determinant which will play a role below. The authors of \cite{Aganagic:2006wq} consider a formal Gaussian integral acting on a formal power series $G(X+\xi)$, 
    \begin{align}
        \int d\xi \, \e^{-\frac{1}{2g_s^2}(S^{-1})_{IJ}\xi^I \xi^J} G(X+\xi) \,.
    \end{align}
    Up to normalization, the integral is shorthand for the action of an operator $\e^{\frac{g_s^2}{2}S^{IJ}\partial_{\xi^I} \partial_{\xi^J}}$ on $G(X+\xi)$, evaluated at $\xi=0$.\footnote{Intuitively, this follows by writing $G(X+\xi) = \e^{\xi^I \partial_I} G(X)$ and performing the Gaussian integration over $\xi$ with $\partial_I$ playing the role of a source: completing the square yields $\e^{\frac{g_s^2}{2}S^{IJ}\partial_I \partial_J}G(X)$, and $\partial_I$ acting on $G(X)$ coincides with $\partial_{\xi^I}$ acting on $G(X+\xi)$.} We will continue referring to $G$ as an insertion. When the insertion is of the form $\cZ^{\cF}$ as introduced in \eqref{eq:twoGeneratingSeries} above, the authors of \cite{Aganagic:2006wq} define the formal integral by considering an expansion around the saddle point of the order $\frac{1}{g_s^2}$ contributions to the exponent, i.e. the combination of the Gaussian kernel and the genus 0 amplitude, thereby avoiding $\xi/g_s$ terms in the exponent. We find it more convenient to work with the variable $\eta = \xi/g_s$. Furthermore, in the language of formal Gaussian integrals, the non-perturbative context requires evaluating integrals of the form
    \begin{align} \label{eq:formalNonPert}
        \int d\xi \,\e^{-\frac{1}{2g_s^2}(S^{-1})_{IJ}\xi^I \xi^J} \e^{-\frac{\omega(X+\xi)}{g_s}}G(X+\xi) \,.
    \end{align}
    As the expression multiplying the Gaussian is no longer a formal power series in $g_s$, the formal integral \eqref{eq:formalNonPert} as it stands is ill-defined. The natural extension of formal Gaussian integration to such insertions is via a prescription based on completing the square in conventional Gaussian integration. In terms of the variable $\eta$, no such additional definition is required: $\eos$ acts on the product of an exponential linear in $\eta$ and a polynomial, where it is well-defined, and the identity \eqref{eq:completingSquare} precisely reproduces this prescription.
\end{remark}

\begin{theorem} \label{theorem:structureEquation}
    Let $\cF$ be a family of holomorphic data, and let
    \begin{align} \label{eq:defZFOne}
        \ZholdataFOne(\eta) = \left( \e^{\cO_S}\Phif \right)(\eta) \,,
    \end{align}
    so that the $S$-bracket \eqref{eq:defDoubleS} is $\ZholdataFOne(0)$.
    Then
    \begin{align} \label{eq:structureEquation}
        \partialEtaI \ZholdataFOne(\eta) = g_s \left(\cD_I + \frac{1}{2}C_{IJK} \eta^J \eta^K+C_{IJK}\eta^J S^{KL} \partialEtaL \right)\ZholdataFOne(\eta) \,, 
    \end{align}
    where 
    \begin{align}
        \quad \cD_I = \nabla_I + \frac{1}{2}C_{IJK}S^{JK} \,.
    \end{align}
\end{theorem}

\begin{proof}
    A $\partialEtaI$-derivative can be traded for a $\partial_I$ derivative by noting that
    \begin{align}
        \partialEtaI \intker(g_s\eta,X) = g_s \partial_I \intker(g_s\eta,X) - \frac{1}{2}g_s^3 \eta^J \eta^K C_{IJK} \,.
    \end{align}
    Hence,
    \begin{align}
        \partialEtaI \Phif(\eta) &= \partialEtaI \left(\e^{-\frac{1}{g_s^2}\intker(g_s\eta,X)}\ZfZero(X+g_s \eta)\right) \nonumber \\
        &= \e^{-\frac{1}{g_s^2}\intker(g_s\eta,X)} \left(-\frac{1}{g_s^2}\partialEtaI \intker(g_s \eta,X) + \partialEtaI \right)\ZfZero(X+g_s \eta) \nonumber\\
        &= \e^{-\frac{1}{g_s^2}\intker(g_s\eta,X)} \left(-\frac{1}{g_s}\partial_I \intker(g_s \eta,X) + \frac{1}{2}g_s \eta^J \eta^K C_{IJK}+ g_s\partial_I  \right)\ZfZero(X+g_s \eta) \nonumber\\
        &= g_s\left(\partial_I + \frac{1}{2} \eta^J \eta^K C_{IJK} \right)\Phif( \eta) \,.\label{eq:delEtaViaDel}
    \end{align}
    As $\e^{\cO_S}$ commutes with $\partial_\eta$ and with $\partial_I$, this gives
    \begin{align}\label{eq:divZetaRaw}
        \partialEtaI \ZholdataFOne(\eta) = g_s \partial_I \ZholdataFOne(\eta) + \frac{g_s}{2} C_{IJK} \e^{\cO_S} \left(\eta^J \eta^K \Phif(\eta)\right) \,.
    \end{align}
    To move the operator $\e^{\cO_S}$ past the two $\eta$ factors, note that 
    \begin{align}
        \left[ \cO_S,\eta^I \right] = S^{IJ} \partialEtaJ \,.
    \end{align}
    As the right-hand side commutes with $\cO_S$, this yields
    \begin{align} \label{eq:etaToDiv}
        \e^{\cO_S} \eta^I = \left( \eta^I + S^{IJ} \partialEtaJ \right) \e^{\cO_S} 
    \end{align}
    as an operator equality when acting on polynomials in $\eta$. Applying the identity twice yields
    \begin{align}\label{eq:eOSpast}
        \e^{\cO_S} \left(\eta^I \eta^J\Phif(\eta) \right)  &= \left( \eta^I + S^{IK} \partialEtaK \right) \left( \eta^J + S^{JL} \partialEtaL \right)\e^{\cO_S} \Phif(\eta) \,.
    \end{align}
    Finally, by Remark \ref{rem:diffeos}, $\partialEtaK \partialEtaL \e^{\cO_S} = 2 \partialS{KL} \e^{\cO_S}$\,. Together with \eqref{eq:divZetaRaw} and \eqref{eq:eOSpast}, this yields the claim.
\end{proof}

\begin{corollary} \label{corollary:onePoint}
    Let $\mfrf$ be a family of holomorphic data. Then
    \begin{align}
        \langle \partialEtaI \Phif \rangle_S = g_s \cD_I \langle \Phif \rangle_S  \,.
    \end{align}
\end{corollary}
\begin{proof}
    This follows from Theorem \ref{theorem:structureEquation} by evaluating at $\eta = 0$.
\end{proof}

\begin{corollary} \label{corollary:twoPoint}
    Let $\mfrf$ be a family of holomorphic data. Then
    \begin{align}
        \langle \partialEtaI \partialEtaJ \Phif \rangle_S = g_s^2 \left(\cD_J \cD_I + C_{IJK}S^{KL} \cD_L \right) \langle  \Phif \rangle_S  \,.
    \end{align}
\end{corollary}

\begin{proof}
    Differentiating \eqref{eq:structureEquation} with regard to $\eta^J$ and evaluating at 0 yields
    \begin{align}
        \partialEtaJ\partialEtaI \ZholdataFOne(0) = g_s \left(\cD_I \partialEtaJ +C_{IJK} S^{KL} \partialEtaL \right)\ZholdataFOne(0) \,.
    \end{align}
    The claim follows by Corollary \ref{corollary:onePoint}.
\end{proof}

\begin{lemma} \label{lemma:formOfZf}
    Let $\cF$ be a family of holomorphic data, and let $\ZholdataFOne$ be the associated $S$-bracket of $\Phif$. Then
    \begin{align} \label{eq:formLogZf}
        \log \ZholdataFOne = \mfrf_1 + \sum_{g\ge2} g_s^{2g-2} \masterPg(S;X) \,, \quad \masterPg \in \cA \,,
    \end{align}
    and the polynomials $\masterPg$ satisfy
    \begin{enumerate}[label=(\alph*), ref=(\alph*)]
        \item \label{lem:formPg} $\masterPg(S;X) = \cF_g(X) + R^{\cF}_g(S;X)$, where $R^{\cF}_g \in \cA$ and $R^{\cF}_g(0;X) = 0$. In particular,
        \begin{align} \label{eq:PgBoundary}
            \masterPg(0;X) = \mfrf_g(X) \,.
        \end{align}
        The $R^{\cF}_g$ depend on the holomorphic family $\cF$ only via $C_{IJK}$, $\partial_I \cF_1$, and $\cF_h$ for $ 2 \le h < g$. 

        \item \label{lem:homogeneityPg} Assume that $C_{IJK}$ and $\partial_I \cF_1$ are homogeneous of degree $-1$ (the former is the case if $\cF_0$ is homogeneous of degree 2), and the $\cF_h$ are homogeneous of degree $2-2h$ for $2 \le h < g$. Then, for every $S$, the function $X \mapsto R^{\cF}_g(S;X)$ is homogeneous of degree $2-2g$. Consequently,
        \begin{align}
            X^L \partial_L \masterPg(S;X) - (2-2g) \masterPg(S;X) = X^L \partial_L\cF_g(X) - (2-2g) \cF_g(X) 
        \end{align}
        at fixed $S$, and $\masterPg(S;\cdot)$ is homogeneous of degree $2-2g$ if and only if $\cF_g$ is.
    \end{enumerate}
\end{lemma}
\begin{proof}
    From its definition \eqref{eq:defPhif},
    \begin{align} \label{eq:PhifExplicit}
        \Phif = \exp\left({\frac{1}{3!}g_s \eta^I \eta^J \eta^K C_{IJK}(X) + \cdots}\right)\exp\left(\cF_1(X+g_s \eta)+\sum_{g\ge2} {g_s^{2g-2}}\cF_{g}(X+g_s \eta) \right) \,.
    \end{align}
    In particular, it is of the form $\e^{\mfrf_1(X)}(1+\cO(g_s))$ and therefore admissible (see Remark \ref{rem:PhifIsAdmissible}). By Remark \ref{rem:formBracketAdmissible}, its bracket is thus an element of $\cA((g_s))$. The powers of $g_s$ that occur follow from the form \eqref{eq:PhifExplicit} and the fact that no odd powers of $\eta$ survive the action of the operator $\e^{\frac{1}{2}S^{IJ}\partialEtaI \partialEtaJ}\big|_{\eta =0}$. This establishes the form \eqref{eq:formLogZf}. 
     
    \begin{enumerate}[label=(\alph*), ref=(\alph*)]
        \item Let $\cF^{<g}$ denote the holomorphic family obtained from $\cF$ by setting $\cF_h = 0$ for $h \ge g$. Then
        \begin{align}
            \Phif= \Phi^{\cF^{<g}} \exp \left(\sum_{h\ge g} {g_s^{2h-2}}\cF_{h}(X+g_s \eta) \right)  = \Phi^{\cF^{<g}} \left(1+ g_s^{2g-2} \cF_g(X)\right) + \e^{\cF_1(X)} \cO(g_s^{2g-1}) \,,
        \end{align}
        where the coefficients of the remainder are polynomials in $\eta$. Taking the $S$-bracket yields
        \begin{align}
            \langle \, \Phif\, \rangle_S = \langle \, \Phi^{\cF^{<g}}\, \rangle_S\left(1+ g_s^{2g-2} \cF_g(X)\right) + \e^{\cF_1(X)} \cO(g_s^{2g-1}) \,.
        \end{align}
        Taking the logarithm and comparing the coefficients of $g_s^{2g-2}$ establishes 
        \begin{align} \label{eq:formPgInProof}
            \masterPg(S;X) = \cF_g(X) + R^{\cF}_g(S;X) \quad \text{with} \quad R^{\cF}_g = \cP^{\cF^{<g}}_g \,. 
        \end{align}
        At $S=0$, the $S$-bracket implements evaluation at $\eta = 0$. This yields \eqref{eq:PgBoundary} and therefore, together with \eqref{eq:formPgInProof}, $R^{\cF}_g(0;X)=0$. Finally, as visible in \eqref{eq:PhifExplicit}, $\Phi^{\cF^{<g}}$ depends on $\cF_0$ only via $\cF_0 - k$, hence via $C_{IJK}$ and its derivatives, and on $\cF_1$ only via the prefactor $\e^{\cF_1(X)}$, which does not contribute to the logarithm beyond $g_s^0$, and via $\cF_1(X+g_s \eta)-\cF_1(X)$, hence via $\partial_I \cF_1$ and its derivatives.

        \item We first establish a scaling identity that holds for an arbitrary holomorphic family $\cF$. Let $V' \Subset V$ and let $\lambda$ be sufficiently close to 1 so that $\lambda V' \subset V$. On $V'$, define the family $\cF^{\lambda}$ by
        \begin{align}
            \cF^{\lambda}_h(X) = \lambda^{2h-2} \cF_h(\lambda X) \,, \quad h \in \IN_0 \,. 
        \end{align}
        Then $\cZ^{\cF^{\lambda}}(X;g_s) = \cZ^{\cF}(\lambda X;\lambda g_s)$, where we have indicated the dependence on $g_s$ of the function $\cZ^{\cF}$ introduced in \eqref{eq:twoGeneratingSeries} above, and the function \eqref{eq:defIntKer} of the family $\cF^\lambda$ is
        \begin{align}
            k^\lambda(g_s \eta, X) = \lambda^{-2} \left(\cF_0(\lambda X) + \lambda g_s\,\eta^I (\partial_I \cF_0)(\lambda X) + \frac{1}{2} \lambda^2 g_s^2\, \eta^I \eta^J \tau_{IJ}(\lambda X)\right) = \lambda^{-2} k(\lambda g_s \eta, \lambda X) \,.
        \end{align}
        Hence, by the definition \eqref{eq:defPhif} of $\Phif$,
        \begin{align}
            \Phi^{\cF^{\lambda}}(\eta,X;g_s) = \Phif(\eta, \lambda X;\lambda g_s)\,.
        \end{align}
        The operator $\eos$ acts on the variable $\eta$ only, hence $\langle \, \Phi^{\cF^{\lambda}}\, \rangle_S(X;g_s) = \langle \, \Phif \, \rangle_S(\lambda X;\lambda g_s)$. Taking the logarithm and comparing coefficients of $g_s^{2g-2}$ gives
        \begin{align} \label{eq:scalingPg}
            P^{\cF^{\lambda}}_g (S;X) = \lambda^{2g-2} \masterPg(S;\lambda X) \,.
        \end{align}
        As every point $X \in V$ has a neighborhood of the form $V'$, this relation holds on $V$. We now apply it to the holomorphic family $\cF^{<g}$. By the homogeneity assumptions in the hypothesis, 
        \begin{align}
            \partial_I \partial_J \partial_K (\cF^{<g}_0)^{\lambda}(X) = \lambda C_{IJK}(\lambda X)= C_{IJK}(X) \,, \quad \partial_I(\cF^{<g}_1)^{\lambda}(X) = \lambda (\partial_I \cF_1)(\lambda X)= \partial_I \cF_1(X) \,,
        \end{align}
        and $(\cF^{<g}_h)^\lambda = \cF_h$ for $2 \le h <g$, while $(\cF^{<g}_h)^\lambda = 0$ for $h \ge g$. Hence, by \ref{lem:formPg} applied to the families $\cF^{<g}$ and $(\cF^{<g})^\lambda$, the polynomials $P_g$ of the two families coincide. As the polynomials $R_g$ in turn coincide for the families $\cF^{<g}$ and $\cF$, \eqref{eq:scalingPg} reads
        \begin{align}
            R^{\cF}_g (S;X) = \lambda^{2g-2} R^{\cF}_g(S;\lambda X)\,,
        \end{align}
        which is the homogeneity of $R^{\cF}_g(S;\cdot)$ of degree $2-2g$. The remaining statement now follows from \ref{lem:formPg}.
    \end{enumerate}
\end{proof}

\begin{theorem} \label{theorem:derZf}
    Let $\cF$ be a family of holomorphic data, and let $\ZholdataFOne$ be the associated $S$-bracket of $\Phif$. $\ZholdataFOne$ satisfies the equation
    \begin{align}
        \partialS{KL} \ZholdataFOne = \frac{g_s^2}{2}\left(\cD_L \cD_K + C_{KLJ}S^{JM} \cD_M \right)\ZholdataFOne \quad\text{with} \quad
        \cD_K = \nabla_K + \frac{1}{2}C_{KIJ}S^{IJ} \,.
    \end{align}
\end{theorem}
\begin{proof}
   By Remark \ref{rem:diffeos},
   \begin{align}
       \partialS{IJ}\langle \Phif \rangle_S = \frac{1}{2} \langle \partialEtaI \partialEtaJ \Phif \rangle_S \,.
    \end{align}
    The theorem now follows by Corollary \ref{corollary:twoPoint}.    
\end{proof}

\begin{corollary}
    Let $\mfrf$ be a family of holomorphic data, and let $\ZholdataFOne$ be the associated $S$-bracket of $\Phif$. Let
    \begin{align} \label{eq:defmfrfK}
        F_K = \frac{\cD_K \ZholdataFOne}{\ZholdataFOne} = \sum_{g=1}^\infty g_s^{2g-2} F^{(g)}_K \,.
    \end{align}
    Then 
    \begin{align} \label{eq:nonHolFder}
        F^{(1)}_K = \partial_K \mfrf_1 + \frac{1}{2} C_{KIJ}S^{IJ} \,, \quad F^{(g)}_K = \nabla_K \masterPg \quad \text{for} \quad g \ge 2 \,,
    \end{align}
    where the polynomials $\masterPg \in \cA$, $g\ge2$, introduced in Lemma \ref{lemma:formOfZf}, satisfy the equation 
    \begin{align} \label{eq:HAEforP}
        \partialS{IJ} \masterPg = \frac{1}{2} \left( D_I \mfrF^{(g-1)}_J + \sum_{h=1}^{g-1} \mfrF^{(h)}_I \, \mfrF^{(g-h)}_J \right)\,.
    \end{align}
\end{corollary}

\begin{proof}
    Since $\cD_K = \nabla_K + \frac{1}{2} C_{KIJ}S^{IJ}$ and $\nabla_K$ is a derivation,
    \begin{align}
        F_K = \nabla_K \log \ZholdataFOne + \frac{1}{2} C_{KIJ}S^{IJ} \,.
    \end{align}
    By Lemma \ref{lemma:formOfZf}, $F_K$ thus indeed has an expansion in $g_s$ of the form \eqref{eq:defmfrfK}, with
    \begin{align}
        F_K^{(1)} =\partial_K \mfrf_1 + \frac{1}{2}C_{KIJ}S^{IJ} \,.
    \end{align}
    To constrain the coefficients of $F_K$ at $g \ge 2$, we invoke Theorem \ref{theorem:derZf} to write
    \begin{align}
        \frac{\partialS{KL} \ZholdataFOne}{\ZholdataFOne} = \frac{g_s^2}{2} \left( \frac{1}{\ZholdataFOne} \cD_L \left( \ZholdataFOne \,F_K \right) + C_{KLJ} S^{JM} \mfrF_M \right) \,.
    \end{align}
    To express the right-hand side of this equation purely in terms of $F_K$, we use
    \begin{align}
        \cD_L \left( \ZholdataFOne \,F_K \right) = (\nabla_L \ZholdataFOne)F_K + \ZholdataFOne \nabla_L F_K + \frac{1}{2}C_{LIJ}S^{IJ} \ZholdataFOne F_K 
    \end{align}
    and 
    \begin{align}
        \nabla_L \ZholdataFOne =  \left( \cD_L  - \frac{1}{2}C_{LIJ}S^{IJ} \right) \ZholdataFOne = \left(F_L - \frac{1}{2} C_{LIJ} S^{IJ} \right)\ZholdataFOne  
    \end{align}
    to obtain
    \begin{align}
        \frac{\partialS{KL} \ZholdataFOne}{\ZholdataFOne} = \frac{g_s^2}{2} \left( \nabla_L F_K + C_{KLJ}S^{JM} F_M + F_K F_L \right) = \frac{g_s^2}{2} \left( D_L F_K  + F_K F_L \right) \,.
    \end{align}
    By definition of the polynomials $P^\mfrf_g$ in Lemma \ref{lemma:formOfZf}, the left-hand side of this equation equals
    \begin{align}
        \frac{\partialS{KL} \ZholdataFOne}{\ZholdataFOne} = \sum_{g=2}^\infty g_s^{2g-2} \partialS{KL} P^{\mfrf}_g  \,.
    \end{align}
    Comparing orders of $g_s$ on both sides of this equation completes the proof.
\end{proof}

\begin{remark}\label{rem:derconj}
    Note that by the relation $\partial (\det A)^{\frac{1}{2}} = \frac{1}{2}\Tr(A^{-1}\partial A)(\det A)^{\frac{1}{2}}$ for an invertible matrix $A$,
    \begin{align}
        (\det S)^{-\frac{1}{2}}\nabla_K (\det S)^{\frac{1}{2}} = \nabla_K + \frac{1}{2} \Tr \left(S^{-1} (S C_K S)\right) = \cD_K \,.
    \end{align}
    Hence, the definition \eqref{eq:defmfrfK} of $F_K$ can be written as
    \begin{align}
        F_K = \nabla_K \log\left[(\det S)^{\frac{1}{2}}\ZholdataFOne \right]= \sum_{g=1}^\infty g_s^{2g-2} F^{(g)}_K \,.
    \end{align}
    As $\nabla_K$ specializes to the derivative $\partial_K$ when $S$ is specialized to $\DeltaTau$, $F_K^{(1)}$ as given in \eqref{eq:nonHolFder} specializes upon this substitution to the $\partial_K$-derivative of the constant (genus $1$) contribution to the exponent of $(\det \DeltaTau)^{\frac{1}{2}}\ZholdataFOne \big|_{S = \DeltaTau}$.
\end{remark}

\begin{corollary}\label{corollary:bcPg}
    Let the matrix-valued function $\Delta = (\Delta^{IJ}(X,\bX))$ satisfy 
    \begin{align} \label{eq:twoConditionsOnDelta}
        \partial_I \Delta = \Delta C_I \Delta \quad \text{and} \quad \partial_{\bX^I} \Delta= -\Delta\bC_{I} \Delta \,.
    \end{align}
    Then
    \begin{align}
        F_1(X,\bX) = \cF_1(X) + \frac{1}{2} \log \det \Delta \,, \qquad F_g(X,\bX) = \masterPg(\Delta;X) \quad \text{for } g \ge 2 \,,
    \end{align}
    satisfy the holomorphic anomaly equations \eqref{eq:HAEoneTilde} and \eqref{eq:HAEg} respectively, and $\partial_K F_g = F^{(g)}_K \big|_{S=\Delta}$ for all $g \ge 1$.
\end{corollary}
    
\begin{proof}
        At genus 1, by $\partial_K \Delta = \Delta C_K \Delta$,
    \begin{align}
        \partial_K F_1 = \partial_K \cF_1 + \frac{1}{2} \operatorname{Tr} \left( \Delta^{-1} \partial_K \Delta \right) = \partial_K \cF_1 + \frac{1}{2} C_{KIJ} \Delta^{IJ} = F^{(1)}_K \Big|_{S = \Delta} \,.
    \end{align}
    Taking the anti-holomorphic derivative and using $\partial_{\bX^I} \Delta = - \Delta \bar{C}_I \Delta$, we obtain
    \begin{align}
        \partial_{\bX^I} \partial_J F_1 = \frac{1}{2} C_{JKL} \, \partial_{\bX^I} \Delta^{KL} = - \frac{1}{2} C_{JKL} \bar{C}_I{}^{KL} \,,
    \end{align}
    which is the holomorphic anomaly equation \eqref{eq:HAEoneTilde} at genus 1.

    For $g \ge 2$, by Remark \ref{rem:Sremarks}\ref{rem:nablaTopartial}, the derivative operators $\nabla_I$ specialize to $\partial_I$ when $S$ is evaluated on $\Delta$ satisfying the holomorphic derivative relation of \eqref{eq:twoConditionsOnDelta}. Hence, for $S = \Delta$, the $F_K^{(g)}$ defined in \eqref{eq:nonHolFder} are the $\partial_K$-derivatives of the $F_g$ defined in the hypothesis, and the right-hand side of \eqref{eq:HAEforP} maps to $\frac{1}{2}\times$ the bracket on the right-hand side of the holomorphic anomaly equations \eqref{eq:HAEg}. By
    \begin{align}
        \partial_{\bI} F_g(X,\bX) = \left(\partial_{\bI}\Delta^{JK}\right) \partialS{JK}\masterPg \big|_{S = \Delta} \,,
    \end{align}
    the claim follows by substituting the anti-holomorphic derivative relation of the hypothesis.
\end{proof}

\begin{remark}
    Corollary \ref{corollary:bcPg} introduces non-holomorphic amplitudes $F_g$ for $g \ge 1$. At genus 0, there is no holomorphic anomaly equation, and no non-holomorphic completion: the prepotential $F_0$ of Section \ref{section:review}, defined via $P_I = \partial_I F_0$, coincides with the genus 0 member $\cF_0$ of the family of holomorphic data. We will use the notations $F_0$ and $\cF_0$ interchangeably. Note that unlike the amplitudes $F_g$ for $g \ge 1$, $F_0$ does depend on the choice of frame, see Definition \ref{def:twoFrames}\ref{def:FzeroG}.
\end{remark}

\begin{remark}
    We return to the question of homogeneity of the topological string amplitudes raised in Section \ref{subsection:bigVsmall}. By Lemma \ref{lemma:homogeneityFg}, the failure of the amplitudes to be homogeneous is measured by holomorphic, and at genus 1 also anti-holomorphic, functions: $X^I \partial_I \Fbcov$ and $\bX^I \partial_{\bX^I} \Fbcov$ at genus 1, and $X^I \partial_I F_g - (2-2g) F_g$ for $g \ge 2$. We can now make explicit how these are removed by a choice of holomorphic data. At genus 1, by \eqref{eq:defFwiddle} and Corollary \ref{corollary:bcPg},
    \begin{align}
        \Fbcov = \cF_1(X) + \frac{1}{2} \log \det \bareDelta(X,\bX)  + \left(1 - \frac{\chi}{24} \right)K(X,\bX) + g(\bX)
    \end{align}
    solves \eqref{eq:HAEone} for arbitrary holomorphic $\cF_1(X)$ and anti-holomorphic $g(\bX)$. By $X^I \partial_I \bareDelta=0$ and $X^I K_I = -1$,
    \begin{align}
        X^I \partial_I \Fbcov = X^I \partial_I \cF_1 - \left( 1- \frac{\chi}{24} \right) \,.
    \end{align}
    Hence, $\Fbcov$ is homogeneous of degree 0 in $X$ if and only if $X^I \partial_I \cF_1 = 1- \frac{\chi}{24}$, and likewise homogeneous of degree 0 in $\bX$ if and only if $\bX^I \partial_{\bX^I} g = 1- \frac{\chi}{24}$. In particular, $\partial_I \cF_1$ is then homogeneous of degree $-1$. For $g \ge 2$, as $\bareDelta$ is homogeneous of degree 0, it follows inductively from Lemma \ref{lemma:formOfZf}\ref{lem:homogeneityPg} that $F_g = \masterPg(\bareDelta;X)$ is homogeneous of degree $2-2g$ in $X$ if and only if $\cF_g$ is.
\end{remark}

\subsection{The symplectically invariant topological string partition function and its holomorphic limits} \label{subsection:holomorphicLimit}

\begin{definition}
    We will call a choice of symplectic basis of $H_3(Y,\IZ)$ (or the resulting basis of periods $\begin{pmatrix} P_I \\ X^I \end{pmatrix}$ of the holomorphic 3-form $\Omega$) a choice of symplectic frame. There is a natural action of the symplectic group $\Gamma \in \Sp(2n+2,\IZ)$ on this basis. Relative to a fiducial frame, we define, for $\Gamma \in \Sp(2n+2,\IZ)$,\footnote{It is useful to define $\PG$ as a function of the corresponding $A$-period $\XG$. This requires introducing the notationally somewhat awkward $\circ \XG$ in \eqref{eq:symplecticChange}.}
    \begin{align} \label{eq:symplecticChange}
        \begin{pmatrix} \PG \circ \XG \\ \XG \end{pmatrix} = \Gamma \begin{pmatrix} P \\ X \end{pmatrix} \,.
    \end{align}
    In the following, the parametrization $\Gamma= \begin{pmatrix} A & B \\ C& D \end{pmatrix}$ will be assumed.
\end{definition}

\begin{lemma} \label{lemma:transformationBarePropagator}
    Let $\bareDelta = (\taubar - \tau)^{-1}$ be defined with regard to a fiducial frame.  Let $\Gamma  \in \Sp(2n+2,\IZ)$ be such that $M = C \tau + D$ is invertible in a neighborhood of $X \in V$, and set $H = M^{-1}C$. Then 
    \begin{align}
        \bareDeltaGamma \circ \XG = M (\bareDelta +H) M^T  \,.
    \end{align}
\end{lemma}
\begin{proof}
    See Lemma \ref{lemma:someSGids}\ref{lem:secondSGid}.
\end{proof}

\begin{definition} \label{def:propagators}
    We will call $\bareDelta = (\taubar - \tau)^{-1}$ the bare propagator. Let $\holomorphicDelta$ be a holomorphic symmetric $(n+1)\times(n+1)$ matrix on $V$. For $\Gamma \in \Sp(2n+2,\IZ)$ as in Definition \ref{def:twoFrames}, we define the holomorphic symmetric matrix $\holomorphicDeltaG$ on $\XG(V)$ via
    \begin{align} \label{eq:holPropTransf}
        \holomorphicDeltaG \circ \XG= M(\holomorphicDelta-H)M^T \,, \quad \quad M=C\tau +D\,, \,\,H=M^{-1}C  \,,
    \end{align}
    so that $\Delta^{h,\id} = \holomorphicDelta$. We call $(\holomorphicDeltaG)_\Gamma$ a family of holomorphic propagators, and $(\covariantDeltaG)_\Gamma$ with 
    \begin{align}
        \covariantDelta = \bareDelta + \holomorphicDelta \,, \quad \covariantDeltaG = \bareDeltaGamma + \holomorphicDeltaG
    \end{align}
     a family of covariant propagators.
\end{definition}

\begin{remark}
    \leavevmode
    \begin{enumerate}[label=(\alph*), ref=(\alph*)]
        \item The relation \eqref{eq:holPropTransf} imposes no condition on $\holomorphicDelta$: every holomorphic symmetric matrix on $V$ generates a family. The definition does not depend on the choice of reference frame: if \eqref{eq:holPropTransf} holds with regard to one member of the family, it holds between any two.
        
        \item By Lemma \ref{lemma:transformationBarePropagator}, $\bareDeltaGamma \circ \XG = M(\bareDelta + H)M^T$. Hence, the covariant propagator satisfies
        \begin{align}
            \covariantDeltaG \circ \XG= M \covariantDelta M^T \,, \quad \quad M=C\tau +D \,,
        \end{align}
        i.e. it transforms as a tensor under a change of frame.

        \item When solving for the topological string amplitudes explicitly on a given Calabi-Yau threefold, we require a holomorphic propagator built out of special geometry data which satisfies \eqref{eq:holPropTransf} under symplectic transformations. Such a propagator is given by \cite[equation (6.18)]{Bershadsky:1993cx}, see also the discussion in Section 2.1.3. of \cite{Gu:2023mgf}.
    \end{enumerate}
\end{remark}

\begin{remark} \label{rem:FgOfCovariantDelta}
    By Lemma \ref{lemma:formOfZf}, the functions $F_g$ introduced in Corollary \ref{corollary:bcPg} are polynomials in the covariant propagator, given by
    \begin{align}
        F_g(X,\bX) = \masterPg(\covariantDelta - \holomorphicDelta;X) \,.
    \end{align}
    We have suppressed the dependence of $F_g(X,\bX)$ on the holomorphic data in our notation. This omission will be justified in Remark \ref{rem:consequencesOfmasterTrans}\ref{rem:Fwelldefined}.
\end{remark}

\begin{definition} \label{def:twoFrames}
    Let $\cF=(\cF_g)_{g\in \IN_0}$ be a family of holomorphic data relative to the open, simply connected set $V \subset \IC^{n+1}$. Consider a symplectic matrix $\Gamma= \begin{pmatrix} A & B \\ C& D \end{pmatrix} \in \Sp(2n+2,\IZ)$ such that with $M = C\tau + D$, $\det M \neq 0$ on $V$ and $\XG: V \rightarrow \XG(V)$ is a biholomorphism. Fix a branch of $\log \det M$ on $V$. Relative to the family $\cF$ and $\Gamma$, we define a family of holomorphic data $\cFG=(\cFG_g)_{g \in \IN_0}$ relative to $\XG(V)$ via
    \begin{enumerate}[label=(\roman*), ref=(\roman*)]
       
        \item \label{def:FzeroG}$\cFG_0 \circ \XG = \cF_0 + \frac{1}{2}\left(\XG \cdot (\PG \circ \XG) - X \cdot P\right)$,\footnote{This implies $\partial \cFG_0 \circ \XG = \PG\circ \XG = A P + BX$, which determines $\cFG_0$ up to an additive constant. If $\cF_0$ is homogeneous of degree 2, i.e. $\cF_0 = \frac{1}{2} X \cdot P$, the definition reduces to $\cFG_0 \circ \XG = \frac{1}{2}\, \XG \cdot (\PG \circ \XG)$, and $\cFG_0$ is homogeneous of degree 2.}
        
        \item \label{def:FoneG}$\cFG_1 \circ \XG = \cF_1 - \frac{1}{2} \log \det M$,
        
        \item \label{def:FgG}$\cFG_g \circ \XG = \masterPg(-H;\cdot)$ for $g\ge 2$, with $H = M^{-1}C$ \,.
    \end{enumerate}

    For this data, we furthermore define
    \begin{align} \label{eq:defZgamma}
                \cZ_{\Gamma}[\cZ^\cF] \circ \XG =(\det M)^{-\frac{1}{2}}\,\e^{\frac{1}{g_s^2}\cFG_0 \circ \XG}\,\llangle\, \cZ^\cF\, \rrangle_{S=-H}\,.
    \end{align}
\end{definition}

\medskip

\begin{remark} \label{rem:enforcingWFPdontPanic}
    By Definition \ref{def:twoFrames} and Lemma \ref{lemma:formOfZf}, the relation
    \begin{align} \label{eq:waveFunctionByConstruction}
        \cZ_\Gamma [ \cZ^{\cF} ] = \cZ^{\cFG}
    \end{align}
    holds by construction: we have defined the holomorphic limit in the frame $\Gamma$ such that it is the wave function transform of $\cZ^{\cF}$.\footnote{When the dust settles, the holomorphic limits we consider will be seen to be exactly the conventional ones, see Remark \ref{rem:conventionalStory}.} The following theorem lifts this relation from the partition functions to the generating functions $\Phif$ of their derivatives. This is the form of the wave function transformation that we will need to conclude that the polynomials $\masterPg$ do not depend on which element of the holomorphic family $(\cFG)_\Gamma$ we take as a starting point, see Remark \ref{rem:consequencesOfmasterTrans}\ref{rem:Fwelldefined}, and to study the instanton operator in Section~\ref{sec:intertwining}.
\end{remark}

\begin{theorem} \label{theorem:WaveFunctionTransformation}
    Let the holomorphic families $(\cF_g)_{g \in \IN_0}$, $(\cFG_g)_{g \in \IN_0}$, as well as the symplectic matrix ${\Gamma \in \Sp(2n+2,\IZ)}$ and the open connected set $V \subset \IC^{n+1}$ be as in Definition \ref{def:twoFrames}. Let $M = C \tau +D$ and $H= M^{-1}C$. Then, for $X \in V$ and $\eta \in \IC^{n+1}$,
    \begin{align}
        \left(\e^{\cO_S}\big|_{S= -H} \,\Phi^{\cF}\right)(\eta) = \left(\det M\right)^{\frac{1}{2}} \Phi^{\cFG}(M\eta,\XG) \,,
    \end{align}
    as an identity in $\cO(V)[\eta][[g_s]]$, where on the right $M$ and $\XG$ are evaluated at $X$. In particular, by evaluating both sides at $\eta = 0$, we reproduce \eqref{eq:waveFunctionByConstruction},
    \begin{align}
        \cZ_{\Gamma}[\cZ^\cF]=\cZ^{\cFG} \,.
    \end{align}
\end{theorem}

\begin{proof}
    Set $\ZholdataFHOne(\eta,X) = \left(\e^{\cO_S}\big|_{S= -H} \,\Phi^{\cF}\right)(\eta)$, and $\Psi(\eta,X)=\left(\det M\right)^{\frac{1}{2}} \Phi^{\cFG}(M\eta,\XG(X))$. By our choice of $V$, both lie in $\cO(V)[\eta][[g_s]]$. We will show that they are both solutions to the same differential equation 
    \begin{align} \label{eq:commonDE}
        \partialEtaI Y = g_s \left(\partial_I -\frac{1}{2}C_{IJK}H^{JK}+ \frac{1}{2}C_{IJK} \eta^J \eta^K-C_{IJK}\eta^J H^{KL} \partialEtaL \right)Y \,,\quad Y \in \cO(V)[\eta][[g_s]] \,,
    \end{align}
    and satisfy the same boundary conditions. To show that $\ZholdataFHOne(\eta,X)$ satisfies this differential equation, note that by the chain rule,
    \begin{align}
        \partial_I \ZholdataFHOne(\eta,X) = \left(\partial_I + (H C_I H)^{LM}\partialS{LM} \right) \ZholdataFOne(\eta,X,S)\big|_{S=-H} = (\nabla_I \ZholdataFOne)\big|_{S=-H}\,,
    \end{align}
    where $\ZholdataFOne$ is \eqref{eq:defZFOne} with the $X$ and $S$ dependence indicated for clarity. We have used
    \begin{align}
        \partial_I H = - H C_I H \,.
    \end{align}
    By Theorem \ref{theorem:structureEquation}, the claim follows.

    Now, setting $\eta^\Gamma = M \eta$ and defining $\Phi^\Gamma(\eta,X^\Gamma):=\Phi^{\cFG}(M\eta,X^\Gamma)$, equation \eqref{eq:delEtaViaDel} in the frame $\Gamma$ yields
    \begin{align}
        \partial_{\eta^\Gamma} \PhiG = g_s \left( \partial^\Gamma + \frac{1}{2}C^\Gamma(\cdot,\eta^\Gamma,\eta^\Gamma) \right)\PhiG\,.
    \end{align}
    Hence,
    \begin{align} \label{eq:divPsi}
        \partialEtaI \Psi(\eta,X)=(\det M)^{\frac{1}{2}} \left( M^T \partial_{\eta^\Gamma} \PhiG \right) = g_s (\det M)^{\frac{1}{2}}\left( (M^T \partial^\Gamma \PhiG)_I + \frac{1}{2}C^\Gamma(M e^I,M\eta,M\eta) \PhiG\right)\,.
    \end{align}
    By Lemma \ref{lemma:someSGids}\ref{lem:fourthSGid}, the second term is $\frac{g_s}{2}C_{IJK} \eta^J \eta^K \Psi$. For the first, consider
    \begin{align}
        \partial_I \Psi = \frac{1}{2} \partial_I \left( \log \det M \right) \Psi + (\det M)^{\frac{1}{2}} \left[ \left(\partial_I M \eta\right)\cdot \partial_{\eta^\Gamma} \PhiG + (M^T \partial^{\Gamma} \PhiG)_I\right] \,.
    \end{align}
    By Lemma \ref{lemma:someSGids}\ref{lem:fifthSGid}, the first term is $\frac{1}{2}C_{IJK}H^{JK}\Psi$. With $\partial_I M = C C_I = MH C_I $,
    \begin{align}
        (\det M)^{\frac{1}{2}}  \left(\partial_I M \eta\right)\cdot \partial_{\eta^\Gamma} \PhiG &= (H C_I \eta) \cdot (\det M)^{\frac{1}{2}} M^T \partial_{\eta^\Gamma}\PhiG \\
        &= (H C_I \eta) \cdot \partial_\eta \Psi = C_{IJK} \eta^J H^{KM} \partial_{\eta^M}\Psi \,.
    \end{align}
    Therefore, the first term on the right-hand side of \eqref{eq:divPsi} simplifies to
    \begin{align}
        (\det M)^{\frac{1}{2}} ( M^T \partial^{\Gamma} \PhiG)_I = \left( \partial_I - \frac{1}{2}C_{IJK}H^{JK} - C_{IJK} \eta^J H^{KM} \partial_{\eta^M} \right) \Psi \,,
    \end{align}
    demonstrating that $\Psi$ also satisfies the differential equation \eqref{eq:commonDE}.

    Evaluated at $\eta =0$, $\ZholdataFHOne(\eta,X)$ becomes
    \begin{align} \label{eq:ZFHzeroX}
        \ZholdataFHOne(0,X) = \ZholdataFOne \big|_{S=-H} = \exp\left( \cF_1 + \sum_{g \ge 2} g_s^{2g-2} P_g^{\cF}(-H;X) \right)
    \end{align}
    by Lemma \ref{lemma:formOfZf}. On the other hand, by the definition \eqref{eq:defPhif} of $\Phif$, $\Phif(0,X) = \ZfOne(X)$, hence
    \begin{align} \label{eq:PSIzeroX}
        \Psi(0,X) = (\det M)^{\frac{1}{2}} \cZ^{\cF^{\Gamma}}_{g \ge 1} \circ \XG \,.
    \end{align}
    By Definition \ref{def:twoFrames}, \eqref{eq:ZFHzeroX} and \eqref{eq:PSIzeroX} coincide.

    To see that by the above, $\ZholdataFHOne = \Psi$, set $Y=\ZholdataFHOne - \Psi = \sum_{d \ge 0} g_s^d Y_d$ with $Y_d \in \cO(V)[\eta]$. Then $Y$ satisfies \eqref{eq:commonDE} and $Y\big|_{\eta = 0} = 0$. The operator in brackets in \eqref{eq:commonDE} maps $\cO(V)[\eta]$ to itself, so that $\partial_\eta Y_0 =0$ and $\partial_{\eta^I} Y_d$ is determined by $Y_{d-1}$ for $d \ge 1$. Hence, $Y_0$ is independent of $\eta$ and vanishes by the boundary condition, and inductively, $Y_d =0$ for all $d$. 
\end{proof}

\begin{theorem} \label{theorem:structureTheoremFg}
    Let the holomorphic families $(\cF_g)$, $(\cFG_g)$, the symplectic matrix $\Gamma \in \Sp(2n+2,\IZ)$, and the open connected set $V \subset \IC^{n+1}$ be as in Definition \ref{def:twoFrames}. Let $M = C \tau +D$ and $H= M^{-1}C$. Then, for $X \in V$, $\eta \in \IC^{n+1}$ and every complex symmetric matrix $S$,
    \begin{align} \label{eq:waveFunctionGeneralS}
        \left(\e^{\cO_S}\Phi^{\cF}\right)(\eta,X) = \left(\det M\right)^{\frac{1}{2}} \left(\e^{\cO_{S'}}\Phi^{\cFG}\right)(M\eta,\XG)\big|_{S'=S^{\Gamma}} \,,\quad S^{\Gamma} = M(S+H)M^T \,,
    \end{align}
    as an identity in $\cO(V)[\eta][[g_s]]$, where on the right $M$, $H$ and $\XG$ are evaluated at $X$.
\end{theorem}

\begin{proof}
    By Theorem \ref{theorem:WaveFunctionTransformation},
    \begin{align} \label{eq:specializedVersion}
        \left(\e^{\cO_{-H}} \Phif \right)(\eta,X) = (\det M)^{\frac{1}{2}} \Phi^{\cFG}(M\eta,\XG) \,,
    \end{align}
    where we have set $\e^{\cO_{-H}} = \e^{\cO_{S}}\big|_{S=-H}$. The operator $\cO_S$ is linear in $S$, hence $\cO_{S+H} + \cO_{-H} = \cO_{S}$. Furthermore, both $\cO_{S+H}$ and $\cO_{-H}$ have coefficients independent of $\eta$, hence commute. Finally, acting on admissible insertions, order by order in $g_s$ on a polynomial in $\eta$, both exponential series collapse to finite sums. Hence,
    \begin{align}
        \e^{\cO_S} = \e^{\cO_{S+H}}\e^{\cO_{-H}} \,.
    \end{align}
    Thus, acting on \eqref{eq:specializedVersion} by $\e^{\cO_{S+H}}$,
    \begin{align}
        \e^{\cO_S} \Phi^{\cF}(\eta,X) = (\det M)^{\frac{1}{2}}\e^{\cO_{S+H}}\left[\Phi^{\cFG}(M\eta,\XG)\right]\,,
    \end{align}
    since $\det M$ does not depend on $\eta$.

    Finally, for a function $G$ of a variable we call $\eta^\Gamma$, we have $\partial_\eta G(M\eta) = M^T (\partial_{\eta^\Gamma} G)(M\eta)$, hence
    \begin{align}
        \cO_{S+H}[G(M\eta)] = \frac{1}{2} \left(M(S+H)M^T\right)^{IJ} (\partial_{\eta^\Gamma}\partial_{\eta^\Gamma} G)_{IJ}(M\eta) = (\cO_{S^\Gamma}G)(M\eta) \,. 
    \end{align}
    Applying this to $G = \Phi^{\cFG}(\cdot,\XG)$ yields the theorem.
\end{proof}

\begin{corollary} \label{corollary:PgUnderFrameChange}
    For $g \ge 2$ and $X \in V$, we have the identity
    \begin{align} \label{eq:masterTransformationEquation}
        \masterPg(S;X) = P_g^{\cFG}\left(M(S+H)M^T;\XG(X)\right)
    \end{align}
    of polynomials in $S$.
\end{corollary}
\begin{proof}
    Consider \eqref{eq:waveFunctionGeneralS} at $\eta=0$ and take the logarithm. By Lemma \ref{lemma:formOfZf},
    \begin{align}
        \cF_1 + \sum_{g \ge 2} g_s^{2g-2}\masterPg(S;X) = \frac{1}{2} \log \det M + \cFG_1 \circ \XG + \sum_{g \ge 2} g_s^{2g-2} P_g^{\cF^\Gamma}(S^\Gamma;\XG) \,.
    \end{align}
    Comparing coefficients of $g_s$ yields the claim.
\end{proof}

\begin{remark} \label{rem:consequencesOfmasterTrans}
    \leavevmode
    \begin{enumerate}[label=(\alph*), ref=(\alph*)]
        \item The equation \eqref{eq:masterTransformationEquation} reproduces Definition \ref{def:twoFrames}\ref{def:FoneG} of $\cFG_1$ and, evaluated at ${S=-H}$, Definition \ref{def:twoFrames}\ref{def:FgG} of $\cFG_{g}$ for $g \ge 2$, as $P_g^{\cFG}(0;\cdot) = \cFG_g$.

        \item \label{rem:Fwelldefined} By Lemma \ref{lemma:transformationBarePropagator}, evaluating \eqref{eq:masterTransformationEquation} on $S = \bareDelta$ yields
        \begin{align}
            P_g^{\cFG}(\bareDeltaGamma \circ \XG;\XG) = \masterPg(\bareDelta;X) \,.
        \end{align}
        as an identity of functions of $X$ and $\taubar$, or $X$ and $\bX$. In particular, the functions 
        \begin{align}
            F_g(X,\bX) = \masterPg(\bareDelta;X) \,, \quad g \ge 2 \,,    
        \end{align} 
        are the same whether they are built from the data of the fiducial frame or from the data of the frame $\Gamma$.
    \end{enumerate}
\end{remark}

\begin{corollary} \label{corollary:coeffPtensors}
    Let $g \ge 2$, let $(\holomorphicDeltaG)_\Gamma$ be a family of holomorphic propagators, and define the polynomial $\covariantPg$ in a symmetric matrix $\covS$ via
    \begin{align} \label{eq:covPSh}
        \covariantPg(\covS;X) = \masterPg(\covS - \holomorphicDelta;X) = \sum_k A^{(k)}_{I_1 \ldots I_{2k}}(X)\covS^{I_1 I_2} \cdots \covS^{I_{2k-1} I_{2k}} \,, 
    \end{align}
    with the coefficients $A^{(k)}$ symmetric under $I_{2j-1} \leftrightarrow I_{2j}$ and under permutations of the $k$ pairs $(I_{2j-1},I_{2j})$, and hence determined uniquely. Let $\Gamma \in \Sp(2n+2,\IZ)$ be as in Definition \ref{def:twoFrames}, and repeat the construction \eqref{eq:covPSh} in the frame $\Gamma$, yielding a polynomial $\covariantPgG$ and coefficients $A^{(k),\Gamma}$. Then, as polynomials in~$\covS$,
    \begin{align} \label{eq:PghatFrameChange}
        \covariantPgG \left(M \covS M^T;\XG(X) \right) = \covariantPg(\covS;X) \,,
    \end{align}
    and therefore
    \begin{align} \label{eq:Atensor}
        A^{(k),\Gamma}_{J_1 \ldots J_{2k}}\left(\XG(X)\right) M^{J_1}{}_{I_1} \cdots M^{J_{2k}}{}_{I_{2k}} = A^{(k)}_{I_1 \ldots I_{2k}}(X) \,. 
    \end{align}
\end{corollary}
\begin{proof}
    The identity \eqref{eq:PghatFrameChange} follows from Corollary \ref{corollary:PgUnderFrameChange} at $S= \covS - \holomorphicDelta$, as
    \begin{align}
        \masterPg(\covS - \holomorphicDelta;X) = P_g^{\cFG}\left(M(\covS - \holomorphicDelta + H)M^T;\XG(X)\right) = P_g^{\cFG}\left(M\covS M^T - \holomorphicDeltaG(\XG) ;\XG(X)\right) \,. 
    \end{align}
    Comparing coefficients of $\covS$, which are unique by our symmetrization conventions, yields \eqref{eq:Atensor}.
\end{proof}

\begin{remark} \label{rem:holomorphicAmbiguity}
    Corollary \ref{corollary:coeffPtensors} implies that the coefficients $A^{(k)}$ are rank $2k$ tensors on $V$. In particular $A^{(0)} = f_g = \masterPg(-\holomorphicDelta)$ is a scalar, i.e. symplectically invariant. This is the holomorphic ambiguity at genus $g$.
\end{remark}

\begin{remark} \label{rem:conventionalStory}
    Note that by \eqref{eq:covPSh} and \eqref{eq:PgBoundary},
    \begin{align}
        \covariantPg(\holomorphicDelta;X) = \masterPg(0;X) = \cF_g(X) \,.
    \end{align}
    This encapsulates the statement that the holomorphic limit of the non-holomorphic amplitude $F_g$, a polynomial in the covariant propagator $\covariantDelta = \bareDelta + \holomorphicDelta$, is taken by specializing the covariant propagator to the holomorphic propagator, i.e. by dropping the bare propagator. The holomorphic limit in the frame $\Gamma$ is obtained in the same manner in terms of the propagators of that frame; by Definition \ref{def:propagators}, this corresponds to
    \begin{align}
        \covariantPg(\holomorphicDelta - H;X) = \masterPg(-H;X) = \cFG_g \circ \XG \,,
    \end{align}
    in agreement with Definition \ref{def:twoFrames}.
\end{remark}

\subsection{Descent to the small (complex structure) moduli space} \label{subsection:modular}
All considerations in this section so far have taken place on a patch $V \subset \IC^{n+1}$. The points $X$ and $\XG(X) = C P + D X$ for $\Gamma \neq \id$ are different points on $\IC^{n+1}$, lying in $V$ and $\XG(V)$ respectively. In Subsection \ref{subsection:holomorphicLimit}, we have defined families of functions labelled by $\Gamma \in \Sp(2n+2,\IZ)$ satisfying the constraint of Definition \ref{def:twoFrames}, and worked out how they relate to each other. E.g., for the holomorphic ambiguity $f_g$ introduced in Remark \ref{rem:holomorphicAmbiguity}, we have shown that
\begin{align}
    f^\Gamma_g \circ \XG = f_g \,.
\end{align}
Note that this does not impose a constraint on $f_g$, but on the family $(f^\Gamma_g)_\Gamma$. The interpretation is that over a point of $\cplxM$, different choices of bases of $H_3(Y,\IZ)$ lead to different period vectors of $\Omega$ associated to that point, and each choice comes with its own holomorphic data.

To have the solutions $F_g(X,\bX)$ to the holomorphic anomaly equations in the big moduli space descend to sections of the line bundles $\cL^{2-2g}$ on the complex structure moduli space $\cplxM(Y)$ of the Calabi-Yau threefold~$Y$ requires a different type of statement: the periods $(P,X)$ are naturally functions on the universal cover of $\cplxM$; projected to $\cplxM$, they undergo monodromy implemented by the action of a symplectic matrix $\Gamma \in \Sp(2n+2,\IZ)$. The vector $\XG(X)$ now plays a different role: it consists of the $A$-periods, with regard to the same basis of $H_3(Y,\IZ)$, at a second point of the universal cover lying over the same point of $\cplxM$, and the functions $\cF_g$, $F_g$ of the original frame are evaluated at it. 

The following theorem discusses under what conditions the $F_g(X,\bX)$ descend (the homogeneity statements required to identify the appropriate line bundles are contained in Lemma \ref{lemma:homogeneityFg} and Lemma \ref{lemma:formOfZf}).

\begin{theorem} \label{theorem:modularInvariance}
    Let $U \subset \IC^{n+1}$ be open, $\cF$ a family of holomorphic data on $U$ with $\taubar - \tau$ invertible, and let $\holomorphicDelta$ be a holomorphic propagator on $U$. Let $V \subset U$ be open and $\Gamma \in \Sp(2n+2,\IZ)$, with $\det M \neq 0$ on $V$ and $X^\Gamma: V \rightarrow \XG(V) \subset U$ a biholomorphism. Writing $\phiG$ for $\XG$, assume that on~$V$,
    \begin{enumerate}[label=(H\arabic*), ref=(H\arabic*)]
        \item $\tau \circ \phiG = (A\tau+B)(C\tau +D)^{-1}$ \,,
        \item \label{thm:h2}$\partial_I \left(\cF_1 \circ \phiG\right) = \partial_I \cF_1 - \frac{1}{2}C_{IJK}H^{JK}$\,,
        \item \label{thm:h3} $\holomorphicDelta \circ \phiG = M(\cdot) \left(\holomorphicDelta(\cdot) - H(\cdot) \right)M^T(\cdot)$\,.
    \end{enumerate}
    Let $\cFG$ be the family of holomorphic data in the frame $\Gamma$ associated to the holomorphic family $\cF$, as in Definition \ref{def:twoFrames}, and let $G \ge 2$. Then the following are equivalent:
    \begin{enumerate}[label=(\roman*), ref=(\roman*)]
        \item \label{thm:firstE} $F_g\left(\phiG(X),\overline{\phiG(X)}\right) = F_g(X,\bX)$ for all $X \in V$ and all $g : 2\le g \le G$\,,
        \item \label{thm:secondE}$f_g\left(\phiG(X)\right) = f_g(X)$ for all $X \in V$ and all $g : 2\le g \le G$\,,
        \item \label{thm:thirdE}$\cFG_g = \cF_g$ on $\XG(V)$ for all $g : 2\le g \le G$\,.
    \end{enumerate}
\end{theorem}

\begin{proof}
    Let $\Delta^{h,\Gamma}$ be the element of the family of holomorphic propagators associated to $\holomorphicDelta$ in the frame $\Gamma$. By the hypotheses and Definitions \ref{def:propagators} and \ref{def:twoFrames}, we have on $\phiG(V)$
    \begin{align}
        \tau = \tauG \,, \quad \partial_I \cF_1 = \partial_I \cFG_1 \,, \quad \holomorphicDelta = \Delta^{h,\Gamma} \,.
    \end{align}
    In particular, $\bareDelta = \Delta^{\tau^\Gamma}$ and $C_{IJK} = C^\Gamma_{IJK}$ on $\phiG(V)$.

    For $g \ge 2$, let $\delta_g = \cF_g - \cFG_g$ on $\phiG(V)$, and assume that $\delta_h=0$ for $2 \le h < g$. Then the families $\cF$ and $\cFG$ have the same $C_{IJK}$, the same $\partial_I \cF_1$, and the same holomorphic data for $2 \le h <g$. By Lemma \ref{lemma:formOfZf}\ref{lem:formPg}, 
    \begin{align} \label{eq:defectFrames}
        \masterPg(S;Y) - P^{\cFG}_g(S;Y)= \delta_g(Y) \quad \text{for all} \,\, S \,\, \text{and} \,\, Y \in \phiG(V) \,.
    \end{align}
    Evaluating this equality at $Y = \phiG(X)$ and $S =  \bareDelta(\phiG(X)) = \Delta^{\tau^\Gamma}(\phiG(X))$ yields
    \begin{align}
        F_g \circ \phiG  - P^{\cFG}_g(\Delta^{\tau^\Gamma}\circ \phiG;\XG)= \delta_g \circ \phiG \,,
    \end{align}
    and the second term on the left-hand side equals $F_g$ by Remark \ref{rem:consequencesOfmasterTrans}\ref{rem:Fwelldefined}. Likewise, evaluating \eqref{eq:defectFrames} at $Y = \phiG(X)$ and $S = - \holomorphicDelta(\phiG(X)) = -\Delta^{h,\Gamma}(\phiG(X))$ yields
    \begin{align}
        f_g \circ \phiG - P^{\cFG}_g(-\Delta^{h,\Gamma}\circ \phiG;\XG)= \delta_g \circ \phiG \,, 
    \end{align}
    and the second term on the left-hand side equals $f_g$ by Remark \ref{rem:holomorphicAmbiguity}. We conclude that if $\delta_h = 0$ for $2 \le h <g$, then
    \begin{align} \label{eq:Fgfg}
        F_g \circ \phiG - F_g = \delta_g \circ \phiG =f_g \circ \phiG - f_g \,.
    \end{align}
    We now show that each of \ref{thm:firstE}, \ref{thm:secondE}, \ref{thm:thirdE} implies $\delta_g = 0$ for all $g : 2 \le g \le G$, by induction on $g$. For \ref{thm:thirdE}, this is the assumption. For \ref{thm:firstE} and \ref{thm:secondE}, let $2 \le g \le G$ and assume $\delta_h = 0$ for $2 \le h < g$, a condition which is empty for $g=2$. Then \eqref{eq:Fgfg} holds at genus $g$. Under \ref{thm:firstE}, its left-hand side vanishes, under \ref{thm:secondE}, its right-hand side; in either case, $\delta_g \circ \phiG = 0$ on $V$, hence $\delta_g = 0$ on $\phiG(V)$.

    Conversely, if $\delta_g = 0$ for all $g : 2 \le g \le G$, then \eqref{eq:Fgfg} holds for every such $g$, with vanishing middle term. This yields \ref{thm:firstE} and \ref{thm:secondE}, while \ref{thm:thirdE} is the assumption.
\end{proof}

\begin{remark}
    The identification $\cF_g = \cFG_g$ on $\XG(V)$ states that for a monodromy $\Gamma$, the holomorphic limits to two frames related by $\Gamma$ yield the same functions. By Remark \ref{rem:conventionalStory}, the behavior of $\cF$ under such a monodromy is thus given by
    \begin{align}
        \cF_g \circ \XG = \masterPg(-H;X) \,. 
    \end{align}
    By $H = M^{-1}C$, we see in particular that for $C = 0$, i.e. for monodromy transformations that map $A$-periods to $A$-periods, $\cF_g$ is invariant. 
\end{remark}

\begin{remark}
    Theorem \ref{theorem:modularInvariance} implies that for appropriately transforming $\cF_1$ and holomorphic propagators (hypotheses \ref{thm:h2} and \ref{thm:h3} above), and if the holomorphic ambiguities are chosen as sections of $\cL^{2-2g}$ on $\cplxM$, the coefficients $A^{(k)}_g$ introduced in Corollary \ref{corollary:coeffPtensors} (with the index $g$, $g \ge 2$, introduced to tell different genera apart) are invariant tensors under the monodromy group, i.e. with $\varphi$ the map associated to an element of the monodromy subgroup of $\Sp(2n+2,\IZ)$,
    \begin{align}
        A^{(k)}_{g;J_1 \ldots J_{2k}} (\varphi(X)) \frac{\partial \varphi^{J_1}}{\partial X^{I_1}}\cdots \frac{\partial \varphi^{J_{2k}}}{\partial X^{I_{2k}}} = A^{(k)}_{g;I_1 \ldots I_{2k}} (X) \,.
    \end{align}
    Indeed, by $\cF_h = \cFG_h$ on $\varphi(V)$ for $2 \le h \le g$, the coefficients computed in the frame $\Gamma$ coincide with the $A^{(k)}_g$ as functions, and the claim follows from Corollary \ref{corollary:coeffPtensors}.\footnote{See \cite{Pioline:2025uov} for a recent nice application of the wave function formalism to the modular study of the topological string partition function on torus-fibered Calabi-Yau threefolds.}
\end{remark}

\section{Frame covariance of the instanton operator} \label{sec:intertwining}
The results and numerically stringently tested conjectures of \cite{Gu_2023, Gu:2023mgf} regarding the alien derivative of $\cZ_{\mathrm{top}}$ in the formulation of \cite{Douaud:2026qfo} can be summarized as follows: choose a frame by specifying a symplectic basis of $H_3(Y,\IZ)$ of the Calabi-Yau threefold $Y$ and introducing the corresponding periods $\{P_I, X^I\}$ ($B$- and $A$-periods, respectively). Let $\cZ(X)$ denote the topological string partition function in this frame, where the genus one contribution $\cF_1$ is the holomorphic limit of the amplitude $F_1$ introduced in \eqref{eq:defFwiddle} (this partition function was denoted $\tcZ(X)$ in \cite{Douaud:2026qfo}). The alien derivatives of $\cZ(X)$ vanish except at periods
\begin{align} \label{eq:instantonAction}
    \omega = c^I P_I + d_I X^I \,.
\end{align} 
At a primitive period $\omega$,\footnote{See \cite[section 3.1]{Douaud:2026qfo} for our use of this terminology.} the pointed alien derivative is given, in terms of an integral Stokes constant $\So$, by a differential operator, the {\it instanton operator} $\alienDiffOp_\omega$, acting on $\cZ(X)$:
\begin{align} \label{eq:alienZ}
    \dotDelta_{\omega} \cZ(X) &= \frac{\So}{2\pi \ii} \left( 1 + \twistedD \right) \e^{-\twistedD} \cZ(X) = \So \alienDiffOp_\omega \cZ(X) \,,
\end{align}
where 
\begin{align} \label{eq:twistedAndAlienDiff}
    \twistedD = g_s c^I \partial_I + \frac{1}{g_s} d_I X^I \,, \quad \quad \alienDiffOp_{\omega} = \frac{1}{2\pi \ii} (1 + \twistedD) \e^{-\twistedD} \,,
\end{align}
such that
\begin{align} \label{eq:eDoFactored}
    \e^{-\twistedD} = \e^{\frac{1}{2}c \cdot d}\e^{-\frac{1}{g_s}d \cdot X} \e^{-g_s c \cdot\partial} 
\end{align}
by the Baker-Campbell-Hausdorff relation $\e^X \e^Y = \e^{X+Y+\frac{1}{2}[X,Y]}$ for $[X,Y]$ central. 

Central to the formalism is that the instanton operator reduces to a multiplication operator if the period $\omega$ is a linear combination of only the $A$-periods $X^I$, such that $c^I = 0$ in \eqref{eq:twistedAndAlienDiff}. This is the drastic simplification of the transseries in a frame adapted to the singularity $\omega$ which we referred to in the introduction as point \ref{intro:boundaryCondition}. This behavior was in fact imposed as a boundary condition in \cite{Gu_2023, Gu:2023mgf} to obtain the general result as a solution to the holomorphic anomaly equations.

In Definition \ref{def:twoFrames}, we introduced an operator $\cZ_{\Gamma}$ which maps the topological string partition function from one holomorphic frame to another. In this section, we will show that this operator extended to act on transseries satisfies
\begin{align} \label{eq:covarianceForIntro}
    \cZ_{\Gamma}\!\left[\alienDiffOp_{\omega}\cZ^{\cF}\right] = \alienDiffOp^{\Gamma}_\omega \cZ_{\Gamma}[\cZ^{\cF}]\,.
\end{align}
This is Corollary \ref{corollary:covarianceAlienDiffOp} to Theorem \ref{theorem:covarianceBeforeSpecialization}, which in the spirit of the previous section, explores the covariance before specializing the matrix $S$. The relation \eqref{eq:covarianceForIntro} is the observation of \cite{Marino:2024yme, Marino:2024tbx} generalized to compact Calabi-Yau threefolds and relating arbitrary frames. In the language of formal Gaussian integrals \cite[section 3.2]{Marino:2024tbx}, this is the familiar property of the Fourier transform (the kernel relating the two frames being, up to Gaussian factors, the exponential of a term bilinear in the $A$-periods of the two frames): multiplication by the integration variable under the integral can be traded for differentiation with respect to the dual variable outside the integral. The equality \eqref{eq:covarianceForIntro} becomes load-bearing once we establish in the following section that the pointed alien derivative $\dotDelta_\omega$, acting on the class of resurgent functions which we will introduce, commutes with the operator $\cZ_\Gamma$: assuming that $\cZ_{\mathrm{top}}$ belongs to this class, the two statements together imply that \eqref{eq:alienZ} holds in every frame once it holds in one. This in particular amounts to a derivation of the general form \eqref{eq:twistedAndAlienDiff} of $\alienDiffOp_\omega$ from the conjectured form as a multiplication operator in a distinguished frame.

\bigskip

We will need a generalization of Definition \ref{def:holomorphicData} to move beyond the perturbative context.

\begin{definition} \label{def:generalInsertions}
    Let $\cF_0, \omega \in \cO(V)$, and let $k(g_s \eta,X)$ be as in \eqref{eq:defIntKer}. Let $\cW \in \e^{\frac{1}{g_s^2}\cF_0 }\e^{-\frac{\omega}{g_s}} \cO(V)((g_s))$. We define the insertion $I[\cW]$ associated to $\cW$ as
    \begin{align}
        I[\cW](\eta) = \e^{-\frac{1}{g_s^2}k(g_s \eta,X)} \cW(X+ g_s\eta) \,,
    \end{align}
    and the double $S$-bracket of $\cW$ via
    \begin{align}
        \llangle \, \cW \, \rrangle_S = \langle \, I[\cW] \, \rangle_S \,.
    \end{align}
    The right-hand side is defined by noting that, by
    \begin{align}
        \cF_0(X+g_s\eta) - k(g_s\eta,X) = \cO(g_s^3) \,, \quad \omega(X+g_s\eta) = \omega(X) + g_s\, \mu \cdot \eta + \cO(g_s^2) \,, \quad \mu = \partial \omega \,,
    \end{align}
    $I[\cW]$ is of the form $\e^{-\frac{\omega(X)}{g_s}} \e^{-\mu \cdot \eta}\, G$ with $G$ an admissible insertion, hence a weakly admissible insertion up to the $\eta$-independent factor $\e^{-\frac{\omega(X)}{g_s}}$, which we pull out of the $S$-bracket by convention.
\end{definition}

\begin{remark} \label{rem:newSbracketandcW}
    \leavevmode
    \begin{enumerate}[label=(\alph*), ref=(\alph*)]
        \item For $\cF$ a holomorphic family and $\cW = \cZ^{\cF}$, the definition of the double $S$-bracket $\llangle \, \cW \, \rrangle_S$ here coincides with \eqref{eq:defDoubleS}.
        \item \label{rem:DandCW} Let $\cW = \e^{\frac{1}{g_s^2}\cF_0}w$ with $w \in \cO(V)((g_s))$, and let $\omega = c \cdot P + d \cdot X$. Then 
        \begin{align}
            \twistedD \cW = \e^{\frac{1}{g_s^2}\cF_0}(g_s c \cdot \partial + \frac{\omega}{g_s})w \,.
        \end{align}
        Hence, $p(\twistedD)\cW \in \e^{\frac{1}{g_s^2}\cF_0}\cO(V)((g_s))$ for every polynomial $p$, and the $S$-bracket can be applied to the insertion associated to it.
    \end{enumerate}
\end{remark}

\begin{definition} \label{def:ZgammaNonP}
    Let $\Gamma \in \Sp(2n+2,\IZ)$, $M= C\tau +D$, and let $\cF_0$ and $\cFG_0$ be as in Definition \ref{def:twoFrames}, $\cW$ as in Definition \ref{def:generalInsertions}. We define
    \begin{align} \label{eq:defZgammaNonp}
                \cZ_{\Gamma}[\cW] \circ \XG = (\det M)^{-\frac{1}{2}}\,\e^{\frac{1}{g_s^2}\cFG_0 \circ \XG}\,\llangle \, \cW \, \rrangle_{S=-H} \,.
    \end{align}
\end{definition}

\begin{remark}
    For $\cW = \cZ^{\cF}$, Definition \ref{def:ZgammaNonP} reproduces \eqref{eq:defZgamma}.
\end{remark}

It will be convenient for the following to introduce the $\Gamma$-image $(\cG, \dG)$ of the coefficients $(c,d)$, with $\Gamma = \genSymp \in \mathrm{Sp}(2n+2,\IZ)$ via
\begin{align} \label{eq:cGdG}
    \begin{pmatrix} \cG & \dG  \end{pmatrix} = \begin{pmatrix} c & d \end{pmatrix} \Omega^{-1}\Gamma^T \Omega = \begin{pmatrix}c D^T - dC^T & \,\,-cB^T + dA^T \end{pmatrix}\,,
\end{align}
such that $(c\,d) \cdot \begin{pmatrix} P \\ X \end{pmatrix} = (\cG\,\dG) \cdot \begin{pmatrix} \PG\circ \XG \\ \XG \end{pmatrix}$. We let the operators $\twistedD^\Gamma$, $\alienDiffOp_\omega^\Gamma$ denote the operators \eqref{eq:twistedAndAlienDiff} in the $\Gamma$-frame, i.e. with  $(c,d) \mapsto (\cG, \dG)$, $(P,X) \mapsto (\PG,\XG)$. We regard $c$, $d$, and likewise $c^\Gamma$, $d^\Gamma$, as row or column vectors as required by the context, and do not write the transpose. For instance, $c^\Gamma=cD^T-dC^T$ as row vectors is the same as $c^\Gamma=Dc-Cd$ as column vectors.

\begin{lemma} \label{lemma:someDiffId}
    Let $\cF_0 \in \cO(V)$, $\cW \in \e^{\frac{1}{g_s^2}\cF_0}\cO(V)((g_s))$, $\omega = c\cdot \partial \cF_0 + d \cdot X$, and $\mu = \partial\omega$.
    \begin{enumerate}[label=(\alph*), ref=(\alph*)]
        \item \label{lem:eDonW} $I\left[\e^{-\twistedD} \cW\right](\eta)= \e^{-\frac{\omega}{g_s}} \e^{\frac{1}{2}c \cdot \mu} \e^{-\mu \cdot \eta} I[\cW](\eta-c)$ \,.
    
        \item \label{lem:DoutOfI}$I[\twistedD \cW] = \twistedDeta I[\cW]$, with $\twistedDeta = c \cdot \partial_\eta + \mu \cdot \eta+ \frac{\omega}{g_s}$.

        \item \label{lem:DoutOfS}For every admissible insertion $G$, $\e^{\cO_S} \twistedDeta G = \twistedDetaS \e^{\cO_S}G$, with $\twistedDetaS = (c + S \mu) \cdot \partial_\eta + \eta \cdot \mu + \frac{\omega}{g_s}$.

        \item \label{lem:DforSmh} For $S=-H$ and every function $G$ of $\eta^\Gamma \in \IC^{n+1}$, $\twistedDetamH \left[G(M\eta)\right]= (\twistedDeta^{\Gamma}G)(M\eta)$, where $\twistedDeta^{\Gamma} = \cG \cdot \partial_{\eta^\Gamma} + \mu^\Gamma \cdot \eta^\Gamma+ \frac{\omega}{g_s}$ is the operator of \ref{lem:DoutOfI} in the frame $\Gamma$, with $\mu^\Gamma = \tauG \cG+\dG$.
    \end{enumerate}
\end{lemma}
\begin{proof}
    \leavevmode
    \begin{enumerate}[label=(\alph*), ref=(\alph*)]
        \item By definition,
        \begin{align} \label{eq:writingOutLHS}
            I\left[\e^{-\twistedD} \cW \right] = \e^{-\frac{1}{g_s^2}\intker(g_s\eta,X)} \left(\e^{-\twistedD} \cW\right)(X+g_s \eta)  \,,
        \end{align}
        with $\intker$ given in \eqref{eq:defIntKer}. We have
        \begin{align}
            \left(\e^{-\twistedD} \cW\right)(X+g_s \eta) = \e^{\frac{1}{2}c \cdot d}\e^{-\frac{1}{g_s} d \cdot (X + g_s \eta)} \cW(X+g_s \eta - g_s c)\,.
        \end{align}
        Next, note that 
        \begin{align}
            \intker(g_s \eta,X) = \intker(g_s(\eta-c),X) + g_s \,c \cdot \partial \mfrf_0(X) + g_s^2 \left( c \tau \eta - \frac{1}{2} c \tau c \right)\,.
        \end{align}
        Hence,
        \begin{align}
            I\left[\e^{-\twistedD} \cW \right] &= \e^{\frac{1}{2}c \cdot d}\e^{-\frac{1}{g_s} d \cdot X -d \cdot \eta} \e^{-\frac{1}{g_s} c \cdot \partial \cF_0 - c \tau \eta + \frac{1}{2}c \tau c}\e^{-\frac{1}{g_s^2}\intker(g_s(\eta-c),X)}\cW(X + g_s (\eta-c) ) \nonumber\\
            &= \e^{-\frac{\omega}{g_s}}\e^{\frac{1}{2}c \cdot \mu}\e^{- \mu \cdot \eta} I[\cW](\eta-c)\,,
        \end{align}
        as we wished to show.
    
        \item We have
        \begin{align} \label{eq:DWshifted}
            (\twistedD \cW)(X+g_s \eta) = (c \cdot \partial_\eta + \frac{1}{g_s} d \cdot X + d \cdot \eta)\cW(X+g_s \eta) \,.
        \end{align}
        By
        \begin{align}
            \partial_\eta \intker(g_s \eta, X) = g_s \partial \cF_0+ g_s^2 \tau \eta \,,
        \end{align}
        pushing the exponential in $\intker$ through the differential operator on the right-hand side of \eqref{eq:DWshifted} yields
        \begin{align}
            e^{-\frac{1}{g_s^2} \intker(g_s \eta,X)}(c \cdot \partial_\eta + \frac{1}{g_s} d \cdot X + d \cdot \eta) &= \left(c \cdot \partial_\eta + \frac{1}{g_s} (c\cdot \partial \cF_0+d \cdot X) + (c\tau+d) \cdot \eta\right)e^{-\frac{1}{g_s^2} \intker(g_s \eta,X)} \nonumber\\
            &= \twistedDeta \,e^{-\frac{1}{g_s^2} \intker(g_s \eta,X)} \,,
        \end{align}
        whence the claim.

        \item When acting on polynomials in $\eta$, we have by \eqref{eq:etaToDiv}
        \begin{align}
            \e^{\cO_S} \eta^I = \left( \eta^I + S^{IJ} \partialEtaJ \right) \e^{\cO_S} \,.
        \end{align}
        As $\e^{\cO_S}$ commutes with  $\partial_\eta$ and $\frac{\omega}{g_s}$, the claim follows.

        \item We have $\partial_\eta \left[ G(M\eta) \right] = M^T (\partial G)(M\eta)$. Hence, by 
        \begin{align} \label{eq:idMCG}
            M(c-H\mu) = (C\tau +D)c - C (\tau c + d)=Dc - Cd  = c^\Gamma\,,
        \end{align}
        we obtain
        \begin{align}
            (c - H \mu) \cdot \partial_\eta \left[G(M\eta)\right] = (\cG \cdot \partial G)(M \eta)\,. 
        \end{align}
        The claim follows by noting that $\mu \cdot \eta = (\mu^\Gamma \circ \XG) \cdot M \eta$, as by $\tau^\Gamma \circ \XG = (A \tau +B)(C\tau +D)^{-1}$ and the relation \eqref{eq:idMCG},
        \begin{align} \label{eq:muGamma}
          (\tau^\Gamma \circ \XG) \cG+\dG &= (A \tau + B)(c-H \mu)-Bc + Ad = A(\tau c+d) -(A \tau +B)(C\tau+D)^{-1}C\mu \\
            &= (A - (\tau^\Gamma \circ \XG)C) \mu = (C\tau +D)^{-T} \mu\,, \nonumber
    \end{align}
    where in the last step, we have invoked Lemma~\ref{lemma:someSGids}\ref{lem:thirdSGid}.
    \end{enumerate}
\end{proof}

\begin{definition} \label{def:translations}
    For $G$ an admissible or weakly admissible insertion and $a \in \cA[[g_s]]^{n+1}$, define
    \begin{align}
        \cT_a \langle G \rangle_S = \e^{\frac{1}{2}S^{IJ} \partialEtaI \partialEtaJ}  G \big|_{\eta =a} \,,
    \end{align}
    and for $\cW$ as in Definition \ref{def:generalInsertions},
    \begin{align}
        \cT_a \llangle \, \cW \, \rrangle_S = \cT_a \langle \, I[\cW] \, \rangle_S \,.
    \end{align}
\end{definition}

\begin{remark} \label{rem:shiftingArgument}
    Note that $\cT_a\langle \,\cdot\, \rangle_S$ is a functional acting on insertions; $\cT_a$ is not an operator which acts on $\langle \,G\, \rangle_S$. As $\cO_S$ has coefficients independent of $\eta$, it commutes with translations in $\eta$ by any $a$ independent of $\eta$,
    \begin{align}
        \e^{\cO_S}\left(G(\cdot - a) \right) =     \left(\e^{\cO_S}G\right)(\cdot - a) \,. 
    \end{align}
    For translations which preserve (weak) admissibility of the insertion, e.g. by a constant $c \in\IC^{n+1}$, this yields, upon evaluation at $\eta=0$,
    \begin{align}
        \langle \,G(\cdot - c) \,\rangle_S = \cT_{-c} \langle \,G \,\rangle_S \,.
    \end{align}
\end{remark}

\begin{theorem} \label{theorem:covarianceBeforeSpecialization}
    Let $\cF_0 \in \cO(V)$, $\cW \in \e^{\frac{1}{g_s^2}\cF_0}\cO(V)((g_s))$, $\omega(X) = c\cdot\partial \cF_0 + d \cdot X$, and $\mu = \partial \omega$. Then
    \begin{align} \label{eq:intertwiningRaw}
        \llangle \,\e^{-\twistedD} \cW \,\rrangle_S = \e^{-\frac{\omega(X)}{g_s}} \e^{\frac{1}{2} c \cdot \mu + \frac{1}{2} \mu S\mu} \,\cT_{- (S\mu+c)} \llangle \,\cW \,\rrangle_S \,.
    \end{align}
    In particular, for a family of holomorphic data $\cF = (\cF_g)_{g\in \IN_0}$ and any polynomial $p$,
    \begin{align} \label{eq:intertwiningRawF}
         \llangle \,p(\twistedD)e^{-\twistedD} \cZ^{\cF} \,\rrangle_S = \e^{-\frac{\omega(X)}{g_s}} \e^{\frac{1}{2} c \cdot \mu + \frac{1}{2} \mu S\mu} \,\cT_{- (S\mu+c)} \llangle \,p(\twistedD) \cZ^{\cF} \,\rrangle_S \,.
    \end{align}
\end{theorem}
\begin{proof}
    By definition,
    \begin{align} \label{eq:writingOuteDzf}
        \llangle \,\e^{-\twistedD} \cW \,\rrangle_S = \left\langle \,I[\e^{-\twistedD}\cW]\,\right\rangle_S \,.
    \end{align}
    Lemma \ref{lemma:someDiffId}\ref{lem:eDonW} then yields
    \begin{align}  \label{eq:insertionShifted}
        \llangle \,\e^{-\twistedD} \cW \,\rrangle_S = \e^{-\frac{\omega}{g_s}} \e^{\frac{1}{2}c \cdot \mu} \cT_{-c}\left\langle \,\e^{-\mu \cdot \eta} I[\cW](\eta) \,\right\rangle_S \,.
    \end{align}
    
    To evaluate the $S$-bracket on the right-hand side of \eqref{eq:insertionShifted}, we can invoke Lemma \ref{lemma:SbracketAnalytic} by Remark~\ref{rem:newSbracketandcW}\ref{rem:DandCW}
    to obtain
    \begin{align}
        \cT_{-c} \left\langle \e^{- \mu \cdot \eta} \e^{-\frac{1}{g_s^2}\intker(g_s\eta,X)}  \cW(X+g_s \eta) \right\rangle_S &= \e^{-\mu \cdot \eta} \e^{\frac{1}{2}\mu S\mu}\big|_{\eta = -c} \cT_{-(S\mu+c)} \left\langle \e^{-\frac{1}{g_s^2}\intker(g_s\eta,X)}  \cW(X+g_s \eta) \right\rangle_S  \nonumber\\
        &= \e^{\mu \cdot c} \e^{\frac{1}{2}\mu S\mu} \cT_{-(S\mu+c)} \llangle \,\cW \, \rrangle_S \,.
    \end{align}
\end{proof}

\begin{corollary} \label{corollary:covarianceAlienDiffOp}
    Let $\cF$ be a family of holomorphic data, let $\Gamma \in \Sp(2n+2,\IZ)$, and let $M=C\tau +D$, $H=M^{-1}C$. With the notation introduced in \eqref{eq:cGdG}, for any polynomial $p$,
    \begin{align} \label{eq:intertwining}
        \llangle\, p(\twistedD) \e^{-\twistedD} \ZfZero\, \rrangle_{S=-H} = (\det M)^{\frac{1}{2}} \left(\e^{-\frac{1}{g_s^2}\cFG_0 }p(D^\Gamma_\omega)\e^{-{D^\Gamma_\omega}} \cZ^{\cFG} \right)\circ \XG\,.
    \end{align}
    In particular, for $p(D) = \frac{1}{2\pi \ii}(1+D)$,
    \begin{align}
        \cZ_{\Gamma}\!\left[\alienDiffOp_{\omega}\cZ^{\cF}\right] = \alienDiffOp^{\Gamma}_\omega \cZ_{\Gamma}[\cZ^{\cF}]\,.
    \end{align}
\end{corollary}
\begin{proof}
    We first evaluate \eqref{eq:intertwiningRaw} at $S= -H$. We can simplify the evaluation point and the exponent by noting as above in \eqref{eq:idMCG} and \eqref{eq:muGamma} that
    \begin{align} 
        M(c-H\mu) =  c^\Gamma \,,\quad \mu^\Gamma \circ \XG = M^{-T}\mu \,,
    \end{align}
    such that
    \begin{align}
        \cG \cdot (\mu^\Gamma \circ \XG) = (c - H\mu)^T \mu = c \cdot \mu - \mu H \mu \,.
    \end{align}
    Substituting these relations into \eqref{eq:intertwiningRawF} yields
    \begin{align} \label{eq:intertwiningRawSpecialized}
        \llangle \,p(\twistedD)\e^{-\twistedD} \ZfZero \,\rrangle_{S=-H} = \e^{-\frac{\omega(X)}{g_s}} \e^{\frac{1}{2} \cG \cdot (\mu^{\Gamma}\circ \XG) } \,\cT_{- M^{-1}\cG} \llangle \,p(\twistedD)\ZfZero \,\rrangle_{S=-H} \,.
    \end{align}
    As a function of $\eta$, by Lemma \ref{lemma:someDiffId}\ref{lem:DoutOfI} and \ref{lemma:someDiffId}\ref{lem:DoutOfS},
    \begin{align}
        \e^{\cO_S}I\left[p(\twistedD)\ZfZero\right] 
        = \e^{\cO_S} p(\twistedDeta) I\left[ \ZfZero \right]  
        = p(\twistedDetaS) \e^{\cO_S} \Phif
    \end{align}

    By Theorem \ref{theorem:WaveFunctionTransformation}, evaluating at $S = -H$ yields
    \begin{align} \label{eq:shiftedZf}
         \e^{\cO_S}I\left[p(\twistedD)\ZfZero\right] &=\left(\det M\right)^{\frac{1}{2}} p(\twistedDetamH)  \Phi^{\cFG}(M \cdot,\XG) \\
        &= \left(\det M\right)^{\frac{1}{2}}\left(p(\twistedDeta^\Gamma)\Phi^{\cFG}\right)(M \cdot, \XG)  \nonumber \\
        &= \left(\det M\right)^{\frac{1}{2}} I^\Gamma\!\left[p(\twistedD^\Gamma) \cZ^{\cFG} \right](M\cdot) \,, \nonumber
    \end{align}
    where we have used Lemma \ref{lemma:someDiffId}\ref{lem:DforSmh} in the penultimate step. In the last line, 
    \begin{align}
        I^\Gamma[\cW](\eta^\Gamma)=\e^{-\frac{1}{g_s^2}\intker^\Gamma(g_s\eta^\Gamma, \XG)}\cW(\XG+ g_s \eta^\Gamma)
    \end{align}
    is the insertion map of the frame $\Gamma$, with $k^\Gamma$ built from $\cF^\Gamma_0$, so that $I^\Gamma[\cZ^{\cF^\Gamma}]= \Phi^{\cFG}$, and we have applied Lemma \ref{lemma:someDiffId}\ref{lem:DoutOfI} in the frame $\Gamma$.

    Evaluating now at $\eta = -M^{-1}\cG$ and substituting into equation \eqref{eq:intertwiningRawSpecialized}, we obtain
    \begin{align}
        \llangle \,p(\twistedD)\e^{-\twistedD} \ZfZero \,\rrangle_{S=-H} =  \left(\det M\right)^{\frac{1}{2}}\e^{-\frac{\omega(X)}{g_s}} \e^{\frac{1}{2} \cG \cdot (\mu^{\Gamma}\circ \XG) }  I^\Gamma\!\left[p(\twistedD^\Gamma) \cZ^{\cFG} \right](-\cG) \,.
    \end{align}
    By Lemma \ref{lemma:someDiffId}\ref{lem:eDonW} in the frame $\Gamma$ and at $\eta^\Gamma = 0$, the last three factors are equal to $I^\Gamma\!\left[p(\twistedD^\Gamma) \e^{-\twistedD^{\Gamma}}\cZ^{\cFG} \right](0)$. As $\intker^\Gamma(0,\XG)=\cF^\Gamma_0(\XG)$, we have
    \begin{align}
        I^\Gamma\!\left[p(\twistedD^\Gamma) \e^{-\twistedD^{\Gamma}}\cZ^{\cFG} \right](0) = \e^{-\frac{1}{g_s^2} \cF^\Gamma_0}p(\twistedD^\Gamma) \e^{-\twistedD^{\Gamma}}\cZ^{\cFG} \,,
    \end{align}
    which completes the proof.
\end{proof}

\begin{remark}
    Specializing the $S$-bracket to $S= \bareDelta$ rather than $S=-H$ also allows for a quick derivation of the operator $\mathsf{D}_\omega$ of \cite{Gu:2023mgf}, the counterpart of $\twistedD$ which acts on the non-holomorphic partition function, from $\twistedD$.
\end{remark}

\section{Wave function transformations and resurgence} 
\label{sec:resurgence}

We now turn to the question of how the operator $\cZ_{\Gamma}$ modifies the resurgence behavior of a resurgent series. As the $S$-bracket involves derivatives with respect to $X$, as the Borel singularities depend on $X$, and as the bracket introduces a dependence on $S$ which is specialized at various points of the reasoning, we require control over the parameter dependence of the formal series in $g_s$ that we manipulate. In Appendix \ref{app:parametricResurgence}, we therefore introduce a rather general class of resurgent series which we call simply ramified $\Omega$-resurgent series, locally uniformly in their parameter dependence. Here $\Omega$ is the set of possible singularities in the Borel plane, simply ramified characterizes the type of singularities that are permitted to occur, and locally uniformly signifies that all bounds and choices that must be made, e.g. with regard to the path of analytic continuation, can be imposed and made independently of the parameter, in a sufficiently small neighborhood of any parameter value.

The upshot of our discussion is Theorem \ref{theorem:allAboutA}, which states that the $S$-bracket maps the class of resurgent series under consideration to itself, and its two corollaries. Corollary \ref{corollary:commutationAlienBracket} establishes that for this class, the pointed alien derivative commutes with the $S$-bracket. Corollary \ref{corollary:doesDeltavanish} proves that for this class, all specializations of the $S$-bracket have singularities at the same locations of the Borel plane, and the associated Stokes constants coincide. This in particular applies to the non-holomorphic topological string partition function, any of its holomorphic limits, and the generating function of holomorphic ambiguities, see Remark \ref{rem:lastrem}.

Let us collect a few comments regarding what is to come before diving into the proof.

\begin{enumerate}[label=(\roman*), ref=(\roman*)]
    \item Before acting with $\eos$, the $S$-bracket shifts the argument of its insertion from $X$ to $X + g_s \eta$. Note that the $g_s$-dependence of this shift is essential: a shift by a constant $a$ would map the set of singularities $\Omega(X)$ to $\Omega(X+a)$.
    
    \item The double $S$-bracket multiplies the insertion by the factor $\e^{\frac{1}{g_s^2}K(g_s \eta, X)}$, $K$ being the Taylor expansion of $\cF_0(X+ g_s \eta)$ around $X$ with the terms up to second order removed. In terms of the counting of powers of $g_s$, this factor is on the same footing as the contributions at higher genus. Without it, however, the insertion would depend on $\eta$ only through the combination $X + g_s \eta$, and the $S$-bracket would reduce to the heat operator $\e^{\frac{g_s^2}{2} S^{IJ}\partial_I \partial_J}$, a function of the derivatives $\partial_I$ alone. The presence of this factor also increases the power of $\eta$ by which each power of $g_s$ can be accompanied. In the Gaussian integral formalism, the distinctive role played by $\cF_0$ compared to the higher genus contributions to the topological string amplitude is more easily discernible, as discussed in Remark \ref{rem:comparisonToGaussian}.
    
     \item We introduce the differential operators $\coeffOp_m$ in Definition \ref{def:Gn} to encapsulate the action of the double $S$-bracket at order $g_s^{2m}$. Their use separates the two sources of $g_s$-dependence: that of the series on which the bracket acts, and that introduced by the bracket via the shift of the argument and the factor involving $K$. The differential operators $\coeffOp_m$ are independent of $g_s$ and of finite order. We can hence study the three operations of which $g_s^{2m}\coeffOp_m$ is composed, differentiation $g_s \partial_I$, multiplication by a holomorphic function, and multiplication by $g_s$, separately, and show that they all preserve the class of the resurgent series the operator acts on.

     \item The $S$-bracket is the sum of the operators $g_s^{2m}\coeffOp_m$ over all $m$. The main analytic step is to show that this sum preserves the class as well. It rests on the estimate of Lemma \ref{lemma:estimateGnG}, which bounds the growth of $\coeffOp_m$ in $m$.

     \item To formulate the commutation with the pointed alien derivative, the $\coeffOp_m$ must act on transseries with a prefactor $\e^{-\omega/g_s}$. As each derivative of this prefactor lowers the order in $g_s$ by one, infinitely many values of $m$ now contribute at a given order in $g_s$. This is addressed in Definition~\ref{def:GnOnTrans} and Lemma~\ref{lemma:SbracketOfWeaklyAdmissible}.

     \item Appendix \ref{app:parametricResurgence} considers a parameter space $W \subset \IC^M$, with $\Omega$ a countable set of holomorphic functions on $W$, and a formal variable $z$. In this section, $z = g_s$, $\Omega$ is a set of holomorphic functions on $V \subset \IC^{n+1}$, and the parameter space is either $W = V$, with parameter $X$, or $W = V \times \Sym_{n+1}(\IC)$, with parameter $(X,S)$. In the latter case, we regard the elements of $\Omega$, and likewise series with coefficients in $\cO(V)$, as functions on $V \times \Sym_{n+1}(\IC)$ which do not depend on the second factor.    
\end{enumerate}

In the following, the leading term $\cF_0$ of a family of holomorphic data $\cF$ will continue to play a distinguished role. $\intker$ will denote the function \eqref{eq:defIntKer} with regard to a choice of $\mfrf_0$. 

\begin{definition} \label{def:Gn}
    Let $g \in \cO(V)$. The function $\Theta[g](t; \eta,X) = \e^{\frac{1}{t^2}\left(\fz(X+ t\eta) - \intker(t\eta,X)\right)}g(X+t\eta)$ is analytic in $t$ near the origin,
    \begin{align}
        \Theta[g](t; \eta,X) = \sum_{m\ge0}t^m \Theta[g]_m(\eta,X) \,.
    \end{align}
    We define the operator $\coeffOp_m$ acting on $g$ as
    \begin{align}
        \coeffOp_m g = \langle \,\Theta[g]_{2m} \,\rangle_S \,, \quad m\in\IN_0 \,.
    \end{align}
    For $\mfra \in \cO(V)((g_s))$, we define $\coeffOp_m \mfra$ by letting $\coeffOp_m$ act coefficientwise in the formal $g_s$ expansion.
\end{definition}

\begin{lemma} \label{lemma:propertiesGn}
    Let $g \in \cO(V)$.
    \begin{enumerate}[label=(\alph*), ref=(\alph*)]
        \item \label{lem:propertiesGnA}$\Theta[g]_m$ is a polynomial in $\eta$ of degree at most $3m$, each of whose monomials has degree at least $m$, and $\Theta[g]_m (- \eta,X) = (-1)^m \Theta[g]_m(\eta,X)$. In particular, $\langle \Theta[g]_m \rangle_S = 0$ for $m$ odd.
        \item \label{lem:GmIsDifferentialOperator}$\coeffOp_m$ is a linear differential operator in $X$ of order at most $2m$, whose coefficients are polynomials in $S$ with coefficients in $\cO(V)$, and $\coeffOp_0 = 1$.
        \item \label{lem:whatGmDoes}For $\mfra \in \cO(V)((g_s))$, we have
        \begin{align} \label{eq:GmInAction}
            \llangle\,\e^{\frac{1}{g_s^2} \fz} \mfra \, \rrangle_S = \sum_{m\ge0} g_s^{2m} \coeffOp_m \,\mfra \,.
        \end{align}
        In particular, for $\mfrf$ a family of holomorphic data,
        \begin{align}
            \llangle \, \ZfZero \, \rrangle_S = \sum_{m\ge0} g_s^{2m} \coeffOp_m \,\ZfOne \,.
        \end{align}
    \end{enumerate}
\end{lemma}
\begin{proof}
    \leavevmode
    \begin{enumerate}[label=(\alph*), ref=(\alph*)]
        \item Consider the $t$-expansions of the two contributions to $\Theta[g]$,
        \begin{align} \label{eq:logFirstContribution}
            \frac{1}{t^2}\left(\fz(X+ t\eta) - \intker(t\eta,X)\right) = \sum_{j > 2} \frac{t^{j-2}}{j!} \partial_{I_1} \cdots \partial_{I_j}\fz(X) \eta^{I_1} \cdots \eta^{I_j}
        \end{align}
        and
        \begin{align} \label{eq:secondContribution}
            g(X+ t\eta) = \sum_{k=0}^\infty \frac{t^k}{k!} (\eta \cdot \partial)^k g(X) \,.
        \end{align}
        At a given order $m$ in $t$, the contribution to $\Theta[g]$ with the lowest order in $\eta$ arises from the 1 in the expansion of the exponential of \eqref{eq:logFirstContribution} multiplying the contribution of order $m$ in $t$ from \eqref{eq:secondContribution}. This term is of order $m$ in $\eta$. The term with the highest order in $\eta$ is 
        \begin{align}
            \frac{1}{m!}\left(\frac{t}{3!}\partial_{I_1} \cdots \partial_{I_3} \fz(X) \eta^{I_1} \cdots \eta^{I_3} \right)^m g(X) \,,
        \end{align}
        hence of order $3m$ in $\eta$. To establish the behavior of $\Theta[g]_m$ under sign flip of $\eta$, note that the dependence of $\Theta[g]$ on $(t,\eta)$ is through $t^2$ and $\eta t$ only.

        \item Looking again at the contributions \eqref{eq:logFirstContribution} and \eqref{eq:secondContribution}, $\Theta[g]_{2m}$ contains derivatives of $g$ of order at most $2m$, with coefficients that are polynomials in $\eta$ and in derivatives of $\fz$. The $S$-bracket of a polynomial in $\eta$ is a polynomial in $S$.

        \item This follows directly from the definition of the double S-bracket \eqref{eq:defDoubleS} and the fact that odd orders in the $t$-expansion of $\Theta[g]$ vanish by \ref{lem:propertiesGnA}: let $\mfra = \sum_{k=-j}^\infty g_s^k \mfra_k$. Then
        \begin{align}
            \llangle \, \e^{\frac{1}{g_s^2} \fz} \mfra \, \rrangle_S &= \left\langle\, \e^{\frac{1}{g_s^2}(\fz(X+ g_s \eta) -\intker(g_s \eta,X))} \sum_{k\ge-j} g_s^k \mfra_k (X+g_s \eta) \right\rangle_S \\
            &= \sum_{k\ge-j} g_s^k \left\langle \,\Theta[\mfra_k] \,\right\rangle_S \big|_{t=g_s} \\
            &= \sum_{k\ge-j} g_s^k \sum_{m\ge0} t^{2m} \coeffOp_m \mfra_k \big|_{t=g_s}\\
            &= \sum_{m\ge 0} g_s^{2m}\, \coeffOp_m \,\mfra \,.
        \end{align}
    \end{enumerate}
\end{proof}

\begin{remark} \label{rem:explicitFormOfGm}
    Explicitly, let $\e^{\frac{1}{t^2}\fullIntKer(t\eta,X)} = \sum_{k \ge 0} L_k(\eta,X)t^{k}$.
    Then 
    \begin{align}
        \Theta[g]_m(\eta,X) = \sum_{k=0}^m \frac{1}{k!} L_{m-k}(\eta,X) (\eta \cdot \partial)^k g(X)
    \end{align}
    and
    \begin{align}
        \coeffOp_m = \sum_{k=0}^{2m} \frac{1}{k!} \langle \, \eta^{I_1}\cdots \eta^{I_k} L_{2m-k}(\eta,X) \, \rangle_S \partial_{I_1} \cdots \partial_{I_k} \,. 
    \end{align}
\end{remark}

\begin{lemma}\label{lemma:estimateGnG}
    Let $V_2 \Subset V_1 \Subset V$, let $r>0$ be such that $\bP(X,r) \subset V_1$ for every $X \in \bV_2$, where $\bP(X,r)$ denotes the closed polydisc of polyradius $r$ centered at $X$, and let $\sigma_0 > 0$. Then there exists $\beta >0$ such that for all $X \in \bV_2$ and all $g$ analytic in a neighborhood of the closed polydisc $\bP(X,r)$,
    \begin{align} \label{eq:estimateGk}
        \forall k \in \IN_0: \quad |\coeffOp_k \,g(X)| \le k! \beta^{2k} \sup_{\bP(X,r)} |g| \quad\quad \text{for} \quad S:\|S\| \le \sigma_0\,.
    \end{align}
\end{lemma}
\begin{proof}
    Let the compact set $A$ be given by $A = \bV_2 \times \{\xi\in \IC^{n+1}: |\xi|_\infty \le r\}$. By the choice of $r$, $\fullIntKer(\xi,X)$ is analytic on $A$, and $M_{\fullIntKer} = \sup \{ |\fullIntKer(\xi,X)|: (\xi,X) \in A \}$ is finite.  

    We begin by applying Cauchy's estimate to the coefficients in the Taylor expansion of the function $t \mapsto \Theta[g](t;\eta,X)$ for $X \in \bV_2$ and $\eta \in \bP(0,\rho)$ for some $\rho > 0$. $\Theta[g](t;\eta,X)$ is analytic in a neighborhood of the closed disc $\bD(0,r/\rho)$, as $X + t\eta \in V$ there. On the circle $|t| = r/\rho$, we have ${|t^{-2}\fullIntKer (t\eta, X)| \le M_{\fullIntKer}\rho^2/r^2}$. Hence,
    \begin{align}
        |\partial_t^m \Theta[g](t;\eta,X)| = m!|\Theta[g]_m(\eta,X)| \le m!\left(\frac{\rho}{r}\right)^m \e^{M_{\fullIntKer} \left(\frac{\rho}{r}\right)^2} \sup_{|t|= r/\rho}|g(X+t\eta)| \,.
    \end{align}
    Setting $\|g\|=\sup_{\bP(X,r)}|g|$, we obtain the estimate
    \begin{align}
        \sup_{\eta \in \bP(0,\rho)} |\Theta[g]_m(\eta,X)| \le \left(\frac{\rho}{r}\right)^m \e^{M_{\fullIntKer} \left(\frac{\rho}{r}\right)^2}\|g\| 
    \end{align}
    for $(X,\eta) \in \bV_2 \times \bP(0,\rho)$.

    To estimate the $S$-bracket of $\Theta[g]_m$, consider first a polynomial $P$ in $\eta$. By definition,
    \begin{align} \label{eq:defPS}
        \langle P\rangle_S = \sum_{k=0}^\infty \frac{1}{k!}(\cO_S^kP)(0)\,, \quad \text{where}\quad \cO_S^k P = \frac{1}{2^k} S^{I_1 J_1} \cdots S^{I_k J_k} \partial_{\eta^{I_1}} \cdots \partial_{\eta^{J_k}}P\,.
    \end{align}
    We can use Cauchy's estimate to bound the derivatives: for any multi-index $\alpha$ of length $n+1$ and order $|\alpha|=2k$,
    \begin{align}
        |(\partial^\alpha P)(0)| \le \frac{(2k)!}{\rho^{2k}} \sup_{\eta \in \bP(0,\rho)} |P|\,.
    \end{align}
    Thus, for any $\rho>0$,
    \begin{align}
        \left| \frac{1}{k!} (\cO_S^k P)(0) \right| \le \frac{(2k)!}{k!}\left(\frac{(n+1)^2\|S\|}{2\rho^2}\right)^k \sup_{\eta \in \bP(0,\rho)} |P| \,.
    \end{align}
    Now, let $m \ge 1$ and $P= \Theta[g]_{2m}$. By Lemma \ref{lemma:propertiesGn}\ref{lem:propertiesGnA}, the degrees of the monomials contributing to $P$ lie between $2m$ and $6m$, hence, $\langle P \rangle_S$ as given in \eqref{eq:defPS} receives contributions from the summands at $m \le k \le 3m$. Choosing $\rho = \sqrt{k}$ for the estimate of the $k^{\mathrm{th}}$ summand, we obtain
    \begin{align}
        \left| \frac{1}{k!} (\cO_S^k \Theta[g]_{2m})(0) \right| \le \frac{(2k)!}{k! k^k} \left(\frac{(n+1)^2\sigma_0}{2}\right)^k \left(\frac{k}{r^{2}}\right)^m \e^{\frac{k M_{\fullIntKer}}{r^2}}\|g\| \le \kappa^k \left(\frac{k}{r^{2}}\right)^m\|g\| \,, 
    \end{align}
    where $\kappa=2 (n+1)^2 \sigma_0 \e^{\frac{M_{\fullIntKer}}{r^2}}$ and we have used $k! \le k^k$ and $(2k)! \le 4^k (k!)^2$ by $\binom{2k}{k} \le \sum_{j=0}^{2k} \binom{2k}{j} = (1+1)^{2k}=4^k$ for the final estimate. Summing over $k$ from $m$ to $3m$, we obtain \eqref{eq:estimateGk} with
    \begin{align}
        \beta^2 = 3 \frac{\e^4}{r^2} \max(1,\kappa)^3 \,,
    \end{align}
    by $k^m \le (3m)^m \le (3\e)^m m!$ and $\sum_{k=m}^{3m} \kappa^k \le 3m \max(1,\kappa)^{3m} \le (\e \max(1,\kappa))^{3m}$.
\end{proof}

We next extend Definition \ref{def:Gn} to permit $\coeffOp_m$ to act on transseries of the form $\e^{-\omega/g_s} \cO(V)((g_s))$. This requires care, as upon expanding the exponential, infinitely many terms contribute at each order of $g_s$.

\begin{definition} \label{def:GnOnTrans}
    Let $\omega \in \cO(V)$ and $\mu = \partial \omega$.
    \begin{enumerate}[label=(\alph*), ref=(\alph*)]
        \item By $\e^{-\omega/g_s} \cO(V)((g_s))$, we denote the free module of rank one over $\cO(V)((g_s))$ with generator $\e^{-\omega/g_s}$, on which derivatives act by 
            \begin{align} \label{eq:defDerivMod}
                \partial_I \left(\e^{-\frac{\omega}{g_s}}\mfra \right) = \e^{-\frac{\omega}{g_s}} \left(\partial_I - \frac{\mu_I}{g_s} \right) \mfra \,, \quad \mfra \in \cO(V)((g_s)) \,.
            \end{align}
        Multiplication by $\e^{-\omega/g_s}$ denotes the isomorphism $\mfra \mapsto \e^{-\omega/g_s}\mfra$ from $\cO(V)((g_s))$ to this module, and multiplication by $\e^{\omega/g_s}$ its inverse.
        \item For $m \in \IN_0$, we define the operator
            \begin{align} \label{eq:defGnOnTrans}
                \coeffOpOmegaM = \e^{\frac{\omega}{g_s}} \,g_s^{2m} \coeffOp_m \,\e^{-\frac{\omega}{g_s}}
            \end{align}
        on $\cO(V)((g_s))$.
    \end{enumerate}
\end{definition}

\begin{remark} \label{rem:formOfGmOmega}
    As the operators $\partial_I$ defined in \eqref{eq:defDerivMod} commute and satisfy the Leibniz rule, the operator $\coeffOpOmegaM$ is well-defined. It is obtained from $g_s^{2m} \coeffOp_m$ by the replacement $g_s\partial_I \mapsto (g_s \partial_I - \mu_I)$. Hence,
    if
    \begin{align} \label{eq:gmExplicit}
        g_s^{2m} \coeffOp_m = \sum_{k=0}^{2m} c^{I_1 \cdots I_k} g_s^{2m-k} (g_s \partial_{I_1}) \cdots (g_s \partial_{I_k})
    \end{align}
    for coefficients $c^{I_1 \cdots I_k}$ which are holomorphic in $X$ and polynomial in $S$, then 
    \begin{align} \label{eq:GOmegaMexplicit}
         \coeffOpOmegaM = \sum_{k=0}^{2m} c^{I_1 \cdots I_k} g_s^{2m-k} (g_s \partial_{I_1}- \mu_{I_1}) \cdots (g_s \partial_{I_k}- \mu_{I_k}) \,.
    \end{align}
\end{remark}

\begin{remark}
    The sum over $m$ in \eqref{eq:GmInAction} is finite at each order in $g_s$. This is no longer the case for the $S$-bracket of a weakly admissible insertion. The following lemma addresses this issue.
\end{remark}

\begin{lemma} \label{lemma:SbracketOfWeaklyAdmissible}
    Let $\omega \in \cO(V)$, $\mu = \partial \omega$, and $\mfra \in \cO(V)((g_s))$. The insertion associated with $\e^{\frac{1}{g_s^2}\fz} \e^{-\frac{\omega}{g_s}} \mfra$ is of the form $\e^{-\frac{\omega}{g_s}} \e^{-\mu \cdot \eta} G$, with $G$ an admissible insertion, and
    \begin{align} \label{eq:bracketTrans}
        \llangle \e^{\frac{1}{g_s^2}\fz}\e^{-\frac{\omega}{g_s}} \mfra \rrangle_S = \sum_{m \ge 0}g_s^{2m} \coeffOp_m \left(\e^{-\frac{\omega}{g_s}}\mfra\right) = \e^{-\frac{\omega}{g_s}} \sum_{m\ge0} \coeffOpOmegaM \mfra \,,
    \end{align}
    where the left-hand side is the $S$-bracket of a weakly admissible insertion, and the series on the right converges absolutely at each order in $g_s$.
\end{lemma}
\begin{proof}
    Expanding $\omega(X+ g_s \eta)$ as
    \begin{align}
        \omega(X+g_s \eta) =  \omega(X) + g_s \,\mu(X) \cdot \eta + \rho(g_s \eta,X) \,,
    \end{align}
    we note that the insertion associated with $\e^{\frac{1}{g_s^2}\fz} \e^{-\frac{\omega}{g_s}} \mfra$ is of the announced form
    \begin{align} \label{eq:formOfG}
        \e^{-\frac{\omega(X)}{g_s}} \e^{-\mu \cdot \eta} G \quad \text{with} \quad
        G = \e^{-\frac{\rho(g_s \eta,X)}{g_s}} \e^{\frac{1}{g_s^2}K(g_s \eta,X)}\mfra(X+g_s\eta) \,.
    \end{align}

    For the remainder of the proof, we can restrict without loss of generality to the case $w \in \cO(V)$. To see this, let ${w = \sum_{j \ge -N} w_j\, g_s^j}$ with $w_j \in \cO(V)$. Each of the three expressions in \eqref{eq:bracketTrans}, multiplied by $\e^{\frac{\omega}{g_s}}$, commutes with multiplication by $g_s$, and applied to an element of $\cO(V)$, it contains no negative powers of $g_s$: for the $S$-bracket, this follows from the form \eqref{eq:formOfG} of $G$, as $\rho(g_s \eta, X) = O(g_s^2)$ and $K(g_s \eta, X) = O(g_s^3)$, and for $\coeffOp^\omega_m$ from \eqref{eq:GOmegaMexplicit}. Hence, the coefficient of $g_s^d$ of each expression evaluated on $w$ is the sum over $-N \le j \le d$ of the coefficients of $g_s^{d-j}$ of the same expression evaluated on $w_j$. As this sum is finite, it suffices to prove the equalities \eqref{eq:bracketTrans}, and the absolute convergence of the series over $m$ at each order in $g_s$, for each $w_j$ separately. We will thus assume $w \in \cO(V)$ in the following.

    What remains to be shown is
    \begin{align} \label{eq:SbracketGOmegaIdentity}
        \langle \e^{-\mu \cdot \eta} G \rangle_S = \sum_{m \ge 0}  \coeffOpOmegaM(\mfra )
    \end{align}
    with absolute convergence at each order in $g_s$. To prove this, we will accommodate the structure suggested by the substitution of operators $g_s\partial_I \mapsto g_s \partial_I - \mu_I$ to obtain $\coeffOpOmegaM$ from $g_s^{2m}\coeffOp_m$: we replace $\omega$ by $s\omega$ for $s$ a formal variable, and expand both sides in powers of $g_s$ and $s$ and show that the coefficients agree. As series in $s$ arise at each order in $g_s$, we then show that the series converge upon specializing $s$ to a complex variable, to complete the proof.

    Upon $\omega \mapsto s \omega$, each summand on the right-hand side of \eqref{eq:SbracketGOmegaIdentity} has the expansion
    \begin{align} \label{eq:coeffsGmSomega}
        \coeffOpSOmegaM \mfra = \sum_{k=0}^{2m} s^k g_s^{2m-k} b_{m,k} 
    \end{align}
    with functions $b_{m,k} \in \cO(V)[S]$. Note that $\coeffOpSOmegaM$ at each $m$ thus contributes exactly one term to the coefficient of $g_s^d$ of $\sum_m \coeffOpSOmegaM \mfra$ for $d \le 2m$, to yield the infinite sum of terms $\sum_{k \ge 0} b_{(d+k)/2,k} s^k$ (setting terms with half-integer indices to zero).

    To evaluate the left-hand side of \eqref{eq:SbracketGOmegaIdentity}, we introduce
    \begin{align}
        G^{(s)} = \e^{-\frac{s}{g_s}\rho(g_s \eta,X)} \e^{\frac{1}{g_s^2}K(g_s \eta,X)}\mfra(X+g_s\eta) = \sum_{d \ge 0} g_s^d G_d^{(s)} \,, \quad G_d^{(s)} \in \cO(V)[\eta,s] \,.
    \end{align}
    Multiplied by $\e^{-s \mu\cdot \eta}$ to relate to the insertion on the left-hand side of \eqref{eq:SbracketGOmegaIdentity}, this is a formal power series in $g_s$ and $s$ whose coefficients we introduce as
    \begin{align} \label{eq:weaklyAdmissibleFormal}
        \e^{-s \mu\cdot \eta} G^{(s)} = \sum_{k\ge 0 , d\ge 0 } E_{k,d} \,s^k g_s^d \,.
    \end{align}
    We will show that
    \begin{align} \label{eq:SbracketEkd}
        \langle \,E_{k,d}\, \rangle_S = \begin{cases} b_{m,k}  &\text{if } k+d = 2m \,,\\ 0  &\text{if } k+d \text{ is odd.} \end{cases}
    \end{align}
    To relate the $S$-bracket of \eqref{eq:weaklyAdmissibleFormal} to  Definition \ref{def:Gn} of the operator $\coeffOp_m$, we consider
    \begin{align}
        \Theta[ \e^{-c \,\omega}\mfra](t;\eta,X) =\e^{\frac{1}{t^2}\fullIntKer(t \eta,X)}\e^{-c \left(\omega(X) + t \mu \cdot \eta + \rho(t \eta,X) \right)}\mfra(X + t\eta)
    \end{align}
    for a constant $c\in \IC$; as $\e^{-c\,\omega}\mfra \in \cO(V)$, it can serve as an argument for $\Theta[\cdot]$. The substitution $t \mapsto g_s$, $c \mapsto s/g_s$ maps $\e^{c\,\omega}\Theta[\e^{-c\, \omega}\mfra]$ to $\e^{-s \mu \cdot \eta}G^{(s)}$, hence
    \begin{align}
        \e^{c\,\omega}\Theta[ \e^{-c \,\omega}\mfra]_m(\eta,X) = \sum_{k+d = m}E_{k,d} \,c^k \,.
    \end{align}
    By Definition \ref{def:Gn} and Lemma \ref{lemma:propertiesGn}\ref{lem:propertiesGnA}, for $m \in \IN_0$,
    \begin{align}
        \e^{c \, \omega} \coeffOp_m( \e^{-c \, \omega} \mfra) = \sum_{k+d = 2m} \langle \,E_{k,d} \rangle_S \,c^k \,, \quad \sum_{k+d = 2m+1} \langle \,E_{k,d} \rangle_S \,c^k = 0 \,.
    \end{align}
    To relate the action of $\coeffOp_m$ to that of $\coeffOpOmegaM$, note that $\e^{c\, \omega}\partial_I \e^{-c \, \omega}=\partial_I - c\,\mu_I$, which is the action \eqref{eq:defDerivMod} with $c$ in place of $1/g_s$. Hence, by Remark \ref{rem:formOfGmOmega} and \eqref{eq:coeffsGmSomega},
    \begin{align}
        \e^{c \, \omega} \coeffOp_m( \e^{-c \, \omega} \mfra) = \sum_{k=0}^{2m}  b_{m,k}\,c^{k} \,.
    \end{align}
    As these equalities between polynomials in $c$ hold for all $c\in \IC$, comparing coefficients yields \eqref{eq:SbracketEkd}.
    
    It remains to show that the series that arise at each order of $g_s$ converge absolutely. To this end, now let $s \in \IC$. Then $\e^{-s \mu \cdot \eta}G^{(s)}$ is a weakly admissible insertion, and by Lemma \ref{lemma:SbracketAnalytic}, the coefficient of $g_s^d$ of its $S$-bracket is
    \begin{align}
        \langle \,\e^{-s \mu \cdot \eta}G_d^{(s) \,} \rangle_S = \e^{\frac{1}{2}s^2 \mu S \mu} p_d(s) \,, \quad p_d(s) = \left[ \e^{-s \mu S \partial_\eta}\e^{\cO_S}G_d^{(s)}\right]_{\eta=0} \,.
    \end{align}
    As $G_d^{(s)} \in \cO(V)[\eta,s]$, $p_d(s)$ is a polynomial in $s$. The bracket is therefore an entire function in $s$. Its Taylor coefficients at $s=0$ are the brackets $\langle \, E_{k,d} \, \rangle$. Indeed, the proof of Lemma \ref{lemma:SbracketAnalytic} is algebraic. It can therefore also be applied to the $S$-bracket of the formal expression \eqref{eq:weaklyAdmissibleFormal}, where it implies $\sum_{k \ge 0} \langle E_{k,d} \rangle_S \,s^k$ is the expansion of $\e^{\frac{1}{2}s^2 \mu S \mu}p_d(s)$ in powers of $s$, with the same polynomial $p_d$ just introduced. As the Taylor series of an entire function converges absolutely at every point, we thus have shown absolute convergence of $\sum_{k \ge 0} \langle \, E_{k,d} \, \rangle_S\,s^k$. By \eqref{eq:SbracketEkd}, this concludes the proof.
\end{proof}

\begin{lemma} \label{lemma:classOfGm}
    Let $\mfra$ be a simply ramified $\Omega$-resurgent series, locally uniformly in $X \in V$, with maximal polar order at most $p$ at $\omega \in \Omega$. Then for every $m\ge0$, $g_s^{2m} \coeffOp_m \mfra$ is a simply ramified $\Omega$-resurgent series, locally uniformly in $(X,S) \in V \times \Sym_{n+1}(\IC)$, with maximal polar order at most $p$ at $\omega$, and for every pair $(\gamma, V_1)$ which is admissible for $w$ at $\omega$ and every $\sigma_0 > 0$, the pair $(\gamma, V_1 \times B_{\sigma_0})$, with $B_{\sigma_0} = \{ S \in \Sym_{n+1}(\IC) : \| S \| < \sigma_0 \}$, is admissible for $g_s^{2m} \coeffOp_m w$ at $\omega$, and on $V_1 \times B_{\sigma_0}$,
    \begin{align} \label{eq:PhiOnGm}
        \Phi_{\omega,\gamma}[g_s^{2m} \coeffOp_m w] = \coeffOp_m^\omega\, \Phi_{\omega,\gamma}[w] \,.
    \end{align}
\end{lemma}
\begin{proof}
    Regarded as a series on $V \times \Sym_{n+1}(\IC)$ which does not depend on $S$, $w$ is a simply ramified $\Omega$-resurgent series, locally uniformly in $(X,S)$, and if $(\gamma, V_1)$ is admissible for $w$ at $\omega$, then so is $(\gamma, V_1 \times B_{\sigma_0})$ for every $\sigma_0 > 0$, as the elements of $\Omega$ do not depend on $S$.
    
    By \eqref{eq:gmExplicit}, $g_s^{2m} \coeffOp_m \mfra$ is obtained from $\mfra$ by finitely many applications of the three operations of Lemma \ref{lemma:singularityUnderOps}, with $W = V \times \Sym_{n+1}(\IC)$ and $x = (X,S)$. By that lemma, each of these operations preserves the class and the bound $p$ on the polar order of $\mfra$, and acts on the factors of \eqref{eq:gmExplicit} to map $g_s^{2m} \coeffOp_m \mfra$ to the right-hand side of \eqref{eq:PhiOnGm}, with $\coeffOpOmegaM$ given in \eqref{eq:GOmegaMexplicit}.
\end{proof}

\begin{theorem} \label{theorem:allAboutA}
    Let $\mfra$ be a simply ramified $\Omega$-resurgent series, locally uniformly in $X \in V$, with maximal polar order at most $p$ at $\omega \in \Omega$, and let
    \begin{align} \label{eq:defA}
        \mfrA = \llangle \, \e^{\frac{1}{g_s^2}\fz} \mfra \rrangle_S = \sum_{m\ge0} g_s^{2m}\,\coeffOp_m \, \mfra \,.
    \end{align}
    \begin{enumerate}[label=(\alph*), ref=(\alph*)]
        \item \label{thm:mfrAclass}$\mfrA$ is a simply ramified $\Omega$-resurgent series, locally uniformly in $(X,S) \in V \times \Sym_{n+1}(\IC)$, with maximal polar order at most $p$ at $\omega$.
        
        \item \label{thm:mfrAsing}Let the pair $(\gamma,V_1)$ be admissible for $\mfra$ at $\omega$. Then for every connected open $V_2 \Subset V_1$ and every $\sigma_0 >0$, the pair $(\gamma, V_2 \times B_{\sigma_0})$, with $B_{\sigma_0} = \{S \in \Sym_{n+1}(\IC) : \|S\| < \sigma_0\}$, is admissible for $\mfrA$ at $\omega$, and on {$V_2 \times B_{\sigma_0}$},
        \begin{align}
            \Phi_{\omega,\gamma}[\mfrA] = \sum_{m\ge0} \coeffOpOmegaM \Phi_{\omega,\gamma}[\mfra] \,,
        \end{align}
        where the sum over $m$ converges coefficientwise: writing
       \begin{align}
           \coeffOpOmegaM \Phi_{\omega,\gamma}[\mfra] = \sum_{M \ge 1-p} c_{m,M}\, g_s^M \,,
        \end{align}
        with a lower bound on $M$ which does not depend on $m$, the series $\sum_{m\ge0} c_{m,M}$ converges for every $M$, uniformly on compact subsets of $V_2 \times B_{\sigma_0}$, to the coefficient of $g_s^M$ of $\Phi_{\omega,\gamma}[\mfrA]$.

        \item \label{thm:alienInTermsOfG}In a neighborhood of every $\omega$-regular point, 
        \begin{align}
            \dotDelta_\omega \mfrA = \sum_{m\ge 0}g_s^{2m} \coeffOp_m \dotDelta_\omega \mfra \,,
        \end{align}
        and the sum over $m$ converges coefficientwise, as in \ref{thm:mfrAsing}.
    \end{enumerate}
\end{theorem}

\begin{proof} 
    It suffices to consider $\mfra \in g_s\cO(V)[[g_s]]$: let $a\, g_s^{-j}$, $j \ge 0$ be one of the finitely many terms of $\mfra$ of non-positive order in $g_s$, with $a \in \cO(V)$. Its contribution to $\mfrA$ is $\sum_{m \ge 0}g_s^{2m -j}\coeffOp_m a$. The finitely many terms with $2m -j \le 0$ have Borel transform $\coeffOp_m a \, \delta^{(j-2m)}$. The Borel transform of the remaining ones is
    \begin{align}
        \sum_{2m > j} \coeffOp_m a \, \frac{\zeta^{2m-j-1}}{(2m-j-1)!} \,.
    \end{align}
    By Lemma \ref{lemma:estimateGnG}, $|\coeffOp_m a| \le m! \beta^{2m} \sup_{\bV_1} |a|$ on $\bV_2$ for $\|S\| \le \sigma_0$. As $m!/(2m-j-1)!$ decays factorially, the series converges for all $\zeta$, locally uniformly in $(X,S)$. The Borel transform of the contribution to $\mfrA$ is therefore the sum of finitely many terms $c_k \delta^{(k)}$, $c_k \in \cO(V)[S]$, and of a function which is entire in $\zeta$ and analytic in $(X,S)$. Its presence is thus compatible with \ref{thm:mfrAclass}, and does not enter in \ref{thm:mfrAsing} or \ref{thm:alienInTermsOfG}. 
    Therefore, we will henceforth consider $\mfra = \sum_{k\ge0} \mfra_k g_s^{k+1}$. 
    
    $\mfrA$ has the formal $g_s$-expansion
        \begin{align}
            \mfrA = \sum_{k\ge0} \mfrA_k \,g_s^{k+1} \,, \quad \text{with} \quad \mfrA_k=\sum_{m\le k/2} \coeffOp_{m} \, \mfra_{k-2m} \,,
        \end{align}
        with coefficients analytic in $V \times \Sym_{n+1}(\IC)$. As $\mfra$ is resurgent, hence in particular Gevrey-1, locally uniformly in $V$, we can find constants $A$, $B$ for all $X \in \bV_1$ for any $V_1 \Subset V$ such that
        \begin{align}
            | \mfra_k | \le A B^k k! \,.
        \end{align}
        Hence, by Lemma \ref{lemma:estimateGnG}, for $V_2 \Subset V_1$ and $X \in \bV_2$ and for every $\sigma_0>0$, there exists $\beta>0$ such that for $S: \| S\| \le \sigma_0$, 
        \begin{align}
            |\mfrA_k| \le  \sum_{m \le k/2} m! \beta^{2m} A B^{k-2m} (k-2m)! \le A \left(2\max(\beta,B)\right)^k k!\,,
        \end{align}
        where the final inequality follows from $m! (k-2m)! \le k!$, and we have used the crude bound $\lfloor k/2 \rfloor + 1 \le 2^k$. Hence,
        $\mfrA$ is Gevrey-1, locally uniformly in the variables $(X,S)$. 
        
        We next compute its Borel transform $\hat{\mfrA}$. We have
        \begin{align} \label{eq:defAhat}
            \hat{\mfrA} = \sum_{k\ge0} \frac{\zeta^k}{k!} \sum_{m\le k/2} \coeffOp_m \mfra_{k-2m} = \sum_{m\ge0}\sum_{j \ge 0} \coeffOp_m \mfra_j \frac{\zeta^{j+2m}}{(j+2m)!}
        \end{align}
        as an equality of formal power series in $\zeta$. By
        \begin{align}
            \frac{\zeta^{2m-1}}{(2m-1)!} * \frac{\zeta^j}{j!} = \frac{\zeta^{j+2m}}{(j+2m)!}\quad \text{for} \quad m\ge 1 \,,
        \end{align}
        we can write
        \begin{align}
            \convPartner_m * \hat{\mfra} = \sum_{j\ge0} \mfra_j \frac{\zeta^{j+2m}}{(j+2m)!} \quad \text{where} \quad \convPartner_m = \frac{\zeta^{2m-1}}{(2m-1)!} \,.
        \end{align}
        Having $\coeffOp_m$ act order by order in $\zeta$, we obtain the equality of formal power series
        \begin{align} \label{eq:convolutionA}
            \coeffOp_m(\convPartner_m * \hat{\mfra}) = \sum_{j\ge0} \coeffOp_m \mfra_j \frac{\zeta^{j+2m}}{(j+2m)!} \,.
        \end{align}
        Setting $K_0 * \cdot = \id$, the identity holds for all $m\in \IN_0$, such that
        \begin{align} \label{eq:AhatViaConv}
            \hat{\mfrA} = \sum_{m\ge0} \coeffOp_m ( K_m * \hat{\mfra}) 
        \end{align}
        as an equality of formal power series in $\zeta$.

        To study the convergence of this series, let $\hat{\mfra}$ be analytic, hence bounded, on $\{|\zeta| \le \rho_1\} \times \bV_1$. From \eqref{eq:convolutionA}, we see directly that the Taylor series of $\convPartner_m * \hat{\mfra}$ in $\zeta$ for $|\zeta| \le \rho_1$ converges uniformly in $X \in \bV_1$. By linearity of $\coeffOp_m$ and the estimate \eqref{eq:estimateGk}, we can bound the difference between $\coeffOp_m$ acting on $\convPartner_m * \hat{\mfra}$ and on its partial sums uniformly for $X \in \bV_2$ and $\|S\| \le \sigma_0$ in terms of the difference of $\convPartner_m * \hat{\mfra}$ and its partial sums. Hence, $\coeffOp_m$ acting on the analytic function $\convPartner_m * \hat{\mfra}$ is analytic and has the Taylor expansion \eqref{eq:convolutionA}. To conclude the convergence argument, we need a uniform bound on $\convPartner_m * \hat{\mfra}$. As we have Lemma \ref{lemma:contConv} at our disposal, we apply it to this case, even though no analytical continuation is yet needed:  we choose the segments $\gamma=[0,\zeta]$ for which $\cont_\gamma (K_m * \hat{\mfra}) = K_m*\hat{\mfra}$, and set $\ell = \rho_1$. Let $|\hat{\mfra}| \le M$ on $\gamma$ for all $X \in \bV_1$. Combining \eqref{eq:boundconv} and \eqref{eq:estimateGk}, we then obtain the bound
        \begin{align} \label{eq:boundContGm}
            |\coeffOp_m(K_m * \hat{\mfra})| \le M \frac{(\beta \ell)^{2m}}{m!} \quad \text{for } X \in \bV_2 \,,\|S\| \le \sigma_0 \,,
        \end{align}
        as $(m!)^2 \le (2m)!$. This yields the uniform convergence of the right-hand side of \eqref{eq:AhatViaConv} on $\{ |\zeta| \le \rho_1\} \times \bV_2 \times\{\|S\|\le \sigma_0 \}$. By the Weierstrass convergence theorem, the sum is jointly analytic in $\zeta$, $X$ and $S$, and its Taylor coefficients can be computed by exchanging differentiation and summation. They hence coincide with the Taylor coefficients of $\hat{\mfrA}$ displayed in \eqref{eq:defAhat}. The relation \eqref{eq:AhatViaConv} therefore holds as an equality of analytic functions in a neighborhood of the origin in $\zeta$ and locally uniformly in $(X,S)$.

        We next show $\Omega$-continuability of $\mfrA$. Let $X_0 \in V$ and let $\gamma$ be a path avoiding $\Omega(X_0)$, as in Definition \ref{def:locallyUniformly}\ref{def:OgermU}. By Remark \ref{rem:neighborhoodOfGamma}, there is a neighborhood $V_1 \Subset V$ of $X_0$ such that $\hat{\mfra}$ continues along $\gamma$ to a function analytic on $N \times V_1$, with $N$ a neighborhood of $\gamma^*$. Shrinking both $V_1$ and $N$ if necessary, we may assume this continuation to be bounded on $N \times \bV_1$, as well as on $[0,\gamma(0)] \times \bV_1$ by a constant $M >0$. Next, by Lemma~\ref{lemma:contConv}, applied to the initial segments of $\gamma$, $K_m * \hat{\mfra}$ continues along $\gamma$ to a function $\cont_{\gamma}(K_m *\hat{\mfra})$ which is jointly analytic on $N \times V_1$. As by Lemma \ref{lemma:propertiesGn}\ref{lem:GmIsDifferentialOperator}, $\coeffOp_m$ is a finite order differential operator whose coefficients do not depend on $\zeta$, it commutes with this continuation by repeated application of Remark \ref{rem:neighborhoodOfGamma}. Finally, for $\zeta\in N$, the path of continuation for $\hat{\mfra}$ is a part of $\gamma$ followed by a segment in a disc around the endpoint of this part, and the integration path in \eqref{eq:analyticContinuationConv} is this path preceded by $[0,\gamma(0)]$. On all three parts, $|\hat{\mfra}| \le M$, and the length of the integration path is bounded by a constant $\ell>0$ which does not depend on $\zeta$. Hence 
        \begin{align} 
            |\cont_{\gamma} (K_m * \hat{\mfra})(\zeta)| \le M \frac{\ell^{2m}}{(2m)!} \,.
        \end{align}
        By combining this bound with the bound \eqref{eq:estimateGk} from Lemma \ref{lemma:estimateGnG}, we obtain, for any $V_2 \Subset V_1$, the bound
        \begin{align} \label{eq:boundAnalyticContGm}
            |\coeffOp_m(\cont_\gamma(K_m * \hat{\mfra}))| \le M \frac{(\beta \ell)^{2m}}{m!} \quad \text{for } X \in \bV_2 \,,\|S\| \le \sigma_0 \,,
        \end{align}
        using again that $(m!)^2 \le (2m)!$, for some $\beta>0$. Hence, the series of continuations of the terms on the right-hand side of \eqref{eq:AhatViaConv} converges uniformly on $N \times V_2 \times \{\|S\|\le \sigma_0 \}$. By the Weierstrass convergence theorem and uniqueness of analytic continuation, this sum is the continuation of $\hat{\mfrA}$ along $\gamma$, thus demonstrating that $\hat{\mfrA}$ is $\Omega$-continuable, locally uniformly in $(X,S)$. For use when we study the singularities of $\mfrA$, we note that the same argument applies when we leave $N$ to explore the infinite cover of a punctured disc. As \eqref{eq:boundAnalyticContGm} depends on the path only through its length and through the bound of the continuation of $\hat{\mfra}$ along it, the series also converges uniformly for the continuation along the paths $\gamma \cdot \gamma'$ for $\gamma'$ in any family of paths starting at $\gamma(1)$ whose length is bounded and along which the continuation of $\hat{\mfra}$ is bounded, uniformly in the family and in $X\in \bV_1$. 

        Turning now to the study of the singularities of $\mfrA$, let $(\gamma,V_1)$ be admissible for $\mfra$ at $\omega$, let $V_2 \Subset V_1$ be open and connected and $\sigma_0>0$, with $S$ restricted to $\|S\| < \sigma_0$ throughout. Replacing $V_1$ by a set $V_1'$ with $V_2 \Subset V_1' \Subset V_1$, the continuation of $\hat{\mfra}$ is bounded as required above, so that the uniform convergence statements above hold on $V_2$. Now consider the partial sums
        \begin{align}
            \mfrA_L = \sum_{m \le L} g_s^{2m} \coeffOp_m \mfra \,.
        \end{align}
        By Lemma \ref{lemma:classOfGm}, $\mfrA_L$ is a simply ramified $\Omega$-resurgent series with maximal polar order at most $p$ at $\omega$, and
        \begin{align}
            \Phi_{\omega,\gamma}[\mfrA_L] = \sum_{m \le L}\coeffOpOmegaM \Phi_{\omega,\gamma}[\mfra] \,.
        \end{align}
        Thus, the singular germs $\hat{\mfrA}_L := (\hat{\mfrA}_L)_{\omega,\gamma}$, in the notation of Definition \ref{def:singularData}, are of the form
        \begin{align} \label{eq:ALsings}
            \hmfrA_L(u) = \sum_{j=1}^p \frac{b_j^{(L)}}{u^j} + \frac{1}{2\pi \ii} \hpsi_L(u) \log u + R_L(u) \,,
        \end{align}
        with $b_j^{(L)}$ analytic on $V_2 \times B_{\sigma_0}$ and $\hpsi_L$, $R_L$ analytic on $D \times V_2 \times B_{\sigma_0}$. By the comment above, uniform convergence of \eqref{eq:AhatViaConv} holds also on compact subsets of $\tDstar \times V_2$. Thus, $\hmfrA_L$ converges uniformly here to $\hmfrA_{\omega,\gamma}$. We will now show that the three contributions to \eqref{eq:ALsings} converge separately.

        The functions $\hpsi_L$ are the variations $\hmfrA_L(u) - \hmfrA_L(u\, \underline{\e}^{- 2 \pi \ii})$. They therefore converge uniformly on compact subsets of $D^* \times V_2$ to the variation $\hpsi$ of $\hmfrA_{\omega, \gamma}$. As the $\hpsi_L$ are analytic on $D \times V_2$, the maximum principle allows us to bound the difference $|\hpsi_L - \hpsi_{L'}|$ on a closed disc containing the origin by its maximum on the boundary of the disc. As this is contained in a compact subset of $D^*$, uniform convergence tells us that the sequence is also uniform Cauchy on the closed disc, including the origin. By the Weierstrass convergence theorem, $\hpsi$ hence extends analytically to $D \times V_2$.

        The functions $\hmfrAc_L=\hmfrA_L - \frac{1}{2\pi \ii}\hpsi_L \log u$ are single-valued on $D^*$ and converge uniformly on compact subsets of $D^* \times V_2$ to the single-valued function $\hmfrAc = \hmfrA - \frac{1}{2\pi \ii} \hpsi \log u$. As the Laurent coefficients of a function can be extracted by integrals along small circles around the expansion point, and integration and the limit $L \rightarrow \infty$ can be exchanged as the convergence is uniform on the integration path, $\hmfrAc$ has a pole of order at most $p$ at $u=0$, with coefficients $b_j = \lim_{L \rightarrow \infty} b_j^{(L)}$ analytic on $V_2$, and $R_L$ converges uniformly on compact subsets of $D \times V_2$ to an analytic function $R$, again by the maximum principle.

    Hence, $\hmfrA_{\omega,\gamma}$ has a simply ramified singularity at $\omega$ of polar order at most $p$, which proves \ref{thm:mfrAclass}, and its singular data are the limits of those of $\hmfrA_L$, locally uniformly in $(X,S)$. This is \ref{thm:mfrAsing}.

    It remains to prove \ref{thm:alienInTermsOfG}. Near an $\omega$-regular point, Lemma \ref{lemma:alienDerUniform}\ref{lem:alien}, applied to $w$, provides paths $\gamma_{\epsilon}$, weights $c_\epsilon$ and a neighborhood $V_1$ such that the pairs $(\gamma_\epsilon,V_1)$ are admissible for $w$ at $\omega$. By \ref{thm:mfrAsing}, the pairs $(\gamma_\epsilon,V_2 \times B_{\sigma_0})$ are admissible for $\mfrA$ at $\omega$. As the paths and weights in \eqref{eq:defPointed} depend only on $\Omega$,
    \begin{align}
        \dotDelta_\omega \mfrA = \e^{-\frac{\omega}{g_s}}\sum_{\epsilon} c_{\epsilon}\sum_{m \ge 0} \coeffOpOmegaM \Phi_{\omega,\gamma_\epsilon}[\mfra] = \e^{-\frac{\omega}{g_s}}\sum_{m \ge 0} \coeffOpOmegaM \left( \e^{\frac{\omega}{g_s}} \dotDelta_\omega \mfra  \right) = \sum_{m\ge0}g_s^{2m} \coeffOp_m \dotDelta_\omega \mfra \,,
    \end{align}
    the last step following from the Definition \eqref{eq:defGnOnTrans}.
\end{proof}

\begin{corollary} \label{corollary:commutationAlienBracket}
    Let $\cF$ be a family of holomorphic data such that $\ZfOne$ is a simply ramified $\Omega$-resurgent series, locally uniformly in $X \in V$. Then $\llangle \, \ZfZero \, \rrangle_S$ is a simply ramified $\Omega$-resurgent series, locally uniformly in $(X,S)$, with maximal polar orders at most those of $\ZfOne$. For every $\omega \in \Omega$, in a neighborhood of every $\omega$-regular point,
    \begin{align} \label{eq:commuteDeltaBracket}
        \dotDelta_\omega \llangle \, \ZfZero \, \rrangle_S = \llangle \, \dotDelta_\omega \ZfZero \, \rrangle_S \quad \text{where} \quad \dotDelta_\omega\ZfZero:=\e^{\frac{1}{g_s^2}\cF_0}\dotDelta_\omega \ZfOne \,.
    \end{align}
\end{corollary}
\begin{proof}
    By Lemma \ref{lemma:propertiesGn}\ref{lem:whatGmDoes}, $\llangle\,\ZfZero\, \rrangle_S$ is the series \eqref{eq:defA} with $\mfra = \ZfOne$. Theorem \ref{theorem:allAboutA}\ref{thm:mfrAclass} gives the first statement, and \ref{thm:alienInTermsOfG} gives
    \begin{align} \label{eq:alienToG}
        \dotDelta_\omega \llangle\,\ZfZero\, \rrangle_S = \sum_{m \ge0} g_s^{2m} \coeffOp_m \dotDelta_{\omega} \ZfOne 
    \end{align}
    for all $S$ and in a neighborhood $V_1 \subset V$ of every $\omega$-regular point. By Lemma \ref{lemma:alienDerUniform}\ref{lem:alien}, upon shrinking $V_1$, $\dotDelta_\omega \ZfOne \in \e^{-\omega/g_s} \cO(V_1)((g_s))$. We can hence apply Lemma \ref{lemma:SbracketOfWeaklyAdmissible} to identify the right-hand side of \eqref{eq:alienToG} with the double $S$-bracket of a weakly admissible insertion as appears on the right-hand side of the equality \eqref{eq:commuteDeltaBracket}.
\end{proof}

\begin{corollary} \label{corollary:doesDeltavanish}
    Let $\cF$ be as in Corollary \ref{corollary:commutationAlienBracket}, let $\omega = c \cdot \partial \cF_0 + d \cdot X \in \Omega$, and let $X_0 \in V$ be $\omega$-regular. Assume that in a neighborhood of $X_0$,
    \begin{align}
        \dotDelta_\omega \cZ^{\cF} = S_\omega \alienDiffOp_\omega \cZ^{\cF}
    \end{align}
    for a constant $S_\omega \in \IC$, in the notation of \eqref{eq:commuteDeltaBracket}. Then, in a neighborhood of $X_0$ and for every complex symmetric matrix $S$, 
    \begin{align} \label{eq:DeltaAndDwithSthisTime}
        \dotDelta_\omega \llangle \, \cZ^{\cF} \, \rrangle_S = S_\omega \llangle \, \alienDiffOp_\omega \cZ^{\cF} \, \rrangle_S \,,
    \end{align}
    and
    \begin{align} \label{eq:leadingDZ}
        \llangle \, \alienDiffOp_\omega \cZ^{\cF} \, \rrangle_S = \frac{1}{2\pi \ii} \e^{-\frac{\omega}{g_s}}\e^{\frac{1}{2} c \cdot \mu + \frac{1}{2} \mu S \mu} \e^{\cF_1} \left( \frac{\omega}{g_s} + \cO(g_s^0)\right)\,, \quad \mu = \partial \omega \,.
    \end{align}
    In particular, $\dotDelta_\omega \llangle \, \cZ^{\cF} \, \rrangle_S$ vanishes for one $S$ if and only if it vanishes for all $S$, if and only if $S_\omega = 0$.
\end{corollary}
\begin{proof}
    The relation \eqref{eq:DeltaAndDwithSthisTime} follows from Corollary \ref{corollary:commutationAlienBracket} and the linearity of the double $S$-bracket over $\IC$. By Theorem \ref{theorem:covarianceBeforeSpecialization} and Lemma \ref{lemma:someDiffId}\ref{lem:DoutOfI} and \ref{lem:DoutOfS},
    \begin{align}
        \llangle \, \alienDiffOp_\omega \cZ^{\cF} \, \rrangle_S=\frac{1}{2\pi \ii}\e^{-\frac{\omega}{g_s}}\e^{\frac{1}{2}c \cdot \mu+ \frac{1}{2}\mu S \mu} \left[(1+ \twistedDetaS ) \eos \Phif \right]_{\eta = - (S\mu +c)} \,.
    \end{align}
    As $\eos \Phif = \e^{\cF_1}( 1+ \cO(g_s))$ and $\twistedDetaS = \frac{\omega}{g_s} + \cO(g_s^0)$, this yields \eqref{eq:leadingDZ}. The final statement follows as $\omega$ does not vanish on $V$.
\end{proof}

\begin{remark}\label{rem:lastrem}
     The pointed alien derivative acts on formal series in $g_s$ at fixed values of the parameters, see Definition \ref{def:dottedAlien}, and the elements of $\Omega$ depend on $X$ only. Corollaries \ref{corollary:commutationAlienBracket} and \ref{corollary:doesDeltavanish} can therefore be evaluated at $S = s(X,\bX)$ for any matrix valued function $s$: for all such specializations, the singularities of the Borel transform lie in $\Omega(X)$, a singularity at $\omega$ is present for one specialization if and only if it is present for all, and the associated transseries is obtained from the single expression $\So\, \llangle \, \alienDiffOp_\omega \ZfZero \, \rrangle_S$ by the same specialization. Three specializations are of particular interest.
    \begin{enumerate}[label=(\alph*), ref=(\alph*)]
        \item \label{rem:nonH} $S = \bareDelta$. By Corollary \ref{corollary:bcPg},
        \begin{align}
            (\det \bareDelta)^{\frac{1}{2}}\, \llangle \, \ZfZero \, \rrangle_{S = \bareDelta} = \exp \sum_{g \ge 1} g_s^{2g-2} F_g(X,\bX) \,,
        \end{align}
        the non-holomorphic partition function, which by Remark \ref{rem:consequencesOfmasterTrans}\ref{rem:Fwelldefined} does not depend on the frame from which it is constructed. Its pointed alien derivative at $\omega$ is
        \begin{align}
            \So\, (\det \bareDelta)^{\frac{1}{2}}\, \llangle \, \alienDiffOp_\omega \ZfZero \, \rrangle_{S = \bareDelta} \,.
        \end{align}

        \item \label{rem:hol}$S = -H$, for $\Gamma$ as in Definition \ref{def:twoFrames}. By Theorem \ref{theorem:WaveFunctionTransformation} and Corollary \ref{corollary:covarianceAlienDiffOp}, \eqref{eq:DeltaAndDwithSthisTime} becomes
        \begin{align}
            \dotDelta_\omega \cZ^{\cFG} = \So\, \alienDiffOp^\Gamma_\omega \cZ^{\cFG} \,,
        \end{align}
        as $\cZ^{\cF^\Gamma} \circ \XG = (\det M)^{-\frac{1}{2}}\e^{\frac{1}{g_s^2}\cFG_0 \circ \XG} \llangle \, \cZ^{\cF} \, \rrangle_{S= -H}$: 
        the pointed alien derivative of the holomorphic limit in the frame $\Gamma$ is given by the instanton operator of that frame, with the same Stokes constant.

        \item \label{rem:ambig} $S = - \holomorphicDelta$. By Remark \ref{rem:holomorphicAmbiguity},
        \begin{align}
            \llangle \, \ZfZero \, \rrangle_{S = -\holomorphicDelta} = \exp \Big( \cF_1 + \sum_{g \ge 2} g_s^{2g-2} f_g \Big) \,,
        \end{align}
        the generating function of the holomorphic ambiguities, with pointed alien derivative
        \begin{align}
            \So\, \llangle \, \alienDiffOp_\omega \ZfZero \, \rrangle_{S = -\holomorphicDelta} \,.
        \end{align}
    \end{enumerate}
    For $s$ holomorphic in $X$, as in \ref{rem:hol} and \ref{rem:ambig}, the specialized series are again simply ramified $\Omega$-resurgent series, locally uniformly in $X$, as this class is stable under composition with holomorphic maps of the parameters (this is immediate from Definition \ref{def:locallyUniformly}). The specialization \ref{rem:nonH} falls into this class upon treating $\bX$ as an independent variable, on which $\bareDelta$ depends holomorphically.
\end{remark}

\section{Conclusion: what remains to be done} \label{section:Conclusion}
In this work, we have formulated the wave function transformation relating the topological string partition function in different frames as an operation on formal series, the double $S$-bracket, and established two properties: the instanton operator $\alienDiffOp_\omega$ is covariant under this transformation, and the pointed alien derivatives of simply ramified $\Omega$-resurgent series, locally uniformly in their parameters, commute with it. This implies the following:
\begin{enumerate}[label=(\roman*), ref=(\roman*)]
    \item If the topological string partition function in a given frame belongs to this class of resurgent series, then it belongs to this class in every frame.
    \item If, for a singularity $\omega$, its pointed alien derivative in a frame in which $\omega$ is an $A$-period is given by the multiplication operator $\alienDiffOp_\omega$, up to a Stokes constant $\So$, as conjectured in \cite{Gu_2023,Gu:2023mgf}, then its pointed alien derivative at $\omega$ in any frame $\Gamma$ is given by the instanton operator $\alienDiffOp^\Gamma_\omega$ of that frame, with the same Stokes constant.
\end{enumerate}
Beyond proving the premises of these two statements, it remains to prove that the singularities in the Borel plane indeed occur at integral periods of the Calabi-Yau threefold, and that the associated Stokes constants are the generalized Donaldson-Thomas invariants \cite{Joyce} of the corresponding charge, in the chamber determined by the point in moduli space. Aside from the numerical evidence that has accumulated in support of these conjectures \cite{Gu_2023,Gu:2023mgf,Marino:2024yme,Douaud:2024khu,Douaud:2026yhr}, the structural result in \cite{Douaud:2026qfo}, demonstrating that given the conjectured form of the alien derivatives, the algebra they generate coincides with the Kontsevich-Soibelman Lie algebra \cite{Kontsevich:2008fj} (see also \cite{Iwaki_2024}), gives us confidence in their veracity.

\section*{Acknowledgements}
We would like to thank Jie Gu, Albrecht Klemm, Marcos Mari\~no, and Thorsten Schimannek for discussions.

\paragraph{Use of AI tools.} In the preparation of this work, we made extensive use of the large language model Claude (Anthropic) as an interlocutor: to check arguments, to locate errors, to compare conventions in the literature, and to suggest formulations of statements and proofs as well as of the exposition. All statements and proofs in the paper have been verified by the authors, who take full responsibility for its content.
\appendix

\section{Parametric resurgence} \label{app:parametricResurgence}
In this appendix, we collect several definitions and results regarding parametric resurgence that we will use heavily in Section \ref{sec:resurgence}. As these results might be of interest beyond the confines of this work, we use the more conventional letter $z$ as the formal expansion variable, rather than $g_s$. All paths $\gamma$ are assumed piecewise smooth, and we denote the image of a path $\gamma$ by $\gamma^*$.

\medskip

\begin{definition} \label{def:locallyUniformly}
    Let $W \subset \IC^M$ be open for some $M>0$, and let $\Omega$ be a countable set $\{\omega_i\}_{i \in \IN}$ of holomorphic functions on $W$, such that the points $\omega_i(x)$, $i\in \IN$ are pairwise distinct and different from 0 for all $x \in W$, and such that for all compact $K\subset W$, $\{\omega_i(K)\}_{i \in \IN}$ is a locally finite family.\footnote{I.e. any $\zeta \in \IC$ has a neighborhood that intersects only a finite number of elements of the family.} For $x\in W$, $W' \subset W$, we will write $\Omega(x)$ and $\Omega(W')$ for the sets $\{\omega_i(x)\}_{i \in \IN}$, $\{\omega_i(W')\}_{i \in \IN}$ respectively.
    \begin{enumerate}[label=(\alph*), ref=(\alph*)]
        \item A formal power series $\tildephi = \sum_{k=0}^\infty \tildephi_k z^k \in \cO(W)[[z]]$ is Gevrey-1 locally uniformly in $x \in W$, if for every $W_1 \Subset W$, there exist $A, B >0$ such that
        \begin{align} \label{eq:GevreyOne}
            |\tildephi_k(x)| \le A B^k k! 
        \end{align}
        for all $k\ge0$ and all $x \in \bW_1$. We denote the set of these series by $\left(\cO(W)[[z]]\right)_1$.

        \item \label{def:OgermU}
        Let $\hat{\varphi} = \sum_{k \ge 0} \hat{\varphi}_k \zeta^k$ be a power series with coefficients $\hat{\varphi}_k \in \cO(W)$ such that for every $W_0 \Subset W$, there exists a disc $D_{W_0}$ centered at the origin such that the series converges locally uniformly on $D_{W_0} \times W_0$. We denote the analytic function that it defines $\hat{\varphi}$ as well.
        We call $\hat{\varphi}$ an $\Omega$-continuable germ, locally uniformly in $x \in W$, if for every $x_0 \in W$, every neighborhood $W_0 \Subset W$ of $x_0$, and every path $\gamma$ with $\gamma(0) \in D_{W_0}$ and $\gamma^* \cap \Omega(x_0) = \emptyset$, a neighborhood $W_1 \Subset W_0$ of $x_0$ and a disc $D_{\gamma(1)}$ centered at $\gamma(1)$ exist such that $D_{\gamma(1)} \cap \Omega(\overline{W}_1) = \emptyset$ and such that for all $x \in W_1$, $\hat{\varphi}$ admits analytic continuation in $\zeta$ along $\gamma$, and the continuation is jointly analytic on $D_{\gamma(1)} \times W_1$.
        
        We denote the set of all $\Omega$-continuable germs, locally uniformly in $x \in W$, by $\sRhat_{\Omega,W}$. We call the elements of the direct sum
        \begin{align}
            \bigoplus_{k\ge 0}\cO(W) \delta^{(k)}\oplus \sRhat_{\Omega,W}
        \end{align}
        $\Omega$-resurgent functions, locally uniformly in $x \in W$. By analytic continuation of $\Omega$-resurgent functions, we will mean analytic continuation of the component in $\sRhat_{\Omega,W}$.
        
        \item \label{def:simplyRamified}A simply ramified singularity of maximal polar order $p \in \IN$ is a singularity represented, on the universal cover $\tDstar$ of a punctured disc $D^*$ around the origin with coordinate $u$, by a germ of the form
        \begin{align} \label{eq:simplyRamifiedSingRep}
            -\sum_{k=1}^p a_{-k}\frac{(-1)^k (k-1)!}{2\pi \ii \, u^{k}} + \hpsi(u) \frac{\log(u)}{2\pi \ii} + R(u) \,,
        \end{align}
        with $a_{-k} \in \IC$ for $k=1,\ldots,p,$ and $\hpsi$ and $R$ analytic on $D$.\footnote{Here and in the following, we will abbreviate, for functions $f \in \cO(D)$, $f(\pi(u))$ by $f(u)$.} In the notation of \cite[p50]{sauzin2007} (see also \cite{Sauzin} or \cite[Appendix A]{Douaud:2026qfo}), this is the singularity
        \begin{align} \label{eq:simplyRamifiedSing}
            \sum_{k=1}^p a_{-k}\delta^{(k-1)} + \sing \left(\hpsi(u) \frac{\log(u)}{2\pi \ii}\right) \,.
        \end{align}
        
        \item \label{def:simplyRamifiedUniformly} Let $D$ be a disc of radius $\rho >0$ centered at the origin, $D^*$ the punctured disc, $\pi : \tDstar \rightarrow D^*$ its universal cover, and for $\omega \in \Omega$ and $x \in W$, let $D^*_{\omega(x)}$ denote the punctured disc of radius $\rho$, centered at $\omega(x)$. Furthermore, consider the map
        \begin{align} \label{eq:defTauXi}
            \tau_x : \tDstar &\longtwoheadrightarrow D^*_{\omega(x)}  \nonumber\\
             u & \longmapsto \pi(u) + \omega(x) \,.
        \end{align}
        An $\Omega$-resurgent function $\hphi$, locally uniformly in ${x \in W}$, is simply ramified, locally uniformly in ${x \in W}$, if for every $\omega \in \Omega$ and $x_0 \in W$, there exist a $\rho_0 >0$ and $p\in \IN$ with the following property: We set $\rho = \rho_0$ in the definition of $D$, $D^*$, $\tDstar$, $D^*_{\omega(x)}$. Then, for every path $\gamma$ of analytic continuation from the domain of analyticity of $\hphi$ into $D^*_{\omega(x_0)}$, avoiding $\Omega(x_0)$ (as in \ref{def:OgermU}), there is a connected neighborhood $W_1 \Subset W$ of $x_0$ as in \ref{def:OgermU} such that $\dist\left(\omega(x), \Omega(x) - \{\omega(x)\} \right) > \rho_0$ and $\gamma(1) \in D^*_{\omega(x)}$ for all $x \in \bW_1$ and 
        such that the function $\cont\,\hphi(\tau_x(u))$ (with the explicit $x$-dependence left implicit) obtained by analytic continuation along $\gamma$ and then along the projection of paths in $\tDstar$ under $\tau_x$ is analytic on $\tDstar \times W_1$ and has a simply ramified singularity of the form \eqref{eq:simplyRamifiedSingRep} with $a_{-k}$ analytic on $W_1$ and $\hpsi$, $R$ analytic on $D \times W_1$. If \eqref{eq:simplyRamifiedSingRep} holds with the same $p$ for all $x_0 \in W$ and all such paths, we say that $\hphi$ has maximal polar order at most $p$ at $\omega$. 
        
        The preimage of such a function under the Borel transform is called a simply ramified $\Omega$-resurgent series, locally uniformly in $x \in W$. 
    \end{enumerate}
\end{definition}

\begin{remark} \label{rem:freedomTorelabel}
    Note that upon a shift of the indexation of the coefficients of $\tildephi$, we can retain the Gevrey\nobreakdash-1 inequality in the form \eqref{eq:GevreyOne} for all positive indices  by adjusting the constants $A$ and $B$: Let $m >0$. For $k \mapsto k+m$, this is obvious (replace $B$ by a constant larger than 1 if necessary). For $k \mapsto k-m$, use $(k+m)! \le k! (k+m)^m \le k! \e^{m(k+m)}$. We will use this repeatedly when bounding the positive index coefficients of $\sum_{n=-N}^\infty \tildephi_n z^n \in z^{-N}\left(\cO(W)[[z]]\right)_1$. 
\end{remark}

\begin{remark} \label{rem:whyLocalFiniteness}
    Local finiteness of the family $\{\omega_i(K)\}_{i \in \IN}$ for any compact $K\subset W$ ensures that for any $x_0 \in W$ and compact $C \subset \IC$ ($C$ will be a point or $\gamma^*$ in our applications) such that $C \cap \Omega(x_0) = \emptyset$, a neighborhood $W_1 \Subset W$ of $x_0$ exists such that $C \cap \Omega(\bW_1) = \emptyset$. Together with pairwise distinctness, it also implies that for any $\omega \in \Omega$ and $x_0 \in W$, a $\rho_0 > 0$ and a neighborhood $W_1 \Subset W$ of $x_0$ exist such that ${\dist\left(\omega(x), \Omega(x)-\{\omega(x)\}\right)>\rho_0}$ for all $x \in \bW_1$.
\end{remark}
\begin{remark} \label{rem:avoidOmegaV}
    If all points of $\Omega(x)$ present non-removable singularities of $\hphi$ for the parameter value $x$, then, in the definition of $\Omega$-continuable germs above, $W_1$ must be chosen small enough that ${\gamma^* \cap \Omega(W_1) = \emptyset}$. This is always possible by the previous remark.
\end{remark}

\begin{remark} \label{rem:neighborhoodOfGamma}
    Let $\hphi$ be an $\Omega$-continuable germ, locally uniformly in $x$, and let $x_0$ and $\gamma$ be as in Definition \ref{def:locallyUniformly}\ref{def:OgermU}. Applying the hypothesis to the initial segments $\gamma_t = \gamma(t\cdot)$, $t\in (0,1]$, of $\gamma$ yields discs $D_{\gamma_t(1)}$, and neighborhoods $W_1(t) \Subset W_0$ of $x_0$ on which the continuation is jointly analytic. By compactness of $\gamma^*$, finitely many of these discs, say at $t_1 < \ldots < t_n$, cover it. The intersection $\bigcap_{i=1}^n W_1(t_i)$ contains a connected neighborhood $W_1 \Subset W$ of $x_0$ such that the continuation $\cont_\gamma \hphi$ of $\hphi$ along $\gamma$ is jointly analytic on $N \times W_1$, where $N = \bigcup_{j=1}^n D_{\gamma_{t_j}(1)}$ is a neighborhood of $\gamma^*$ on the Riemann surface of the continuation. As $\partial_a \cont_\gamma \hphi$ is analytic on the  connected set $N \times W_1$ and coincides with $\partial_a \hphi$ near $\gamma(0)$, analytic continuation commutes with differentiation in this case.
\end{remark}

\begin{definition} \label{def:singularData}
    Let $W$ and $\Omega$ be as in Definition \ref{def:locallyUniformly}, and let $\tilde{\varphi}$ be a simply ramified $\Omega$-resurgent series, locally uniformly in $x \in W$, with Borel transform $\hat{\varphi}$. Let $\omega \in \Omega$, let $W_1$ be open and connected, and let $\gamma$ be a path with $\gamma(0) \in D_{W_0}$ for some $W_0 \Subset W$ with $W_1 \Subset W_0$, in the notation of Definition \ref{def:locallyUniformly}\ref{def:OgermU}. The pair $(\gamma, W_1)$ is called admissible for $\tilde{\varphi}$ at $\omega$ if there is $\rho_0 > 0$ such that for all $x \in \overline{W}_1$,
    \begin{enumerate}[label=(\roman*), ref=(\roman*)]
        \item $\gamma^* \cap \Omega(x) = \emptyset$,
        \item $\dist\left(\omega(x), \Omega(x) - \{\omega(x)\} \right) > \rho_0$,
        \item $\gamma(1) \in D^*(\omega(x),\rho_0)$,
    \end{enumerate}
    and such that $\cont \,\hphi(\tau_x(u))$ as defined in terms of $\gamma$ and this $\rho_0$ in  Definition \ref{def:locallyUniformly}\ref{def:simplyRamifiedUniformly} has the analyticity properties listed there with regard to this $W_1$. By Definition \ref{def:locallyUniformly}\ref{def:simplyRamifiedUniformly} and Remark \ref{rem:whyLocalFiniteness}, for every $x_0 \in W$, every path $\gamma$ as in that definition is part of an admissible pair $(\gamma, W_1)$ for some neighborhood $W_1 \Subset W$ of $x_0$, and if $(\gamma, W_1)$ is admissible, so is $(\gamma, W_1')$ for every connected open $W_1' \subset W_1$. For an admissible pair $(\gamma, W_1)$, let {$\hphi_{\omega,\gamma}(u):=\cont \, \hphi(\tau_x(u))$} be of the form \eqref{eq:simplyRamifiedSingRep}. We define
    \begin{align}
        \Phi_{\omega,\gamma}[\tildephi] = \sum_{k=1}^p a_{-k} \asymPar^{1-k} + \tildepsi \in \cO(W_1)((\asymPar)) \,,
    \end{align}
    with $\tildepsi = \sum_{k \ge 0} \psi_k \asymPar^{k+1}$ in terms of the coefficients $\hpsi = \sum_{k \ge 0} \psi_k \frac{u^k}{k!}$.
\end{definition}

\begin{definition}\label{def:dottedAlien}
    Let $\tildephi$ be as in Definition \ref{def:singularData}, $\omega \in \Omega$ and $x \in W$. Let $\varpi_1, \cdots, \varpi_{r-1}$ be the points of $\Omega(x)$ on the open segment $\left]0,\omega(x)\right[$, ordered by increasing modulus. For $\epsilon \in \{+,-\}^{r-1}$, let $\gamma_\epsilon$ be a path which starts near the origin, follows the segment towards $\omega(x)$, circumvents $\varpi_i$ to the right if $\epsilon_i=+$ and to the left if $\epsilon_i=-$, and ends on $]0,\omega(x)[ \cap D^*_{\omega(x)}$, beyond the point $\varpi_{r-1}$. Let $p(\epsilon)$ and $q(\epsilon)$ be the numbers of signs $+$ and $-$ in $\epsilon$ respectively. Each $\gamma_\epsilon$ is part of an admissible pair $(\gamma_\epsilon,W_\epsilon)$ for $\tildephi$ at $\omega$, with $x \in W_\epsilon$. The pointed alien derivative of $\tildephi$ at $\omega$ is defined at the point $x$ as 
    \begin{align} \label{eq:defPointed}
        \dotDelta_{\omega(x)} \tildephi = \e^{-\frac{\omega(x)}{\asymPar}} \sum_{\epsilon \in \{+,-\}^{r-1}} c_\epsilon \Phi_{\omega, \gamma_\epsilon}[\tildephi](x) \,, \quad c_\epsilon = \frac{p(\epsilon)!q(\epsilon)!}{r!} \,,
    \end{align}
    where $r$, $\gamma_\epsilon$ and $c_\epsilon$ depend on $x$. We write $\dotDelta_\omega \tildephi$ for the assignment $x \mapsto \dotDelta_{\omega(x)} \tildephi$.
\end{definition}
    
\begin{lemma} \label{lemma:alienDerUniform}
    Let $\omega \in \Omega$.
    \begin{enumerate}[label=(\alph*), ref=(\alph*)]
        \item \label{lem:rigidity}If $\omega' \in \Omega$ satisfies $\omega'(x) \in ]0,\omega(x)[$ for all $x$ in a connected open set $W_0 \subset W$, then $\omega' = \theta \omega$ on $W_0$ for a constant $\theta \in (0,1)$.

        \item \label{lem:dense}Call $x_0 \in W$ $\omega$-regular if every $\omega' \in \Omega$ with $\omega'(x_0) \in ]0, \omega(x_0)[$ is a constant multiple of $\omega$ in a neighborhood of $x_0$. The set of $\omega$-regular points is open and dense in $W$. Its complement is contained in the union
        \begin{align}
            \bigcup_{\substack{\omega' \in \Omega, \\\omega'/\omega \,\text{not locally constant} }}\{x : \omega'(x)/\omega(x) \in (0,1) \} \,.
        \end{align}
        \item \label{lem:alien}Let $\tildephi$ be as in Definition \ref{def:singularData}, and let $x_0$ be $\omega$-regular. A connected neighborhood $W_1 \Subset W$ of $x_0$ and paths $\gamma_\epsilon$ with $\epsilon \in \{+,-\}^{r-1}$ for an $r>0$, independent of $x \in W_1$, exist such that the pairs $(\gamma_\epsilon,W_1)$ for all such $\epsilon$ are admissible for $\tildephi$ at $\omega$ and such that \eqref{eq:defPointed} holds with these paths for all $x \in W_1$. In particular, $\e^{\omega/\asymPar} \dotDelta_\omega \tildephi \in \cO(W_1)((\asymPar))$. 
    \end{enumerate}
\end{lemma}

\begin{proof}
    $\omega'/\omega$ is holomorphic on $W_0$ with values in $\IR$, hence constant by the open mapping theorem. This proves \ref{lem:rigidity}.

    To prove \ref{lem:dense} and \ref{lem:alien}, let $x_0$ be $\omega$-regular, and consider a compact neighborhood $K \subset W$ of $x_0$ and a compact neighborhood $N \subset \IC$ of the closed segment $[0,\omega(x_0)]$. By local finiteness of $\{\omega_i(K)\}_{i \in \IN}$, only finitely many elements of $\Omega$ take a value in $N$ at some point of $K$. As $x_0$ is $\omega$-regular, those among them which evaluated at $x_0$ lie on the segment $]0,\omega(x_0)[$ are of the form $\theta_i \omega$ in a neighborhood of $x_0$, $i=1, \ldots, r-1$ with $0 < \theta_1 < \cdots < \theta_{r-1} < 1$. The remaining ones, with the exception of $\omega$ itself, have positive distance from $[0,\omega(x_0)]$ when evaluated at $x_0$, as the points of $\Omega(x_0)$ are non-zero and pairwise distinct. By the continuity of the elements of $\Omega$, we can therefore choose a neighborhood $W_1 \Subset W$ of $x_0$ with $\overline{W}_1 \subset K$ such that for all $x \in \overline{W}_1$, the segment $[0,\omega(x)]$ has a neighborhood contained in $N$ in which the only elements of $\Omega(x)$ are $\theta_i\, \omega(x)$, $i=1,\ldots,r-1$, and $\omega(x)$. Hence, $x \in W_1$ is $\omega$-regular, with the same $r$ and the same $\theta_i$, $i=1, \ldots, r-1$, as $x_0$. In particular, this shows that the set of $\omega$-regular points is open. Given $\epsilon \in \{+,-\}^{r-1}$ and paths $\gamma^{x}_\epsilon$ as in Definition \ref{def:dottedAlien} defined with regard to $x \in \bW_1$ and $\epsilon$, it is now clear that by shrinking $W_1$ further if necessary, we can find a path $\gamma_\epsilon$ homotopic to all paths $\gamma^x_\epsilon$ and which avoids $\Omega(x)$ for all $x\in \bW_1$. Proceeding in this manner with all $\epsilon \in \{+,-\}^{r-1}$ and shrinking $W_1$ further if required, we can ensure that all pairs $(\gamma_\epsilon,W_1)$ are admissible for $\tildephi$ at $\omega$. Therefore, \eqref{eq:defPointed} holds at every $x\in W_1$ with such fixed paths $\gamma_\epsilon$ and the fixed weights $c_\epsilon$. As $\Phi_{\omega,\gamma_\epsilon}[\tildephi] \in \cO(W_1)((\asymPar))$, this gives $\e^{\omega/\asymPar} \dotDelta_\omega \tildephi \in \cO(W_1)((\asymPar))$, and \ref{lem:alien} is proved.

    It remains to prove density of the set of $\omega$-regular points. To this end, consider a closed ball $K \subset W$. 
    
    Let $N=\bigcup_{x \in K} [0,\omega(x)]$, which is compact, and let $J = \{ j \in \IN : \omega_j(K) \cap N \neq \emptyset \}$. By local finiteness of $\{\omega_i(K)\}_{i\in\IN}$, $J$ is finite. If $x$ in the interior of $K$ is not $\omega$-regular, there exists $j$ such that $\omega_j(x) \in\, ]0,\omega(x)[$ and $\omega_j/\omega$ is not constant in any neighborhood of $x$, hence not constant on $K$. As $\omega_j(x) \in N$, we have $j \in J$, and $x$ lies in one of the finitely many sets
    \begin{align}
        H_j = \{x \in K: \omega_j(x) \in ]0,\omega(x)[ \,,\,\, \omega_j/\omega \text{ not constant on }K\}\,, \quad j \in J\,.
    \end{align}
    The sets $H_j$ are closed: they are empty or the preimage of the closed interval $[0,1]$ under $\omega_j/\omega$ (by assumption, the points of $\Omega(x)$ are non-zero and pairwise distinct, so we can include the boundary points $0$ and $1$). In either case, $H_j$ has empty interior: if $\omega_j/\omega$ were real on an open subset of $W$ contained in $K$, it would be constant on this subset by the open mapping theorem, and thus constant on $K$ by the identity theorem. A finite union of closed sets with empty interior has empty interior. The set of points in the interior of $K$ which are not $\omega$-regular thus has empty interior. As every $x\in W$ lies in the interior of such a $K$, every neighborhood of a non $\omega$-regular point contains $\omega$-regular points, and \ref{lem:dense} is proved.
\end{proof}

\medskip

Below, we will repeatedly need to invoke Borel transforms of formal series multiplied by powers of the formal parameter. For $n\ge1$, let
\begin{align}
    k_n(\zeta)=\frac{\zeta^{n-1}}{(n-1)!}\,,\qquad(k_n*\hphi)(\zeta)=\int_0^\zeta k_n(\zeta-\zeta')\,\hphi(\zeta')\,d\zeta' \,,
\end{align}
such that $\cB(z^n\tildephi)=k_n*\hphi$ for $\tildephi\in z\,\cO(W)[[z]]$. In particular, $k_1*\hphi=\int_0^\zeta\hphi$, and
\begin{align}\label{eq:derivkernel}
    \partial_\zeta(k_1*\hphi)=\hphi,\qquad\partial_\zeta(k_{n+1}*\hphi)=k_n*\hphi\quad\text{for }n\ge1 \,.
\end{align}
We write $K_m=k_{2m}$ for $m\ge1$, and let $K_0*\cdot=\mathrm{id}$.

\begin{lemma} \label{lemma:contConv}
Let $\hphi$ be an $\Omega$-continuable germ, locally uniformly in $x\in W$, and let $x_0\in W$ and $\gamma$ be as in Definition \ref{def:locallyUniformly}\ref{def:OgermU}. Then there exist a neighborhood $W_1\Subset W$ of $x_0$ and a disc $D_{\gamma(1)}$ centered at $\gamma(1)$ with $D_{\gamma(1)}\cap\Omega(\bW_1)=\emptyset$, such that for all $n\ge1$ and all $x\in W_1$, $k_n*\hphi$ admits analytic continuation along $\gamma$, and the continuation is jointly analytic on $D_{\gamma(1)}\times W_1$. In particular, $k_n*\hphi$ is an $\Omega$-continuable germ, locally uniformly in $x\in W$. For $\zeta\in D_{\gamma(1)}$, the continuation is explicitly given by
\begin{align}\label{eq:analyticContinuationConv}
    \cont_\gamma(k_n*\hphi)(\zeta)=\int_{\tilde\gamma_\zeta}k_n(\zeta-\zeta')\,\hphi(\zeta')\,d\zeta',\qquad\tilde\gamma_\zeta=[0,\gamma(0)]\cdot\gamma\cdot[\gamma(1),\zeta] \,,
\end{align}
where $\hphi$ in the integrand is continued along $\tilde\gamma_\zeta$. If $\tilde\gamma_\zeta$ has length at most $\ell$ and $|\hphi|\le M$ on $\tilde\gamma^*_\zeta$, then
\begin{align}\label{eq:boundconv}
    \big|\cont_\gamma(k_n*\hphi)(\zeta)\big|\le M\,\frac{\ell^n}{n!} \,.
\end{align}
\end{lemma}

\begin{proof}
By Remark \ref{rem:neighborhoodOfGamma}, there are a neighborhood $W_1\Subset W$ of $x_0$ and a neighborhood $N$ of $\gamma^*$ on the Riemann surface of the continuation such that $\cont_\gamma\hphi$ is jointly analytic on $N\times W_1$. Shrinking $W_1$ if necessary, we may assume that $[0,\gamma(0)]$ lies in the disc of convergence of $\hphi$ for all $x\in W_1$. We choose a disc $D_{\gamma(1)}\subset N$ centered at $\gamma(1)$. Neither $W_1$ nor $D_{\gamma(1)}$ depends on $n$.

For $\zeta\in D_{\gamma(1)}$ and $x\in W_1$, let $I(\zeta,x)$ denote the right-hand side of \eqref{eq:analyticContinuationConv}. The contribution of the path $[0,\gamma(0)]\cdot\gamma$, which is independent of $\zeta$, is jointly analytic in $(\zeta,x)$, as $k_n$ is entire and the continuation of $\hphi$ is jointly analytic in $(\zeta',x)$ along the path. In the contribution of the segment $[\gamma(1),\zeta]$, we substitute $\zeta'=\gamma(1)+s(\zeta-\gamma(1))$, $s\in[0,1]$, to obtain
\begin{align}
    \int_0^1k_n\big((1-s)(\zeta-\gamma(1))\big)\,\hphi\big(\gamma(1)+s(\zeta-\gamma(1))\big)\,(\zeta-\gamma(1))\,ds \,,
\end{align}
an integral over a fixed interval of a function jointly analytic in $(\zeta,x)$. Hence $I$ is jointly analytic on $D_{\gamma(1)}\times W_1$.

Applying this construction to the initial segments $\gamma_t=\gamma(t\,\cdot)$, $t\in(0,1]$, with discs $D_{\gamma_t(1)}\subset N$, yields functions $I_t$ analytic on $D_{\gamma_t(1)}\times W_1$. For $t$ close to $t'$ and $\zeta\in D_{\gamma_t(1)}\cap D_{\gamma_{t'}(1)}$, the paths $\tilde\gamma_\zeta$ associated to $t$ and $t'$ are homotopic in $N$ with fixed end points, and the integrand is analytic in $\zeta'$ on $N$, so that $I_t=I_{t'}$ by Cauchy's theorem. For $t$ sufficiently small, $I_t=k_n*\hphi$. This establishes that $I$ is the analytic continuation of $k_n*\hphi$ along $\gamma$.

For the bound, let $\sigma(\zeta')$ denote the arc length of $\tilde\gamma_\zeta$ from the origin to $\zeta'$. Then $|\zeta-\zeta'|\le\ell-\sigma(\zeta')$, hence $|k_n(\zeta-\zeta')|\le(\ell-\sigma)^{n-1}/(n-1)!$, and
\begin{align}
    \int_0^\ell\frac{(\ell-\sigma)^{n-1}}{(n-1)!}\,d\sigma=\frac{\ell^n}{n!}
\end{align}
establishes \eqref{eq:boundconv}.
\end{proof}

\medskip

\begin{lemma} \label{lemma:singularityUnderOps}
    Let $\tildephi$ be a simply ramified $\Omega$-resurgent series, locally uniformly in $x\in W$, with maximal polar order at most $p$ at $\omega \in \Omega$, and let $f \in \cO(W)$. Then $\asymPar \tildephi$, $f \tildephi$ and $\asymPar \partial_a \tildephi$ are in the same class, with maximal polar order at most $p$ at $\omega$, and for every admissible pair $(\gamma, W_1)$ for $\tildephi$ at $\omega$, 
    \begin{align} \label{eq:singIdentities}
        \Phi_{\omega,\gamma}[\asymPar \tildephi] = \asymPar \Phi_{\omega,\gamma}[\tildephi] \,, \quad \Phi_{\omega,\gamma}[f \tildephi] = f \Phi_{\omega,\gamma}[\tildephi] \,, \quad \Phi_{\omega,\gamma}[\asymPar \partial_a \tildephi] = (\asymPar \partial_a - \partial_a \omega)\Phi_{\omega,\gamma}[\tildephi] \,.
    \end{align}
\end{lemma}
\begin{proof}
    To prove the first identity, let 
    \begin{align}
        \tildephi = \sum_{k=0}^K c_{-k} \asymPar^{-k} + \tildephi_{+} \quad \text{with } c_{-k} \in \cO(W) \,, \,\, \tildephi_+ \in \asymPar \cO(W)[[\asymPar]] \,. 
    \end{align}
    Then
    \begin{align}  \label{eq:borelTransformNearOrigin}
        \sB(\asymPar \tildephi) = \sum_{k=1}^K c_{-k} \delta^{(k-1)} + c_0 + \int_0^\zeta \hphi_+ \,.
    \end{align}
    This is clearly true for formal power series in $\zeta$, and hence also for analytic functions near the origin, as a convergent power series may be integrated term by term. The $K+1$ summands in the Borel transform of $z\tildephi$ which depend on the coefficients $c_{-k}$, $k=0,\dots,K$, are analytic in $\zeta$ away from the origin and do not contribute to the singular terms at $\omega$. The remaining summand is $\int_0^\zeta\hphi_+=k_1*\hphi_+$. By Lemma~\ref{lemma:contConv}, it is an $\Omega$-continuable germ, locally uniformly in $x\in W$; hence $z\tildephi$ is an $\Omega$-resurgent series, locally uniformly in $x\in W$.

    Now let $(\gamma,W_1)$ be an admissible pair for $\tildephi$ at $\omega$, and let the analytic continuation of $\hphi_+$ to $\tDstar$, in the notation of Definition~\ref{def:locallyUniformly}\ref{def:simplyRamifiedUniformly}, be given by the germ of Definition~\ref{def:locallyUniformly}\ref{def:simplyRamified}. Let $(u_1,x_1)\in\tDstar\times W_1$, and let $\gamma'$ be the projection under $\tau_{x_1}$ of a path in $\tDstar$ from the lift of $\gamma(1)$ to $u_1$. By Lemma~\ref{lemma:contConv}, applied to the path $\gamma\cdot\gamma'$, the continuation of $k_1*\hphi_+$ along $\gamma\cdot\gamma'$ is jointly analytic on $D'\times W_1'$ for a disc $D'$ centered at $\tau_{x_1}(u_1)$ and a neighborhood $W_1'\subset W_1$ of $x_1$. As $\tau_x(u)=\pi(u)+\omega(x)$ is analytic in $(u,x)$ and maps a neighborhood of $(u_1,x_1)$ into $D'$, the function
    \begin{align}
        \Phi(u,x)=\cont\,(k_1*\hphi_+)\big(\tau_x(u)\big)
    \end{align}
    is analytic in a neighborhood of $(u_1,x_1)$. As $(u_1,x_1)$ was arbitrary, and by the uniqueness of analytic continuation, $\Phi$ is analytic on $\tDstar\times W_1$. By the relation $\partial_\zeta(k_1*\hphi_+)=\hphi_+$, which is preserved under analytic continuation, and as $\tau_x$ is a local biholomorphism with derivative $1$, $\partial_u\Phi$ equals the continuation of $\hphi_+$, i.e. the germ of Definition~\ref{def:locallyUniformly}\ref{def:simplyRamified}.

    Let $\Phi_0$ be the primitive of this germ obtained by termwise integration in $u$, computed below. Both $\Phi$ and $\Phi_0$ are analytic on $\tDstar\times W_1$, and $\partial_u(\Phi-\Phi_0)=0$. The difference is therefore a $u$-independent function, analytic on $W_1$, and contributes only to the regular part $R$. We have thus established that $z\tildephi$ is simply ramified, locally uniformly in $x\in W$, and that $\Phi_{\omega,\gamma}[z\tildephi]$ is obtained by the termwise integration of the germ of Definition~\ref{def:locallyUniformly}\ref{def:simplyRamified}.

    The identity now follows by explicit computation: the integral of \eqref{eq:simplyRamifiedSingRep} is given by
    \begin{align} 
        \int \Bigg(\sum_{k=1}^p a_{-k}\frac{(-1)^{k-1} (k-1)!}{2\pi \ii \, u^{k}} + &\hpsi(u) \frac{\log(u)}{2\pi \ii} + R(u) \Bigg) =\\ &\sum_{k=2}^p a_{-k}\frac{(-1)^{k} (k-2)!}{2\pi \ii \, u^{k-1}} + \left(a_{-1}+\int_0^u\hpsi(u)\right) \frac{\log(u)}{2\pi \ii} + \tilde{R}(u)\,,
    \end{align}
    where we have used
    \begin{align}
        \left(\int_0^u \hpsi\right) \log u = \int \hpsi \log u + \int \frac{\int_0^u \hpsi}{u}
    \end{align}
    and absorbed the second term on the right-hand side into $\tilde{R}(u)$, as it is analytic by the vanishing of $\left(\int_0^u \hpsi\right)$ at the origin. By
    \begin{align}
        a_{-1} + \int_0^u \hpsi = a_{-1}+\sum_{k \ge 0} \psi_k \frac{u^{k+1}}{(k+1)!} \quad \Rightarrow \quad \left(a_{-1}+\int_0^u \hpsi\right)^{\widetilde{}} = a_{-1}\asymPar + \sum_{k\ge1 }\psi_{k-1} \asymPar^{k+1}
    \end{align}
    in the notation of Definition \ref{def:singularData}, we have thus established that
    \begin{align}
        \Phi_{\omega,\gamma}[\asymPar \tildephi] = \sum_{k=1}^{p-1} a_{-k-1} \asymPar^{1-k} + a_{-1}\asymPar + \sum_{k\ge1 }\psi_{k-1} \asymPar^{k+1}  = \asymPar \left(\sum_{k=1}^{p-1} a_{-k-1} \asymPar^{-k} + a_{-1} + \sum_{k\ge0 }\psi_{k} \asymPar^{k+1}\right) \,,
    \end{align}
    which is the identity we wished to show.
    
    \smallskip
    The second identity is trivial.
    \smallskip
    
    To prove the third identity, note first that the series $\partial_a \tildephi$ is Gevrey-1, locally uniformly in $x \in W$, by Cauchy's estimate. By Remark \ref{rem:neighborhoodOfGamma}, continuation along the ($x$-independent) path $\gamma$ commutes with $\partial_a$. Near $\omega(x)$, the $x^a$-derivative at fixed $\zeta$ of $\cont \,\hphi(\tau_x(u))$ can be taken in terms of the coordinate $u$. By the chain rule applied to the total derivative of a function $f(\zeta,x)$ evaluated at $f(\tau_x(u),x)$, which we shall write as $f \circ \tau_x$,
    \begin{align}
        \frac{d}{dx^a}\Big|_u (f \circ \tau_x) =(\partial_a|_\zeta f)\circ \tau_x + (\partial_a \tau_x)(\partial_\zeta|_x f)\circ \tau_x \,.
    \end{align}
    As $\tau_x$ is a local biholomorphism with $\tau_x'=1$ (as $\pi$ has this property), we have
    \begin{align}
        \partial_u \big|_x (f \circ \tau_x) = (\partial_\zeta |_x f) \circ \tau_x \,.
    \end{align}
    Hence, by $\partial_a \tau_x = \partial_a \omega$,
    \begin{align}
        (\partial_a|_\zeta f)\circ \tau_x = \frac{d}{dx^a}\Big|_u (f \circ \tau_x) - (\partial_a \omega)\partial_u |_x (f \circ \tau_x) \,,
    \end{align}
    which we abbreviate as
    \begin{align}
        \partial_a |_\zeta = \partial_a |_u - \partial_a \omega \,\partial_u \,.
    \end{align}
    The operator $\partial_a|_u$ acting on \eqref{eq:simplyRamifiedSingRep} differentiates with regard to $x^a$ the coefficients $a_{-k}$, $\hpsi$ and $R$, which are analytic in $x$. The operator $\partial_u$ acts as
    \begin{align}
        \partial_u \Bigg(\sum_{k=1}^p a_{-k}\frac{(-1)^{k-1} (k-1)!}{2\pi \ii \, u^{k}} + &\hpsi(u) \frac{\log(u)}{2\pi \ii} + R(u) \Bigg) =\\& \sum_{k=1}^p a_{-k}\frac{(-1)^{k} k!}{2\pi \ii \, u^{k+1}} + \frac{\hpsi(u)}{2\pi \ii \, u} + \partial_u \hpsi(u)\frac{\log(u)}{2\pi \ii} + R'(u)\,.        
    \end{align}
    By
    \begin{align}
        \partial_u \hpsi = \sum_{k \ge 1} \psi_k \frac{u^{k-1}}{(k-1)!} \quad \Rightarrow \quad  (\partial_u \hpsi)^{\widetilde{}} = \sum_{k\ge 1} \psi_k \asymPar^{k} = \frac{1}{\asymPar} (\tildepsi - \psi_0 \,\asymPar) \,, 
    \end{align}
    and $\hpsi(u)/u = \hpsi(0)/u + \mathrm{analytic}$, this assembles to the contribution
    \begin{align}
        \sum_{k=1}^p a_{-k} \asymPar^{-k} + \hpsi(0) + \frac{1}{\asymPar}(\tildepsi - \psi_0 \,\asymPar) = \frac{1}{\asymPar} \left(\sum_{k=1}^p a_{-k} \asymPar^{1-k} + \tildepsi \right)
    \end{align}
    to $\Phi_{\omega,\gamma}[\partial_a \tildephi]$. We have thus established
    \begin{align}
        \Phi_{\omega,\gamma}[\partial_a \tildephi] = (\partial_a - \frac{\partial_a \omega}{\asymPar})\Phi_{\omega,\gamma}[\tildephi] \,.
    \end{align}
    The final identity then follows by application of the first. 
    
    The statement regarding the maximal polar order follows as none of the three operators on the right of \eqref{eq:singIdentities} lowers the lowest power of $\Phi_{\omega,\gamma}[\tildephi]$.
\end{proof}

\section{A very little bit of special geometry} \label{app:specialGeometry}
We will need the following relations throughout the text.

\begin{lemma} \label{lemma:someSGids}
    Let $\Gamma = \genSymp \in \Sp(2n+2,\IZ)$ be such that $M=C \tau +D$ is invertible in a neighborhood of $X \in V$, and set $H= M^{-1}C$.
    \begin{enumerate}[label=(\alph*), ref=(\alph*)]
        \item \label{lem:firstSGid}$\tau^{\Gamma} \circ \XG = (A \tau + B)M^{-1}$ .
        \item \label{lem:secondSGid}$\Delta^{\tau^{\Gamma}}\circ \XG = M( \bareDelta+H)M^T$.
        \item \label{lem:thirdSGid}$A-(\tau^\Gamma\circ\XG) C = M^{-T}$.
        \item \label{lem:fourthSGid} $M^L{}_I M^M{}_J M^N{}_K \,\left(C^{\Gamma}_{LMN} \circ \XG\right) = C_{IJK}$ \,.
        \item \label{lem:fifthSGid}$\partial_I \log \det M = C_{IJK}H^{JK}$.
    \end{enumerate}
\end{lemma}
\begin{proof}
    \leavevmode
    \begin{enumerate}[label=(\alph*), ref=(\alph*)]
        \item Differentiate $\PG\circ \XG=AP+BX$ by $X^I$:
        \begin{align}
            \partial_I (\PG \circ \XG) = (\tauG\circ \XG)M = A \tau +B \quad \Leftrightarrow \quad \tauG\circ \XG = (A\tau + B)M^{-1} \,.
        \end{align}

        \item By \ref{lem:firstSGid} and the symmetry of $\tau^\Gamma$,
        \begin{align}
            \Delta_{\tau^{\Gamma}} \circ \XG &= (\taubar_{\Gamma} - \tau_{\Gamma})\circ\XG = (A \taubar+B)\bar{M}^{-1} - M^{-T}(\tau A^T + B^T) \\
            &= M^{-T} \left[ (\tau C^T + D^T)(A \taubar + B)- (\tau A^T + B^T)(C \taubar + D) \right] \bar{M}^{-1} \nonumber\\
            &= M^{-T} \left[ \tau (C^T A - A^T C) \taubar + \tau (C^T B - A^T D) + (D^T A - B^TC) \taubar + D^TB - B^T D \right] \bar{M}^{-1} \nonumber\\
            &= M^{-T} (\taubar - \tau)\bar{M}^{-1} \,, \nonumber
        \end{align}
        hence
        \begin{align}
            \Delta^{\tau^\Gamma} \circ \XG = \bar{M} \bareDelta M^T \,.
        \end{align}
        Now, 
        \begin{align}
            \bar{M} = M + C(\taubar - \tau) = M + C \Delta_\tau \,,
        \end{align}
        so that
        \begin{align}
            \Delta^{\tau^\Gamma} \circ \XG = (M + C \Delta_\tau) \bareDelta M^T = M(\bareDelta + H) M^T \,.
        \end{align}
        
        \item Write
        \begin{align}
            A- (\tau^\Gamma\circ\XG) C = (C\tau + D)^{-T}\left((C \tau +D)^T A - (A \tau + B)^T C \right) 
        \end{align}
        and substitute
        \begin{align}
             (C \tau +D)^T A - (A \tau + B)^T C = \tau ( C^T A - A^T C) + D^TA - B^TC = \id \,. 
        \end{align}

        \item Differentiate \ref{lem:firstSGid} with respect to $X^I$, and use \ref{lem:firstSGid} and \ref{lem:thirdSGid}:
        \begin{align}
            \partial_I (\tauG \circ \XG) &= (C^\Gamma_I \circ \XG)M = A C_I M^{-1} - (A \tau + B)M^{-1}C C_I M^{-1} \\
            &= A C_I M^{-1} - (\tau^\Gamma \circ X^\Gamma)C C_I M^{-1} = M^{-T}C_I M^{-1} \,.
        \end{align}

        \item We have
        \begin{align}
             \partial_I \log \det M = \Tr(M^{-1}\partial_I M) = \Tr (M^{-1} C C_I) = H^{JK}C_{IJK} \,.
        \end{align}
    \end{enumerate}

\end{proof}

\bibliographystyle{JHEP}
\bibliography{biblio}    
\end{document}